\def\TripletArxivVersion{1}
\documentclass[10pt,onecolumn,twoside]{srformat}
\renewcommand{\absfont}{\normalfont\normalsize}
\renewcommand{\absheadfont}{\color{color3}\normalfont\normalsize}
\PassOptionsToPackage{Export}{adjustbox}
\ifdefined\TripletArxivVersion\else
  \documentclass[9pt,onecolumn,twoside,lineno]{srformat}
\fi
\usepackage{amssymb}
\usepackage{amsmath}
\usepackage{booktabs}
\usepackage{longtable}
\usepackage{adjustbox}
\ifdefined\TripletArxivVersion
  \adjustboxset*{max width=\linewidth}
\fi
\usepackage{subcaption}
\usepackage{tablefootnote}
\usepackage{verbatim}
\usepackage{paralist}
\usepackage{multirow}
\usepackage{tabularx}
\usepackage{array}
\usepackage{cleveref}
\usepackage{stfloats}
\newenvironment{spacing}[1]{}{}
\newsavebox{\sitabbox}
\makeatletter
\def\@cite#1#2{$^{\mbox{\scriptsize #1\if@tempswa , #2\fi}}$}
\makeatother

\newcommand*{\tabindent}{\hspace{5mm}}

\newcommand{\ours}{TRIPLET}

\newcommand\heading[1]{\subsection*{#1}}
\newcommand\hheading[1]{\subsubsection*{#1}}

\newcounter{msec}
\newcounter{msubsec}[msec]

\makeatletter
\def\toclevel@msec{1}
\def\toclevel@msubsec{2}
\let\msecmark\@gobble     
\let\msubsecmark\@gobble
\newcommand\mheading{%
  \@startsection{msec}{0}{\z@}{-2.5ex \@plus -3pt \@minus -2pt}{2pt}{\normalfont\bfseries\fontsize{10}{12}\selectfont}}
\newcommand\mhheading{%
  \@startsection{msubsec}{0}{\z@}{-2ex \@plus -2.5pt \@minus -1.5pt}{2pt}{\normalfont\sffamily\bfseries\itshape}}
\makeatother
\newcounter{suppnote}

\runningtitle{TRIPLET}
\runningauthor{Xue \textit{et al.}}

\title{TRIPLET: Interactive Cross-scale Reasoning for Pathology Diagnosis}

\author[1,2,$\ast$]{Qiaochu Xue}
\author[3,$\ast$]{Tianyi Zhang}
\author[4,$\ast$]{Dan Hu}
\author[2]{Yufeng Wu}
\author[2]{Yu Xie}
\author[3]{Chi Phan}
\author[2]{Nuwa Xi}
\author[2]{Linghan Cai}
\author[5]{Yue~Peng}
\author[4]{Gang Chen}
\author[6]{Jing Lian}
\author[7]{Dachun Zhao}
\author[8]{Ling Wu}
\author[8]{Zhiyan Liu}
\author[9]{Yong Zhang}
\author[10]{Xiaohan Shen}
\author[10]{Zhe Zhang}
\author[10]{Yiyu Liu}
\author[10]{Jin Zhang}
\author[11]{Lin Yuan}
\author[11]{Chenjun Lv}
\author[12]{Yanli Zhao}
\author[12]{Nanying Che}
\author[13]{Wei Dong}
\author[14]{Susu Luo}
\author[13]{Hui Dong}
\author[14]{Hui Liu}
\author[15]{Changhua Zhuo}
\author[2]{Shangqing Lyu}
\author[16,\dag]{Le Lu}
\author[17,\dag]{Yang~Sun}
\author[2,\dag]{Zeyu Liu}
\author[1,3,\dag]{Yueming Jin}

\affil[1]{Department of Biomedical Engineering, National University of Singapore, Singapore}
\affil[2]{PuzzleLogic Pte Ltd, Singapore}
\affil[3]{Department of Electrical and Computer Engineering, National University of Singapore, Singapore}
\affil[4]{Department of Pathology, Clinical Oncology School of Fujian Medical University, Fujian Cancer Hospital, Fuzhou, China}
\affil[5]{School of Computer and Electronic Information, Guangxi University, China}
\affil[6]{Department of Pathology, Shanxi Province Cancer Hospital/Shanxi Hospital Affiliated to Cancer Hospital, Chinese Academy of Medical Sciences/Cancer Hospital Affiliated to Shanxi Medical University, Taiyuan, China}
\affil[7]{Department of Pathology, Peking Union Medical College Hospital, Beijing, China}
\affil[8]{Department of Pathology, Shanghai Sixth People's Hospital, Shanghai Jiao Tong University School of Medicine, Shanghai, China}
\affil[9]{Department of Pathology, Cancer Hospital of Dalian University of Technology, Liaoning Cancer Hospital \& Institute, Shenyang, China}
\affil[10]{Department of Pathology, Ningbo Clinicopathological Diagnosis Center, Ningbo, China}
\affil[11]{Pathology center, Shanghai General Hospital, Shanghai Jiao Tong University School of Medicine, Shanghai, China}
\affil[12]{Department of Pathology, Beijing Chest Hospital, Capital Medical University, Beijing, China}
\affil[13]{Department of Pathology, Eastern Hepatobiliary Surgery Hospital, Shanghai, China}
\affil[14]{Third Department of Hepatic Surgery, Shanghai Eastern Hepatobiliary Surgery Hospital, Shanghai, China}
\affil[15]{Department of Colorectal Surgery, Clinical Oncology School of Fujian Medical University, Fujian Cancer Hospital, Fuzhou, China}
\affil[16]{Ant Healthcare (AFU), Ant Group, Hangzhou, Zhejiang, China}
\affil[17]{Department of Gynecology, Clinical Oncology School of Fujian Medical University, Fujian Cancer Hospital, Fuzhou, China}

\correspondingauthoraffiliation{$^{\ast}$These authors contributed equally. $^{\dag}$Corresponding authors. Lead contact: Yueming Jin (ymjin@nus.edu.sg).}

\begin{abstract}
\begin{spacing}{1.2}
\noindent
Histopathological diagnosis requires evidence integration across magnifications, yet cross-scale reasoning supervision remains scarce because it is labour-intensive and difficult to standardize. Here we introduce TRIPLET, a process-supervised framework that models the accumulation of pathological evidence across magnifications. TRIPLET scales diagnostic reasoning through iterative model synthesis and pathologist verification, expanding a small expert-annotated seed set into 17,629 cross-scale diagnostic pathways spanning 16 organ systems. In a nine-center external evaluation, TRIPLET-generated pathways required fewer pathologist corrections than those generated by leading multimodal models and supported direct review and refinement during diagnosis. In a separate four-center study, TRIPLET-assisted reporting reduced preparation time by 10.9–25.9\%, improved blinded report quality for junior pathologists while maintaining quality for senior pathologists. Beyond these gains, TRIPLET identified rare and diagnostically challenging cases for prioritized pathologist review. These findings establish expert-gated synthesis as a scalable strategy for transforming limited expert annotation into structured supervision of the diagnostic process.

\end{spacing}

\end{abstract}

\begin{document}
\maketitle

\section{INTRODUCTION}

Cancer diagnosis rests decisively on histopathological evaluation, yet the global shortage of pathologists continues to constrain timely and accessible diagnostic services.
Artificial intelligence has begun to transform this field, first through foundation models that learn transferable representations of histology~\cite{chen2024uni,vorontsov_foundation_2024,xu2024provgigapath,zimmermann2024virchow2} and, increasingly, through vision--language models that align histology with text~\cite{huang2023plip,lu2024conch,zhang2023quiltllava,lu2024pathchat,pathasst,cpathomni}.
Models such as PRISM~\cite{shaikovski2024prism,vorontsov_end--end_2026}, TITAN~\cite{ding2025multimodal} and PathGen~\cite{sun2025pathgenm} leverage large-scale collections of whole-slide images (WSIs) or image patches paired with clinical reports or synthetic captions. Patch-level supervision has also been extended to include explicit diagnostic reasoning~\cite{zhang2025patho}.
However, such supervision generally remains tied to slide-level summaries or individual image fields.
Pathology diagnosis, by contrast, is a sequential process in which pathologists assess tissue architecture at low magnification, identify diagnostically relevant regions and inspect them at higher magnifications to resolve structural and cellular features~\cite{krupinski2013,molin2015}.
Models trained on existing corpora may therefore learn what findings are present in a specimen without learning how evidence is progressively identified and integrated across scales.

Recent multiscale approaches such as SlideSeek~\cite{weishaupt2026evidencebaseddiagnosticreasoningmultiagent} and Pathology-CoT~\cite{wang_pathology-cot_2026} have begun to make intermediate steps explicit by navigating slides~\cite{weishaupt2026evidencebaseddiagnosticreasoningmultiagent,pathfinder,chen2026pathagent} or learning from expert viewing behavior~\cite{wang_pathology-cot_2026}.
Nevertheless, scaling expert-verified cross-magnification supervision from a limited set of seed pathways remains challenging.
One approach is to let a model propose new training examples, as in iterative training for games and language-model reasoning~\cite{silver2017alphagozero, zelikman2022star,singh2024restem, guan2025rstarmath, yuan2024selfrewarding, kirillov2023sam}. In histopathology, however, reasoning lacks automated verifiers; a model evaluating its own clinical descriptions inherently shares the blind spots that generated them.
Maintaining spatial continuity across magnifications also requires proposing aligned visual regions alongside coherent clinical rationale.
Expanding cross-scale supervision therefore demands replacing automated filtering with rigorous expert verification within an integrated synthesis framework~\cite{li2025coevolvingagenticaimedical}. 


Here we present TRIPLET (Fig.~\ref{fig:triplet_overview}), a pathology vision--language framework that uses the diagnostic inspection pathway as the unit of supervision.
Each pathway links spatially aligned 10$\times$, 40$\times$ and 200$\times$ views of the same lesion, describes the morphology at each magnification and explains how the findings across scales support the diagnostic interpretation.
To scale this supervision, we developed a pathologist-gated self-evolving pipeline: in each round, the current model proposes candidate pathways from unannotated WSIs, pathologists accept or correct every drafted field, and only approved pathways are used to train the model in the next round.
Starting from only 2,156 expert-annotated seed pathways, the model generated a further 15,473 pathways that pathologists verified, accounting for 87.8\% of the final corpus. The full corpus comprised 17,629 pathways spanning 16 organ systems. The character-level modification rates for ROI captions and scale-selection reasons declined across review rounds.

We evaluated cross-magnification reasoning on Triplet-VQA, whose test set comprises 4,810 questions spanning five reasoning dimensions and drawn from 99 held-out TCGA whole-slide images. Each question is paired with three spatially aligned views of the same lesion at different magnifications. We also evaluated TRIPLET without task-specific fine-tuning on six public classification datasets spanning five anatomical sites, three at the region-of-interest level and three at the whole-slide level. TRIPLET achieved 77.3\% mean accuracy on Triplet-VQA and 47.5\% across the six classification datasets, compared with 30.9\% and 34.4\% for PRISM2, respectively (Fig. 1a). 

To assess how TRIPLET could support pathologists in real-world workflows, we implemented a TRIPLET-powered digital slide review system. The system generated diagnostic pathways for review and drafted morphological descriptions of regions selected by pathologists for reporting. In an external evaluation spanning nine medical centers and five organ groups, TRIPLET’s pathway drafts required fewer edits than those of two leading multimodal models on 457 whole-slide images. The four-center reporting study included pathologists ranging from those in their first five years of practice to those with at least 15 years of experience. In this study, TRIPLET reduced mean report preparation time by up to 25.9\%. In blinded comparisons of matched manual and assisted reports, assisted reports scored higher on overall impression at three centers and matched reports prepared manually by senior pathologists at the fourth. Taken together, these findings show that TRIPLET provides a scalable framework for clinically reviewable pathology AI.


\section{RESULTS}
\begingroup
\emergencystretch=1em
\widowpenalty=10000
\clubpenalty=10000

\heading{Overview of TRIPLET}

\ours{} learns pathology reasoning from diagnostic inspection pathways (Fig.~\ref{fig:triplet_overview}c). Each complete pathway links spatially aligned 10$\times$, 40$\times$ and 200$\times$ regions of interest (ROIs) from the same lesion with captions describing tissue architecture, regional morphology and cytological detail, and with an integrated rationale explaining how these observations support or revise the diagnosis. Pathways were scaled through a self-evolving loop in which the model drafts pathways and pathologists revise and approve each record before it trains the next model (Fig.~\ref{fig:triplet_overview}d). Training used TCGA diagnostic pathways, multi-magnification cases from a published clinical pathology atlas~\cite{ying2023atlas}, image--caption pairs from Pathology-CoT~\cite{wang_pathology-cot_2026}, and cross-magnification question--answer pairs from Triplet-VQA (Methods~\ref{m:data_sources} and~\ref{m:partition}). At inference, the same representation supports visual question answering and report drafting, with intermediate observations available for expert inspection.

We evaluated \ours{} on cross-scale reasoning and pathology classification benchmarks, and in a nine-center external evaluation that separated model-only report generation on 160 WSIs from AI-assisted workflows, measuring draft-revision burden (457 WSIs), report-preparation time (248 WSIs) and blinded report quality (249 cases from four centers) (Fig.~\ref{fig:triplet_overview}e,f).
In two retrospective liver cohorts, we measured how often low diagnostic confidence flagged slides with report-defined rare primary liver carcinoma for enhanced review (Fig.~\ref{fig:confidence_triage}). Protocols and scoring rubrics are provided in Methods~\ref{m:evaluation}, and statistical analyses in Methods~\ref{m:stats}.

\begin{figure*}[!tp]
    \centering
    \includegraphics[width=183mm]{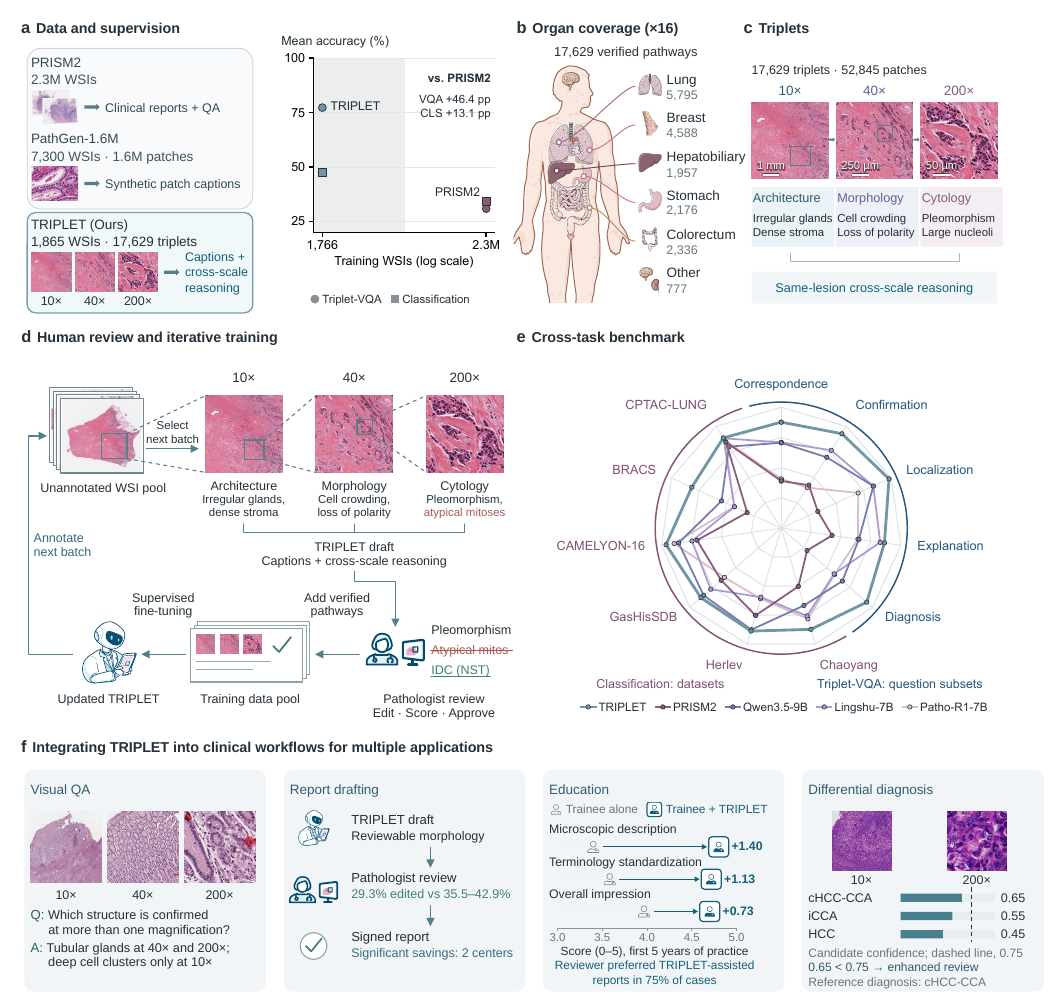}
    \captionsetup{font=footnotesize}
    \caption{\textbf{TRIPLET supervision, pathologist-gated training and evaluation.} \textbf{a}, Mean accuracy across five Triplet-VQA dimensions or six classification datasets (Fig.~\ref{fig:benchmark_results}) versus training WSIs (log scale). TRIPLET used 1,766 WSIs after 99 were held out. PRISM2 used 2.3 million. Labels give differences in percentage points (pp). \textbf{b}, Distribution of 17,629 verified pathways across 16 organ systems. \textbf{c}, Triplets. Each triplet is a pathway linking 10$\times$, 40$\times$ and 200$\times$ patches of the same lesion to scale-specific descriptions and cross-scale reasoning; boxes mark where the next magnification was taken. The corpus comprises 52,845 patches from 1,865 WSIs. \textbf{d}, Pathologists edited, scored and approved model drafts for the next training round. Panels \textbf{a}, \textbf{c} and \textbf{d} show one pathway. Black, red and green indicate retained, deleted and added text. \textbf{e}, Cross-task benchmark. Accuracy of the five models evaluated on both benchmarks in Fig.~\ref{fig:benchmark_results}, across the five Triplet-VQA question subsets (blue) and the six classification datasets (purple). All axes start at zero. Upper limits are 30\% for Herlev and BRACS, 60\% for CAMELYON-16 and CPTAC-LUNG, 70\% for Explanation, Chaoyang and GasHisSDB, 80\% for Correspondence, and 90\% for Confirmation, Localization and Diagnosis. \textbf{f}, Clinical studies show draft edit rates for three models, centers with significantly shorter assisted reporting times, and blinded quality scores for reports prepared with or without assistance by pathologists in their first 5 years of practice. The combined hepatocellular--cholangiocarcinoma example falls below the confidence threshold for enhanced review. Body and organ illustrations in panel \textbf{b} were adapted from Servier Medical Art (CC BY 3.0), with colors modified; pathologist and trainee icons in panels \textbf{d} and \textbf{f} were adapted from Health Icons (CC0).}
    \label{fig:triplet_overview}
\end{figure*}

\heading{Pathologist-gated self-evolution scales diagnostic-pathway supervision}

In each round of the self-evolving loop, the current model drafts complete pathways on fresh, unannotated TCGA WSIs: within 10$\times$ fields proposed by Qwen3-VL-Plus~\cite{bai2025qwen3vl}, it selects aligned 40$\times$ and 200$\times$ fields and writes every caption and reasoning field. Pathologists then edit, score and approve each record before it enters the verified pool that trains the next model (Fig.~\ref{fig:data_annotation_pipeline}a; Methods~\ref{m:candidate_generation} and~\ref{m:loop}). Every record that trains \ours{} is therefore pathologist-endorsed, and no WSI from the public benchmarks or the clinical-evaluation cohorts entered the loop.

Three rounds expanded the TCGA corpus 8.2-fold, from 2,156 expert-annotated seed pathways on 301 WSIs to 17,629 verified pathways on 1,865 WSIs, comprising 52,845 ROI images across 16 organ systems (Fig.~\ref{fig:triplet_overview}b,c); the loop contributed 15,473 of these pathways. The evaluated model was trained on the seed data and rounds 1--3, excluding the 99 round-3 WSIs held out for Triplet-VQA.

As the model evolved, its drafts needed less correction. Across five review rounds, character-level modification rates more than halved, from 23.1\% to 10.2\% for scale-selection reasons and from 27.8\% to 12.9\% for ROI captions (Fig.~\ref{fig:data_annotation_pipeline}b), while mean pathway-quality scores rose from 3.84 to 4.21 and the share of pathways receiving the highest score nearly doubled, from 23.3\% to 44.4\% (Fig.~\ref{fig:data_annotation_pipeline}c). This improvement was not explained by changes in reviewer or organ mix: eight annotators reviewing identical drafts provided reviewer calibration (Fig.~\ref{fig:data_annotation_pipeline}d), and after adjustment for reviewer and organ composition, mean quality rose from 3.86 to 4.07 and the combined modification rate fell from 25.2\% to 16.4\% (Methods~\ref{m:annotation_quality}). Representative captions from each round show corrections shrinking from substantive morphological revisions in early rounds to minor trims in later rounds (Fig.~\ref{fig:data_annotation_pipeline}e).

\begin{figure*}[!tp]
    \centering
    \includegraphics[width=183mm]{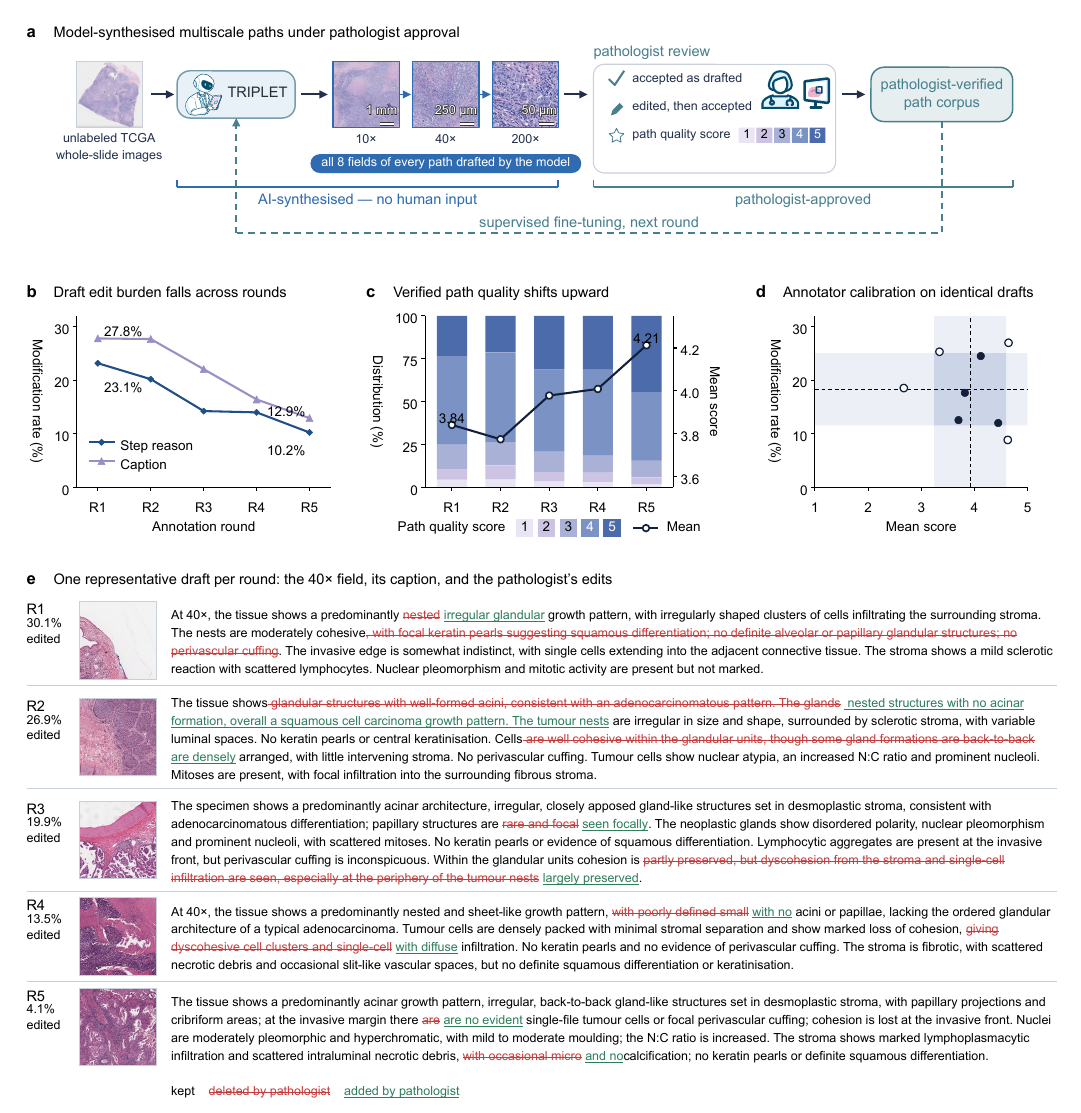}
    \captionsetup{font=footnotesize}
    \caption{\textbf{Pathologist-gated synthesis expands TRIPLET supervision.} \textbf{a}, Qwen3-VL-Plus selected the 10$\times$ ROI on unannotated WSIs. The current model selected aligned 40$\times$ and 200$\times$ ROIs and drafted the selection reasons, ROI captions, integrated description and summary. Pathologists reviewed, scored and approved paths for the next training round. The three ROI thumbnails are from a separate clinical example. Scale bars, 1 mm, 250 $\mu$m and 50 $\mu$m, respectively. \textbf{b}, Pooled character-level modification rates for scale-selection reasons and ROI captions across five rounds, calculated as edit distance divided by the longer of the draft and approved text. Numbers of paths with valid edit-rate data in rounds 1--5: 4,556, 5,922, 4,935, 4,765 and 2,110. \textbf{c}, Distribution of pathologist quality scores (1--5) and mean score by round. Numbers of scored paths: 4,498, 5,853, 4,826, 4,582 and 2,094. The evaluated model used training rounds 1--3. \textbf{d}, Calibration on identical drafts reviewed by eight annotators. Points show individual mean scores and modification rates; dashed lines show panel consensus, and shaded bands show consensus $\pm$ one standard deviation of the annotator effect. Filled points fall within both bands. Open points fall outside at least one band. \textbf{e}, One representative 40$\times$ lung ROI and its edited caption from each round. Retained text is black; deletions are red and struck through; additions are green and underlined. Percentages are example-specific caption edit rates, distinct from the pooled rates in \textbf{b}. Physical field widths were unavailable for these crops.}
    \label{fig:data_annotation_pipeline}
\end{figure*}

\heading{Triplet supervision improves cross-scale pathology reasoning}

\hheading{TRIPLET linked morphological evidence across magnifications}

Triplet-VQA comprises 4,810 multiple-choice questions that we generated from the 962 held-out pathways with a cross-scale question-generation framework that we described previously~\cite{phan2026enhancing}; each question is answered from the three aligned ROIs of one pathway (Methods~\ref{m:tvqa}). Across the seven models in Fig.~\ref{fig:benchmark_results}a, \ours{} achieved the highest accuracy in all five dimensions and averaged 77.3\%, compared with 62.2\% for Lingshu-7B, 60.8\% for Qwen3-VL-Plus and 58.2\% for Gemini~2.5 Pro. Its mean was 17.3 percentage points (pp) above its base model, Qwen3.5-9B (60.1\%), and 46.4 points above PRISM2 (30.9\%). The five dimension-specific accuracies were 70.2\%, 83.6\%, 88.3\%, 60.4\% and 84.2\% for correspondence, confirmation, localization, explanation and diagnosis, respectively. Supplementary Tables~\ref{tab:scale_vqa} and~\ref{tab:scale_vqa_p} report the full results and paired tests.

\hheading{Pathway supervision improved integration of evidence across magnifications}

The gain came from pathway supervision itself rather than from exposure to the same images and text. Four caption-mode controls, trained on the same source corpus decomposed into independent ROI--caption pairs, reached mean accuracies of 56.9--60.6\%; even the control that saw all three magnifications reached 57.8\%, 19.5 points below \ours{}, which exceeded the strongest control in every dimension ($P<0.001$; Fig.~\ref{fig:benchmark_results}b and Supplementary Table~\ref{tab:scale_vqa}). Cross-scale reasoning therefore arises from learning linked image sequences with integrated diagnostic reasoning, not from learning each image's description in isolation. The Qwen3.5-9B runs trained on successive cumulative pathway subsets reached mean accuracies of 58.1\% (2,795/4,810), 58.3\% (2,805/4,810) and 77.3\% (3,719/4,810), respectively (Fig.~\ref{fig:benchmark_results}c).

\hheading{Cross-scale training transferred to ROI and whole-slide classification}

\ours{} had the highest accuracy of the five displayed models on all six selected classification datasets (Fig.~\ref{fig:benchmark_results}d): Chaoyang~\cite{zhuhard}, Herlev~\cite{jantzen2005pap} and GasHisSDB~\cite{HU2022105207} at the ROI level, and CAMELYON-16~\cite{bejnordi2017diagnostic}, BRACS~\cite{brancati2022bracs} and CPTAC-LUNG at the whole-slide level. Across these six datasets, mean accuracy was 47.5\% for \ours{}, 41.4\% for Qwen3.5-9B and 34.4\% for PRISM2. Performance across these six benchmarks supports the transfer of \ours{} to multiple organ systems and to both ROI and whole-slide classification without task-specific fine-tuning. Results for additional models on these ROI and whole-slide datasets are reported in Supplementary Tables~\ref{tab:classification_complete}--\ref{tab:wsi_classification}.

\begin{figure*}[!tp]
    \centering
    \includegraphics[width=183mm,height=0.76\textheight,keepaspectratio]{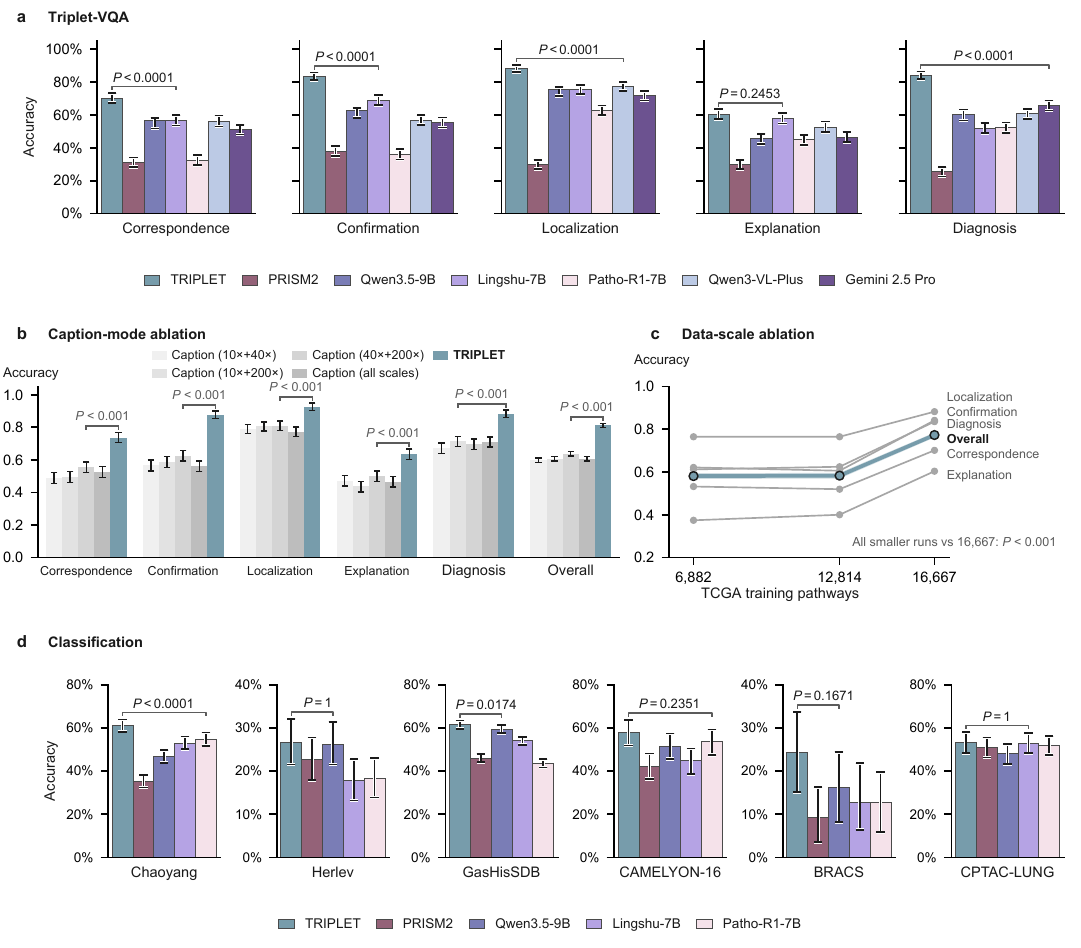}
    \captionsetup{font=footnotesize}
    \caption{\textbf{Cross-scale reasoning, training ablations and classification accuracy.}
    Panels a--c use the same 4,810 held-out Triplet-VQA questions, with 962 questions per dimension.
    \textbf{a}, Accuracy across the five Triplet-VQA dimensions for TRIPLET and six competitive vision--language baselines. Supplementary Tables~\ref{tab:scale_vqa} and~\ref{tab:scale_vqa_p} report the full benchmark results and paired tests.
    \textbf{b}, Accuracy for TRIPLET and four caption-mode controls trained on independent ROI--caption pairs from two or three magnifications. Brackets compare TRIPLET with the highest-accuracy control in each dimension and overall.
    \textbf{c}, Accuracy for the three cumulative training subsets (6,882, 12,814 and 16,667 verified TCGA pathways). All three runs use Qwen3.5-9B. The shaded band shows pointwise 95\% intervals for overall accuracy from 10,000 bootstrap resamples of questions within type. Each smaller run is compared with the 16,667-pathway run.
    \textbf{d}, Classification accuracy on three ROI datasets (Chaoyang, Herlev and GasHisSDB) and three whole-slide datasets (CAMELYON-16, BRACS and CPTAC-LUNG), spanning colorectal, cervical, gastric, breast and lung pathology. Herlev and BRACS use a 0--40\% axis, and the other datasets use a 0--80\% axis. Error bars in a, b and d show 95\% confidence intervals. In a and d, brackets compare TRIPLET with the highest-accuracy baseline displayed for each dimension or dataset. The overall comparison of the 6,882-pathway run with the final model uses a two-sided exact WSI-level paired permutation test. Other $P$ values use two-sided exact McNemar tests.}
    \label{fig:benchmark_results}
\end{figure*}

\heading{\ours{} drafts whole-slide reports with 98.8\% cancer-type accuracy}

In the autonomous-diagnosis study, \ours{}, Gemini~2.5 Pro~\cite{comanici2025gemini25} and Qwen3-VL-Plus~\cite{bai2025qwen3vl} each ran the same ROI-selection and annotation script on 160 WSIs from nine centers, selecting 10$\times$, 40$\times$ and 200$\times$ ROIs (for \ours{}, 10$\times$ fields proposed by Qwen3-VL-Plus, as in pathway generation), writing scale-specific observations and drafting a report without pathologist input, so that the comparison evaluates the full autonomous pipeline end to end (Methods~\ref{m:roi_selection} and~\ref{m:autonomous}). Using the clinical sign-out diagnosis as the reference, \ours{} correctly identified the cancer type in 158 of the 160 WSIs (98.8\%; 95\% CI 95.6 to 99.7\%), compared with 147 (91.9\%; 86.6 to 95.2\%) for Gemini~2.5 Pro and 145 (90.6\%; 85.1 to 94.2\%) for Qwen3-VL-Plus (Fig.~\ref{fig:report_examples}a and Supplementary Table~\ref{tab:clinical_autonomous}), and was correct on all 150 WSIs outside the hepatobiliary-specialist EHBH series in the sensitivity analysis (100\%; 97.5 to 100.0\%). All three models identified malignancy in every case; \ours{} scored highest on the other three scoring domains and mean total score (84.3, versus 76.4 and 78.7), with about half the case-to-case variability of either comparator (s.d. 8.5, versus 16.4 and 18.0; Supplementary Table~\ref{tab:clinical_autonomous_rubric}).

Figure~\ref{fig:report_examples} shows excerpts from the report for an illustrative breast WSI from LNCH. The report scored 93 of 100 points and favored invasive ductal carcinoma of no special type (NST) with a possible ductal carcinoma in situ (DCIS) component (Fig.~\ref{fig:report_examples}a). The sign-out diagnosis was grade II invasive breast carcinoma of no special type with 15\% high-grade DCIS. The model left the invasive tumor grade and DCIS proportion unspecified. In the model's path descriptions, Path 1 showed mucin vacuoles without marked atypia at 200$\times$, Path 2 showed stromal infiltration at 40$\times$ and abnormal mitoses at 200$\times$, and Path 3 showed a focus suggestive of comedonecrosis at 40$\times$ (Fig.~\ref{fig:report_examples}b). The report recommended reviewing the invasive front to check for sampling error in Path 1.

\begin{figure*}[!tp]
    \centering
    \includegraphics[width=183mm]{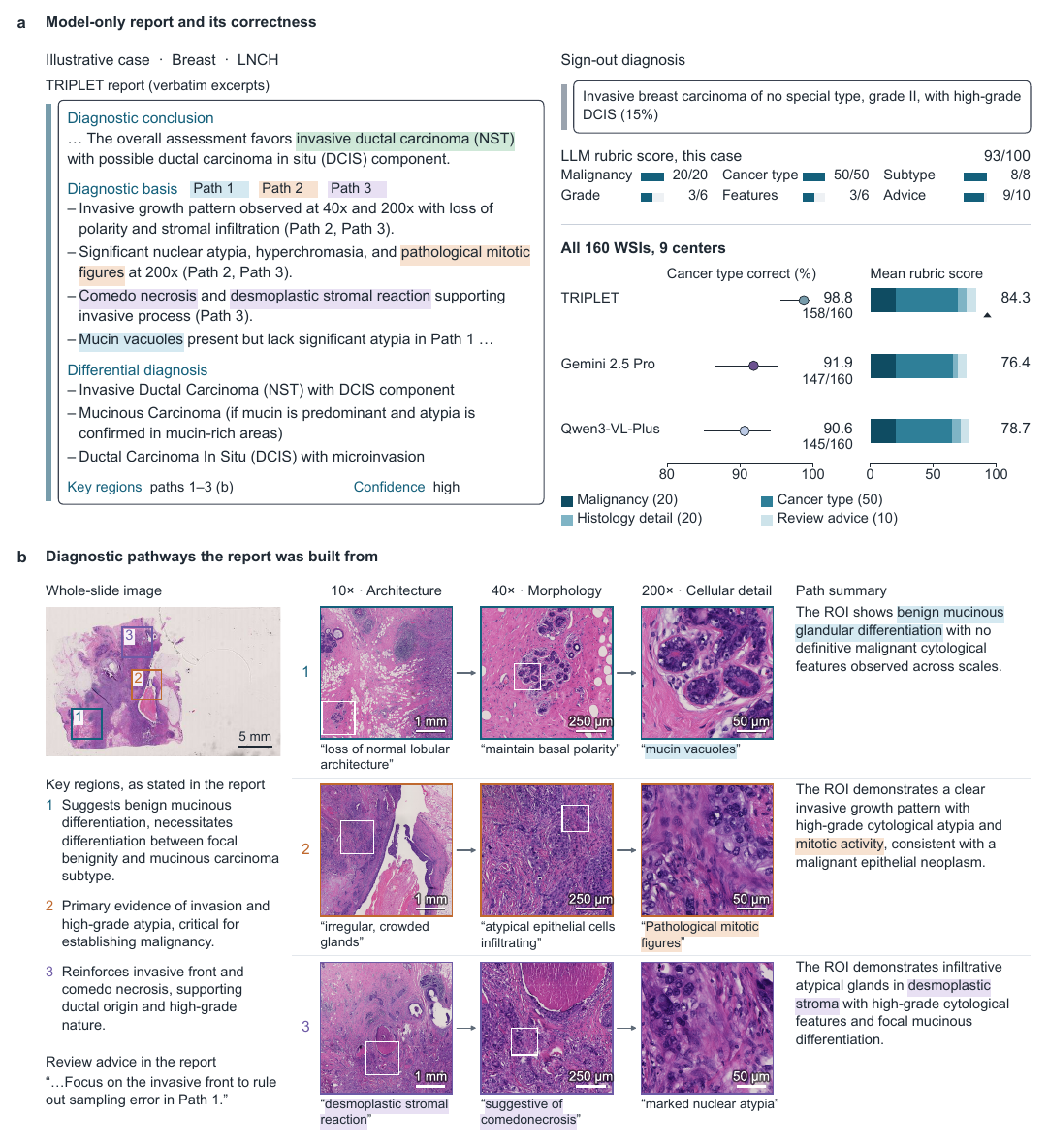}
    \captionsetup{font=footnotesize,skip=5pt}
    \caption{\textbf{\ours{} drafts whole-slide reports with 98.8\% cancer-type accuracy.}
    \textbf{a}, Left, verbatim \ours{} report excerpts for an illustrative breast WSI from LNCH, one of the 160 WSIs. Green marks the favored cancer type, which agrees with the sign-out diagnosis. Matching blue, orange and purple highlights link selected report phrases to the ROI caption excerpts and path summaries for paths 1, 2 and 3 in \textbf{b}. Right, the sign-out diagnosis and blinded LLM rubric score for the illustrated case, followed by results for 160 WSIs from nine centers. Dots and lines show basic cancer-type accuracy and Wilson 95\% confidence intervals. Stacked bars show mean rubric scores by component (20 points for malignancy, 50 for cancer type, 20 for histological detail and 10 for review advice). The triangle marks the score of the illustrated case. Supplementary Tables~\ref{tab:clinical_autonomous} and~\ref{tab:clinical_autonomous_rubric} give per-center, rubric and WSI-thumbnail-only results.
    \textbf{b}, The three diagnostic pathways cited by the report. Left, their 10$\times$ fields on the WSI, the role that the report assigns to each path and its review advice. Each row shows the 10$\times$, 40$\times$ and 200$\times$ ROIs of one path and the path summary; white squares mark the next field of view, and quoted phrases are verbatim excerpts of the model's ROI captions. Scale bars, 5~mm (overview), 1~mm (10$\times$), 250~$\mu$m (40$\times$) and 50~$\mu$m (200$\times$).}
    \label{fig:report_examples}
\end{figure*}

\heading{\ours{} reduces draft editing burden and supports report preparation}

Cohorts and workflows of the three AI-assisted studies are shown in Fig.~\ref{fig:clinical_results}a,b. In Study~1, each model selected its ROIs with the same script as in the autonomous-diagnosis study, and pathologists revised the resulting drafts. In Studies~2 and~3, the pathologist selected every ROI and \ours{} drafted descriptions for those regions (Methods~\ref{m:roi_selection} and~\ref{m:assisted}).

\hheading{\ours{} drafts required fewer pathologist edits}

In the editing-burden study (Study~1; 457 WSIs from nine centers), one pathologist edited all three drafts on each slide, and primary analyses compared paired differences within center. Although built on a 9-billion-parameter backbone, \ours{} produced drafts that needed fewer edits than those of both proprietary models: mean editable-item edit rates were 29.3\% for \ours{}, 42.9\% for Qwen3-VL-Plus and 35.5\% for Gemini~2.5 Pro. \ours{} required 13.6 pp fewer edits than Qwen3-VL-Plus, about one-third of its editing load (95\% CI 11.5 to 15.6; Holm-adjusted $P=3.1\times10^{-28}$), and 6.2 fewer than Gemini~2.5 Pro (95\% CI 4.3 to 8.1; $P=4.9\times10^{-10}$), and fewer edits on 71\% and 63\% of slides, respectively (Fig.~\ref{fig:clinical_results}c). Mean differences favored \ours{} over Qwen3-VL-Plus and Gemini in eight and six of the nine centers, respectively, reaching Holm-adjusted significance in six and four centers; no center significantly favored either proprietary model.

\hheading{AI assistance reduced report-preparation time}

The report-preparation study compared manual and AI-assisted report preparation for 248 WSIs across four centers, with both reports for each slide prepared by the same pathologist (Study~2; Fig.~\ref{fig:clinical_results}d). 
Mean report-preparation time fell from 8.10 to 6.52 min at NBPC (76 pairs, 19.5\% reduction, $P=8.8\times10^{-4}$) and from 7.60 to 5.63 min at SSPH (49 pairs, 25.9\%, $P=1.2\times10^{-3}$). The reductions at SXCH (5.99 to 5.08 min, 60 pairs, 15.2\%, $P=0.109$) and FJCH (9.40 to 8.37 min, 63 pairs, 10.9\%, $P=0.300$) had greater statistical uncertainty. The FJCH estimate includes a post hoc adjustment for platform network latency.
\hheading{Mean blinded overall-impression scores increased at three centers}

Blinded report quality (Study~3) was assessed in 249 matched cases from four centers whose report preparers spanned 0--5 years (SXCH), 5--15 years (NBPC) and 15 years or more (FJCH and SSPH) of practice; at each center, all reports were scored by one senior pathologist from another center who had not prepared them (Fig.~\ref{fig:clinical_results}e and Supplementary Table~\ref{tab:clinical_blinded_review_by_center}). The study rubric covered four domains: diagnostic accuracy, completeness and accuracy of the microscopic description, consistency between the description and diagnosis, and clarity and standardization of terminology. Reviewers scored each domain and the overall suitability for clinical use from 0 to 5 (overall impression; see Methods, Study\~3), and also indicated which report they preferred or judged the two equivalent.

Center-specific scores and preferences varied across the report preparers' experience groups. 
For reports prepared in the first 5 years of practice (SXCH, 60 cases), the clearest gains were in microscopic description (+1.40 points) and terminology (+1.13 points). The mean overall-impression score rose from 3.97 with manual reporting to 4.70 with AI assistance ($P=5.3\times10^{-9}$). 
For the pathologist with 5--15 years of experience (NBPC, 78 cases), the mean overall score rose from 4.45 to 4.95 ($P=6.1\times10^{-9}$), with gains in both diagnostic accuracy (+0.27 points) and microscopic description (+0.42 points). In both settings, the reviewer preferred the assisted report in approximately three-quarters of comparisons (75.0
At 5--15 years (NBPC, 78 cases), overall impression rose from 4.45~$\pm$~0.50 to 4.95~$\pm$~0.22 ($P=6.1\times10^{-9}$), led by diagnostic accuracy (+0.27; $P=2.7\times10^{-5}$) and microscopic-description completeness and accuracy (+0.42; $P=5.8\times10^{-8}$), with 75.6\% of comparisons favoring the AI-assisted report. 
Among director-level pathologists with at least 15 years of experience, the two centers showed different patterns. At SSPH (52 cases), assisted reports received higher mean scores in all four domains, including diagnostic accuracy (4.52 versus 3.81; $P=9.0\times10^{-5}$). The mean overall score rose from 3.62 to 4.44 ($P=9.8\times10^{-6}$), and the reviewer preferred the assisted report in 69.2\% of comparisons. At FJCH (59 cases), the mean overall score was 4.29 with either workflow. Assisted reports scored higher for microscopic description (4.58 versus 4.37), whereas manual reports scored higher for clarity and terminology (4.73 versus 4.53; unadjusted $P=0.034$ for each comparison). Across the four centers, higher overall scores with AI assistance were observed at each of the three experience levels represented, although the benefit was not uniform among senior pathologists.

\begin{figure*}[!tp]
    \centering
    \includegraphics{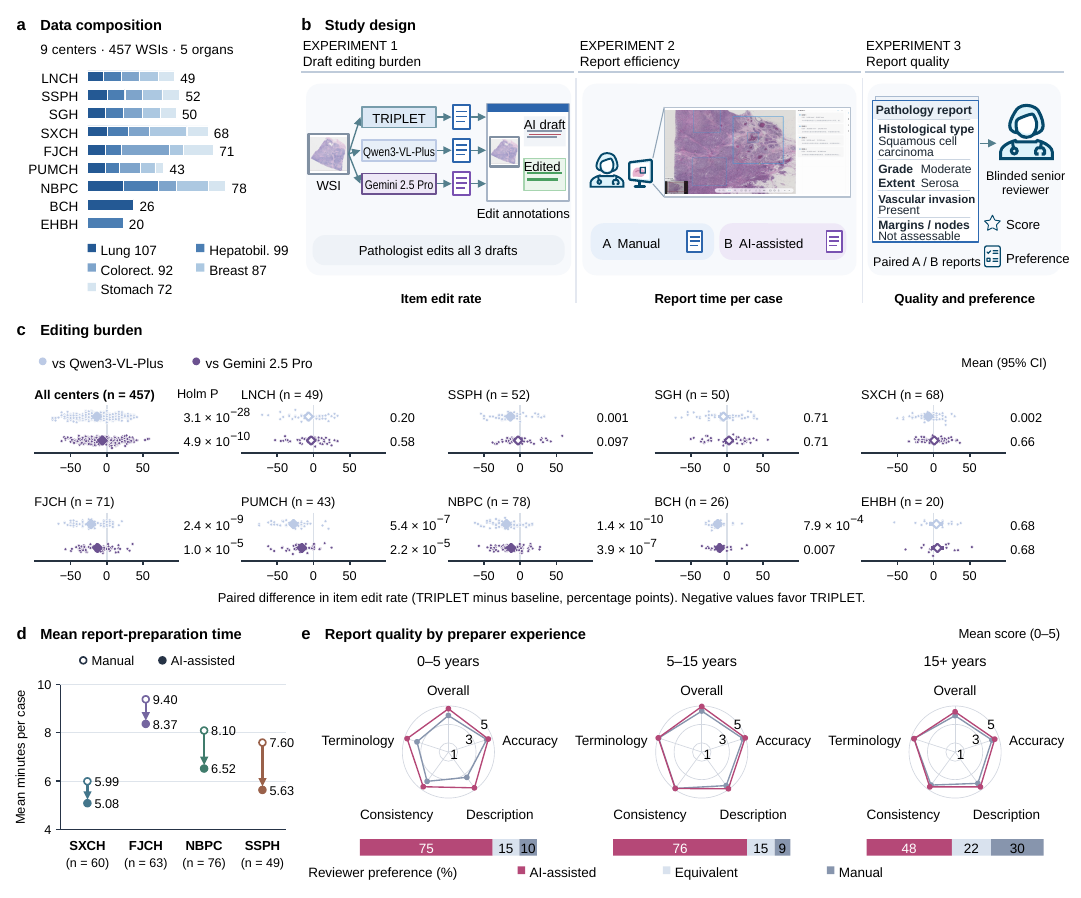}
    \captionsetup{font=footnotesize}
    \caption{\textbf{\ours{} assistance reduces editing burden and supports report preparation.} \textbf{a}, Organ distribution of 457 whole-slide images (WSIs) in Study 1. Bar-end labels give center totals and the legend gives organ totals. \textbf{b}, Three study workflows. In Study 1, six pathologists edited three blinded drafts per WSI in random order. In Study 2, pathologists prepared paired manual and AI-assisted reports for 248 WSIs at four centers. Study 3 assessed blinded report quality and reviewer preference for 249 matched cases at four centers. The annotation interface is schematic, the viewer image is a platform screenshot, and the English report example was redrawn from a de-identified report. \textbf{c}, Paired differences in editable-item edit rate (\ours{} minus each baseline, in percentage points); negative values favor \ours{}. The two rows compare Qwen3-VL-Plus and Gemini~2.5 Pro, respectively. Dots represent individual WSIs; diamonds show mean differences, with 95\% confidence intervals from 5,000 WSI-level bootstrap resamples. Labels give two-sided paired Wilcoxon signed-rank $P$ values with Holm correction for three model pairs per group. Filled diamonds indicate adjusted $P<0.05$. The first plot summarizes all 457 WSIs. \textbf{d}, Mean report-preparation time for fully manual and AI-assisted workflows in 248 paired WSIs from four centers. Colors identify centers. Arrows connect manual (open circles) to AI-assisted times (filled circles). FJCH values include post hoc subtraction of platform network latency; without this adjustment, AI-assisted time was 0.2\% longer ($P=0.956$). Two-sided paired Wilcoxon signed-rank $P$ values for the displayed comparisons are 0.109 (SXCH), 0.300 (FJCH), $8.8\times10^{-4}$ (NBPC) and $1.2\times10^{-3}$ (SSPH).  \textbf{e}, Blinded report-quality comparisons grouped by the report preparers' years of practice: 0--5 years (SXCH, n~=~60), 5--15 years (NBPC, n~=~78) and 15 years or more (FJCH, n~=~59 and SSPH, n~=~52), from left to right. At each center, all reports were scored by one senior pathologist from another center who had not prepared them. Radar plots show mean reviewer-assigned scores (0–5). Overall denotes overall impression; Accuracy, diagnostic accuracy; Description, microscopic-description completeness and accuracy; Consistency, logical consistency between microscopic description and final diagnosis; Terminology, linguistic clarity and terminology standardization. For the 15+ years group, the center-level means and preference proportions of FJCH and SSPH are averaged with equal weight. Bars show reviewer preference proportions, with percentage labels rounded to whole numbers.}
    \label{fig:clinical_results}
\end{figure*}

\heading{Model confidence prioritizes rare liver carcinomas for enhanced review}

Combined hepatocellular--cholangiocarcinoma (cHCC-CCA) can resemble hepatocellular carcinoma (HCC) on histology, and the distinction may become apparent only on examination of the resection specimen~\cite{gera2017chcc,beaufrere2021chcc}. This raises a practical question for model-assisted review: when \ours{} labels an uncommon liver carcinoma as HCC, can its confidence still indicate that the slide warrants closer inspection? We examined this question in 100 whole-slide images (WSIs) enriched for cHCC-CCA and intrahepatic cholangiocarcinoma (iCCA), then tested the same confidence cutoff in 1,000 WSIs from an HCC-dominant archive (Methods~\ref{m:triage}). In this retrospective analysis, confidence alone determined the proposed review route; both routes retained pathologist verification.


The exploratory cohort comprised 70 HCC, 20 cHCC-CCA and 10 iCCA WSIs. When the evidence did not support a specific tumor origin or subtype, the model could return a broader diagnosis, shown as Other (Supplementary Note~\ref{note:confidence_prompts}). We pooled cHCC-CCA and iCCA as rare carcinomas. The model labeled 20 of the 30 rare carcinoma slides as HCC, including 13 of the 20 cHCC-CCA and 7 of the 10 iCCA slides, and labeled only one cHCC-CCA slide as cHCC-CCA (Fig.~\ref{fig:confidence_triage}a). Mean confidence was lower for rare carcinomas than for HCC (0.656 versus 0.738, Fig.~\ref{fig:confidence_triage}b). For exact diagnosis-group agreement, the expected calibration error was 0.080 and the Brier score was 0.216 (Fig.~\ref{fig:confidence_triage}c).
At the 0.75 cutoff, 53 of 100 exploratory slides were assigned to enhanced review, including 25 of the 30 rare carcinoma slides (83.3\%) and 16 of the 20 that the model had labeled HCC. (Fig.~\ref{fig:confidence_triage}d).

We applied the 0.75 cutoff unchanged to a test cohort of 1,000 WSIs. The two cohorts came from the same HCC-dominant archive and shared no pathology IDs. Report-derived reference groups comprised 977 HCC slides and 23 rare carcinoma slides, including 21 cHCC-CCA and two cholangiocarcinomas. The rule assigned 209 of 1,000 slides (20.9\%) to enhanced review (Fig.~\ref{fig:confidence_triage}e). This route captured 17 of 23 rare carcinoma slides (73.9\%, 95\% Wilson CI 53.5--87.5\%), including 16 of 21 cHCC-CCA slides (76.2\%) (Fig.~\ref{fig:confidence_triage}f). Rare carcinomas made up 8.1\% of the enhanced-review subset and 0.76\% of the routine subset, a 10.7-fold enrichment. Among the 12 rare carcinoma slides that the model labeled HCC, 10 were assigned to enhanced review (Fig.~\ref{fig:confidence_triage}g). Rare carcinomas also remained enriched after grouping slides by pathology ID (Supplementary Table~\ref{tab:confidence_pathology_id}).

\begin{figure*}[!tp]
    \centering
    \includegraphics[width=180mm]{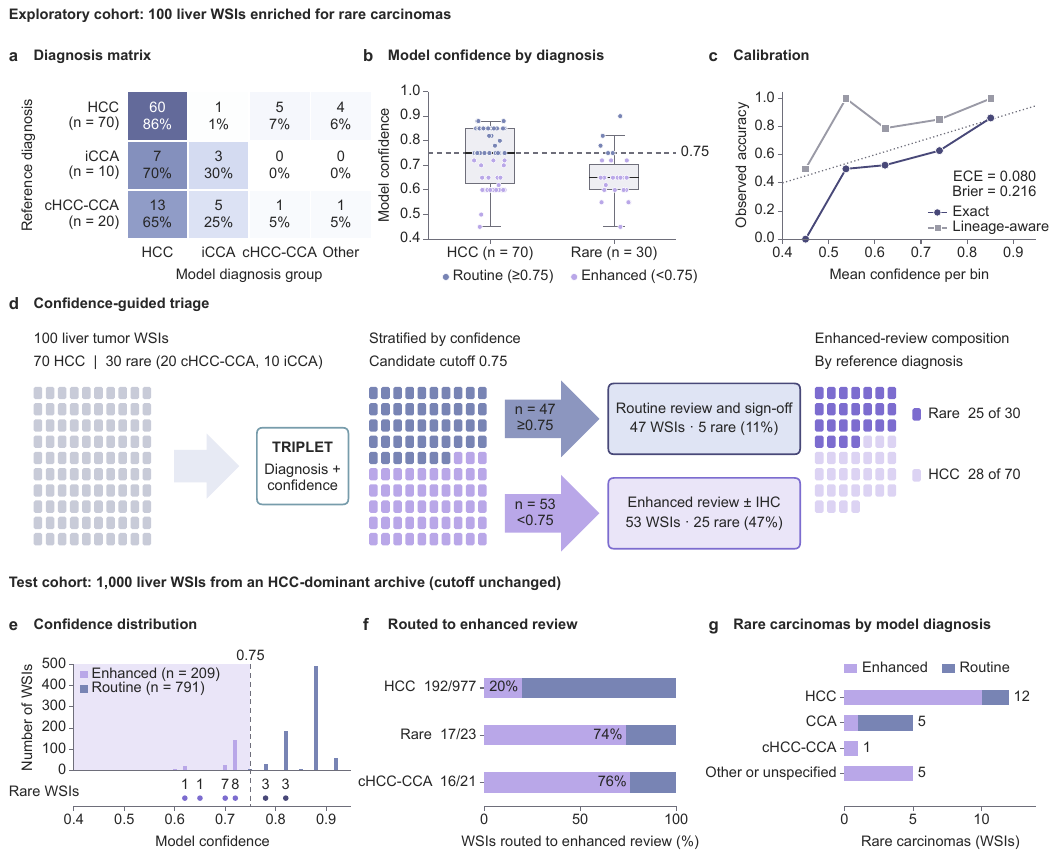}
    \captionsetup{font=footnotesize}
    \caption{\textbf{Confidence-guided review of rare liver carcinoma slides.} \textbf{a--d}, Exploratory cohort of 100 WSIs from hepatocellular carcinoma (HCC, 70), combined hepatocellular--cholangiocarcinoma (cHCC-CCA, 20) and intrahepatic cholangiocarcinoma (iCCA, 10). Two inpatient identifiers accounted for the 10 iCCA slides. cHCC-CCA and iCCA were pooled as rare carcinomas. \textbf{a}, Reference and model diagnosis groups. Cells show WSI counts and row percentages. When the evidence did not support a specific tumor origin or subtype, the model could return a broader diagnosis outside the three reference groups; these are shown as Other. \textbf{b}, Model confidence in the final WSI diagnosis, grouped by reference diagnosis. Points represent individual WSIs. Boxes show the median and interquartile range, with whiskers extending to the most extreme observations within 1.5$\times$ that range. The dashed line marks the 0.75 triage cutoff; slides scoring below it were assigned to enhanced review. The HCC median coincides with the cutoff because 14 of the 70 HCC slides scored exactly 0.75; these slides were assigned to routine verification. \textbf{c}, Exploratory reliability curves for exact and lineage-aware diagnosis-group agreement. Each marker shows the mean score and observed agreement within a confidence bin. The dotted diagonal denotes perfect calibration. Expected calibration error (ECE) and the Brier score use exact agreement. \textbf{d}, Proposed routing at 0.75. Slides below the cutoff enter enhanced review, with immunohistochemistry (IHC) as needed. Other slides enter routine verification. Boxes show route sizes and rare carcinoma counts and proportions. The right-hand icons show enhanced-review slides by reference group. \textbf{e--g}, Fixed-cutoff testing in 1,000 WSIs from an HCC-dominant archive (687 pathology IDs). Report-derived groups comprised 977 HCC, 21 cHCC-CCA and 2 CCA WSIs. \textbf{e}, Bars show WSI counts at observed confidence scores. Shading marks scores $<0.75$. In the separate strip, dots mark scores observed among rare carcinomas, and the numbers above them give the rare WSI count at each score. \textbf{f}, Proportion assigned to enhanced review by reference group. The pooled rare group includes cHCC-CCA. \textbf{g}, Counts of rare carcinoma slides by model diagnosis group and route. CCA denotes cholangiocarcinoma. Other or unspecified pools the remaining predictions. Blue denotes routine verification and lilac denotes enhanced review in \textbf{b} and \textbf{d--g}. Routing was retrospective, and both proposed routes retained pathologist verification.}

    \label{fig:confidence_triage}
\end{figure*}

\endgroup

\section{DISCUSSION}
TRIPLET links observations of the same lesion at three magnifications to a diagnostic rationale. Iterative synthesis and pathologist review expanded the training corpus 8.2-fold to 17,629 pathways. The resulting model reached 77.3\% accuracy on Triplet-VQA, and pathologists made fewer edits to its drafts than to those of either comparator across nine centers.

Pathology foundation models learn visual representations of patches and slides~\cite{chen2024uni,vorontsov_foundation_2024,xu2024provgigapath}. Multimodal systems link these representations to captions, reports and clinical dialogue~\cite{lu2024conch,lu2024pathchat,vorontsov_end--end_2026}. Pathway supervision adds an explicit link between tissue architecture, regional organization and cellular morphology. \ours{} ranked first on correspondence, confirmation and localization, with a 14.7-percentage-point lead over the next model on confirmation. Using the same source images and descriptions, the best independent ROI--caption control reached 60.6\%, 16.7 points below \ours{}.

Pathologists can check the selected region, its description and the conclusion against the slide. In the illustrated breast case, three paths supported the reference cancer type, and the report raised the possibility of an in situ component documented at sign-out (Fig.~\ref{fig:report_examples}).

Across 457 slides, the mean item edit rate for \ours{} was 13.6 percentage points lower than for Qwen3-VL-Plus and 6.2 points lower than for Gemini~2.5 Pro. Assisted reports took significantly less time at NBPC and SSPH. At FJCH, unadjusted assisted time was 0.2\% longer than manual time before the post hoc network-latency adjustment. Blinded overall-impression scores increased at three centers and were equal at FJCH. At FJCH, description completeness increased and terminology scores decreased (unadjusted $P=0.034$ for each). One senior reviewer scored each center, so the center comparisons also reflect differences between readers.

Pathologists checked the link between each description and its field of view before approving a pathway for training. The character modification rate for captions fell from 27.8\% in the first review round to 12.9\% in the fifth. This records how much text reviewers changed across rounds.

In autonomous diagnosis, \ours{} identified the reference cancer type in 158 of 160 slides, compared with 147 for Gemini~2.5 Pro and 145 for Qwen3-VL-Plus (Methods~\ref{m:autonomous}).

In the retrospective liver test cohort, low confidence identified 17 of 23 slides with report-defined rare carcinomas, including 10 of 12 labeled HCC by the model (Fig.~\ref{fig:confidence_triage}g). Six rare carcinoma slides went to routine verification. Enrichment persisted when slides were grouped by pathology ID (Supplementary Table~\ref{tab:confidence_pathology_id}). Both cohorts came from one archive. Test reference groups came from sign-out reports without separate slide-level adjudication. Both routes retain pathologist review. The study measured retrospective case routing. Workload and changes in diagnostic decisions were not recorded.

The synthesis rounds covered five common organ systems, and clinical evaluation took place in tertiary centers. Prospective studies with multiple readers per center could measure the effects of report assistance across less common entities and practice settings. For diagnoses requiring ancillary tests, linked immunohistochemistry, molecular findings and clinical history could extend the H\&E pathways.

The verified pathways provide both training examples and an output that pathologists can review against the source slide.

\section{METHODS}
\mheading{Multi-scale diagnostic pathway data}\label{m:data}

\mhheading{Pathway representation}\label{m:pathway_rep}

The unit of supervision in TRIPLET is a diagnostic pathway: a sequence of spatially aligned regions of interest (ROIs) that follows one lesion from low to high magnification, together with the reason for each magnification step, the morphology observed at each step and the way these observations support a diagnosis. We represent a pathway as
\[
T = (I, R, C, \Theta),
\]
where \(I = (I^{10\times}, I^{40\times}, I^{200\times})\) are ROIs extracted from the same lesion region at low, intermediate and high magnification; \(R = (R^{10\times}, R^{40\times}, R^{200\times})\) are scale-selection reasons, stating why the 10$\times$ field was prioritized and why the view moved to each higher-magnification field; \(C = (C^{10\times}, C^{40\times}, C^{200\times})\) are scale-specific captions; and \(\Theta\) is the integrated cross-scale reasoning, consisting of a path description that links the three observations and a short path summary that states the diagnostic conclusion. Each pathway therefore carries eight editable text fields (three reasons, three captions, one path description and one path summary), and each ROI is stored with its magnification level and bounding box in WSI coordinates (Supplementary Fig.~\ref{fig:edf_triplet_record_format} and Supplementary Data~1). Unlike datasets that sample patches independently, this representation preserves spatial correspondence across scales and makes every transition between magnifications explicit.

Scale-specific content was defined with pathologists and used for both drafting and review. At 10$\times$, captions describe global tissue architecture, lesion distribution and structural organization; at 40$\times$, glandular patterns, stromal interaction, necrosis and invasion-related morphology; and at 200$\times$, cytological features such as nuclear atypia, mitotic activity, chromatin distribution and inflammatory infiltrates. The path description states how the observation at one magnification motivated inspection at the next and how the three observations together support the final interpretation.

\mhheading{Physical field-of-view definition and ROI extraction}\label{m:fov}

The 10$\times$, 40$\times$ and 200$\times$ values are operational magnifications defined by the physical tissue field of view (FOV) selected for each ROI, rather than by scanner objective power or pyramid level. FOV is calculated from the level-0 bounding box and slide micrometres-per-pixel metadata. For a nominal 40$\times$ scan at $0.25\,\mu$m per pixel, the corresponding square fields measure 4.48, 1.12 and 0.224\,mm per side; all are cropped from level 0 and resized to $1{,}024\times1{,}024$ pixels. The numerical definition, slide-specific calibration and limits of comparison across scan settings are detailed in Supplementary Note~\ref{note:fov} and illustrated in Supplementary Fig.~\ref{fig:physical_fov}.

\mhheading{Data sources}\label{m:data_sources}

The TCGA pathway corpus was built from diagnostic H\&E-stained whole-slide images (WSIs) of The Cancer Genome Atlas, accessed through the NCI Genomic Data Commons~\cite{weinstein2013tcga,heath2021gdc}. Seed data comprise all expert-curated supervision that did not originate from the iterative loop. They consist of (i) 2,156 pathways (6,426 ROI images) from 301 TCGA WSIs across 16 organ systems, written de novo by pathologists following the review criteria in Methods~\ref{m:review}, of which 42 contain only 10$\times$ and 40$\times$ ROIs; (ii) 439 multi-magnification cases (1,581 images) spanning 18 organ systems, derived from the clinical pathology atlas \textit{Linchuang Binglixue Dianxing Anli Zhenduan Tupu}~\cite{ying2023atlas}; and (iii) 1,563 image--caption pairs from 223 WSIs in the publicly released Pathology-CoT dataset~\cite{wang_pathology-cot_2026}, comprising 155 colorectal and 68 dermatopathology WSIs. Atlas-derived data are used for model training only and are not redistributed.

The iterative rounds used TCGA diagnostic slides from five organ systems (breast, colorectum, liver and intrahepatic bile ducts, lung and stomach; TCGA-BRCA, COAD, LIHC, LUAD, LUSC and STAD). The additional review rounds that were used only for the annotation-quality analysis (rounds 4 and 5; Methods~\ref{m:annotation_quality}) also included gastric slides from CPTAC-STAD~\cite{cptac2026stad} and colorectal slides from IMP-CRS-2024~\cite{neto2024impcrs}.

In total, the TCGA pathway corpus comprises 1,865 WSIs and 17,629 pathologist-verified pathways (2,156 seed pathways and 15,473 pathways verified in rounds 1--3) across 16 organ systems, corresponding to 52,845 ROI images. Each pathway contains one 10$\times$, one 40$\times$ and one 200$\times$ ROI from the same lesion region, except 42 seed pathways that contain only 10$\times$ and 40$\times$ ROIs. Lung and breast contribute the largest numbers of pathways (5,795 and 4,588, respectively), while long-tail organs remain represented through smaller verified cohorts (Supplementary Fig.~\ref{fig:edf_triplet_corpus_diversity}). The atlas-derived cases and Pathology-CoT pairs extend coverage to organ systems absent from the TCGA corpus, including skin, bone and joint, the male genital system, peritoneum, and the ear and eye.

\mhheading{Candidate pathway generation}\label{m:candidate_generation}

Candidate pathways were generated by a hierarchical WSI traversal that follows the order in which a pathologist inspects a slide. In every round, the 10$\times$ fields were selected by the general-purpose vision--language model Qwen3-VL-Plus~\cite{bai2025qwen3vl}; the 40$\times$ and 200$\times$ fields were selected, and all text, including the scale-selection reasons for the 10$\times$ fields, was drafted by the model fine-tuned in the previous round (Methods~\ref{m:loop}). First, a WSI thumbnail of up to 2,000 pixels was described without inferring tissue origin or diagnosis. Second, a tissue mask was obtained by HSV thresholding and morphological operations, and K-means clustering of tissue coordinates proposed candidate centers for 10$\times$ fields; candidates dominated by background, adipose tissue or edges were discarded on the basis of tissue fraction, white or adipose fraction and edge density. Qwen3-VL-Plus ranked the remaining candidates by diagnostic value and returned the top-ranked 10$\times$ fields. Third, within each ROI the previous-round model proposed where to inspect at the next magnification (10$\times$ to 40$\times$, then 40$\times$ to 200$\times$) and gave the reason for the transition. The proposed location was mapped back to WSI coordinates, candidate crops were checked for tissue content with thresholds that increased with magnification (minimum tissue fraction 0.02, 0.04 and 0.06 at 10$\times$, 40$\times$ and 200$\times$) and ranked for focus and tissue quality, and the neighborhood was searched further when no candidate passed. Fourth, captions were drafted with magnification-specific prompts that restricted the text to visible structures and excluded diagnostic statements. Finally, the path description (approximately 50 words) and the path summary were drafted from the three reasons and captions. Prompt templates were organ-specific: they listed the regions to prioritize in each organ and common confounders to avoid, such as marker ink, lymphoid follicles and regularly arranged normal glands, and instructed the model not to equate hyperchromasia with malignancy (Supplementary Note~\ref{note:prompts}; the complete templates are provided in Supplementary Data~2). For every WSI, the model version, prompts, code version and parameters were recorded with the output.

\mhheading{Pathologist review and approval}\label{m:review}

Drafts were imported into a web-based annotation platform and reviewed pathway by pathway. Every candidate pathway was assessed by a pathologist against three criteria: whether the selected inspection pathway is diagnostically meaningful, whether each reason and caption is supported by the corresponding field of view at the stated magnification, and whether the path description and summary are consistent with all three views. Reviewers accepted or edited each of the eight fields, correcting unsupported findings, hallucinated structures, incorrect scale attribution and inconsistent conclusions; they could record error types and comments at each step, assigned a 1--5 pathway-quality score and approved the pathway. The approved text replaced the draft field by field and is the only text used as supervision: raw model generations are never used as training targets. Pathways were not excluded on the basis of their quality score, which served the quality analyses described below rather than as a filter. Seed pathways were written de novo under the same criteria, whereas pathways from the iterative rounds were produced by revising model drafts. This protocol defines pathologist verification throughout the study and was applied unchanged in every round.

\mhheading{Dataset composition and partitioning}\label{m:partition}

The TCGA corpus comprised 17,629 verified diagnostic pathways from 1,865 WSIs. After the test slides were held out, 16,667 pathways were available for training. Training also used 439 cases from the published pathology atlas, 1,563 Pathology-CoT image--caption pairs and question--answer pairs from the Triplet-VQA training split. Each source contributes a distinct capability. The TCGA pathways teach the model to describe each magnification and integrate the observations into a diagnosis, the capability used to draft pathways and reports. The atlas cases extend organ and diagnosis coverage beyond the TCGA corpus (Methods~\ref{m:data_sources}). The Pathology-CoT pairs provide single-image descriptions, matching the single-image question answering and ROI classification settings. The Triplet-VQA questions train the model to answer targeted questions that require evidence from aligned views at all three magnifications.

Triplet-VQA was derived from 4,815 aligned ROI triplets on 496 round-3 TCGA WSIs. Each triplet contributed one question in each of five reasoning dimensions, yielding 24,075 questions. The training split comprised 16,845 questions from 3,369 triplets on 347 WSIs. The validation split comprised 2,420 questions from 484 triplets on 50 WSIs, and the test split comprised 4,810 questions from 962 triplets on 99 WSIs. The three splits were disjoint at the WSI level. The validation split was used to monitor training. All 397 WSIs in the Triplet-VQA training and validation splits were also included in the round-3 pathway training corpus. The 99 test WSIs and all pathways and questions derived from them were held out from model training.

\mheading{Pathologist-gated iterative training}\label{m:training}

\mhheading{Iterative synthesis loop}\label{m:loop}

Rather than training \ours{} once on a fixed corpus, we alternate supervised fine-tuning with model-drafted, pathologist-verified expansion of the corpus, so that the model and the corpus co-evolve. Let \(\mathcal{D}_0\) denote the seed data and \(M_0\) the model fine-tuned on \(\mathcal{D}_0\). In round \(t\), candidate pathways are generated for a fresh pool \(\mathcal{U}_t\) of unannotated TCGA WSIs with the procedure of Methods~\ref{m:candidate_generation}, in which the current model \(M_{t-1}\) drafts all text and selects the 40$\times$ and 200$\times$ fields within the 10$\times$ fields proposed by Qwen3-VL-Plus; pathologists review every candidate, and the approved pathways are added to the corpus:
\[
\mathcal{D}_{t}
=
\mathcal{D}_{t-1}
\cup
\mathrm{Review}\left(
\mathrm{Generate}(M_{t-1}, \mathcal{U}_t)
\right),
\]
after which the model is fine-tuned on \(\mathcal{D}_t\) to obtain \(M_t\). \(\mathrm{Review}(\cdot)\) is a mandatory gate rather than a filtering heuristic: every candidate is reviewed field by field before it enters \(\mathcal{D}_t\), so self-generated content cannot accumulate in the corpus without pathologist endorsement. No WSI from the public benchmarks or the clinical-evaluation cohorts enters the loop.

Three rounds contributed to the evaluated model. Round 1 covered 473 WSIs (4,726 pathways) from breast, colorectum, liver, lung and stomach; round 2 covered 595 WSIs (5,932 pathways) from breast and lung; and round 3 covered 496 WSIs (4,815 pathways) from all five organs, of which the 99 test WSIs (962 pathways) reserved for Triplet-VQA were excluded from training. Together with the 2,156 seed pathways, these rounds form the 17,629-pathway verified TCGA corpus. Excluding the 962 Triplet-VQA pathways leaves 16,667 TCGA training pathways (2,156 seed pathways and 14,511 loop-derived pathways). The 14,511 loop-derived pathways used for training account for 77.7\% of the 18,669 samples from TCGA pathways, atlas cases and Pathology-CoT. Batches drafted and reviewed after the training data were locked were not used to train the evaluated model; the first two of these (rounds 4 and 5) enter only the annotation-quality analysis.

\mhheading{Supervised fine-tuning}\label{m:sft}

Each TCGA pathway and atlas case is serialized as a multi-turn dialogue that follows the order of inspection. In the early turns, the model is prompted to describe the observations at each magnification; in the final turn, it integrates the scale-specific observations into a cross-scale reasoning response. Scale-specific content is delimited by added scale tokens (\texttt{<low>}, \texttt{<mid>} and \texttt{<high>}), and reasoning-oriented outputs follow the format
\[
\langle think \rangle r \langle /think \rangle
\langle answer \rangle a \langle /answer \rangle,
\]
where \(r\) is the reasoning process and \(a\) the final answer or diagnostic conclusion. Because each turn is conditioned on the scales already observed, the model learns to update its interpretation as low-magnification architecture, intermediate-magnification structure and high-magnification cytology become available. Pathology-CoT image--caption pairs, which lack aligned multi-magnification views, are serialized as single-image description samples. In every case, the training target is pathologist-approved or expert-authored text.

For Triplet-VQA training, each example paired the three aligned ROIs of a diagnostic pathway with one question and its reference answer. Supplementary Note~\ref{note:pathway_training_example} and Supplementary Data~5 provide an example of a pathway training record with its serialized messages and original ROI inputs.

\ours{} was initialized from Qwen3.5-9B~\cite{qwen2026qwen35} and trained with low-rank adaptation (LoRA~\cite{hu2022lora}; rank 16) applied to the attention and feed-forward projections of the language model and to the feed-forward layers of the vision encoder. Because scale and reasoning tokens were added to the vocabulary, the token-embedding and output layers were trained in full. The documented corpus comprised 16,667 TCGA pathways, 439 atlas cases and 1,563 Pathology-CoT pairs (18,669 in total). The training configuration also lists Triplet-VQA training examples and a de-identified dermatology dataset. The archived configuration does not establish their sample counts, overlap with the documented corpus or membership in the deployed checkpoint. The training schedule specified 10 epochs with a learning rate of \(2.0\times10^{-5}\), a cosine schedule with 50 warm-up steps, a per-device batch size of 1 with 16 gradient-accumulation steps, bf16 precision, gradient checkpointing and DeepSpeed ZeRO stage 2~\cite{rajbhandari2020zero}, on four NVIDIA RTX 4090 GPUs with 48 GB memory each. The autonomous-diagnosis and liver-triage workflows used the merged weights from optimization step 2,600 (approximately 4.81 epochs). Input sequences were truncated at 2,048 tokens, and each image was resized to at most 262,144 pixels. A random 5\% of samples was held out to monitor validation loss.

\mhheading{Annotation-quality analysis and reviewer calibration}\label{m:annotation_quality}

The annotation-quality analysis covers review rounds 1--5, including rounds 4 and 5 reviewed after the training data were locked, and is analyzed separately from the rounds 1--3 corpus used to train the evaluated model. The character-level modification rate is defined as $\sum_i d(x_i, y_i) / \sum_i \max(|x_i|, |y_i|)$, where $x_i$ and $y_i$ are the model draft and the pathologist-approved text of field $i$, $d$ is the Levenshtein distance and $|\cdot|$ is length in characters. Sums run over all fields in the unit of analysis, so rates are micro-averaged and longer fields carry proportionally more weight. Fields whose draft length exceeded a field-specific cap, set at the 99th percentile of draft length, were excluded so that runaway generations could not dominate a round. Pathway quality uses the pathologists' 1--5 ratings. Figure~\ref{fig:data_annotation_pipeline}b,c shows pooled round-level summaries, with edit-rate and quality-score sample sizes reported separately in the caption. These counts are taken from the review-platform exports, which record every completed review, and therefore differ slightly from the numbers of verified pathways in each round's corpus files (for round 3, 4,935 reviewed pathways with edit-rate data versus 4,815 verified pathways, 962 of which were held out for Triplet-VQA).

Reviewer calibration used 90 identical pathway drafts from nine WSIs, each reviewed by eight annotators. Quality scores were complete for all eight annotators on 67 pathways. Single-rater absolute agreement was assessed using a two-way random-effects intraclass correlation coefficient, ICC(2,1). ICC(2,1) was 0.31 for quality scores and 0.53 for the combined character-level modification rate across scale-selection reasons and captions. These annotators covered 14.6\% of the main five-round pathways and did not include the four highest-volume annotators; their agreement estimates therefore do not represent the entire corpus. The shaded calibration bands denote consensus plus or minus one standard deviation of the annotator effect and were not training-inclusion criteria.

To assess changes in reviewer and organ composition, we fitted pathway-level models with round, annotator and organ as categorical effects. Quality scores used ordinary least squares, whereas combined modification rates used weighted least squares with the character denominator as weight. Marginal means held reviewer and organ composition at the pooled distribution, with standard errors clustered by WSI. Adjusted mean quality increased from 3.86 to 4.07 between rounds 1 and 5, while the adjusted combined modification rate decreased from 25.2\% to 16.4\%. These estimates describe associations across rounds and do not isolate a causal effect of model updating.

\mhheading{Training-format, magnification and data-scale ablations}\label{m:ablations}

To test whether the Triplet-VQA gains arise from the pathway format rather than from the amount of image--text supervision alone, we trained caption-mode variants that used the same training-partition source corpus as \ours{} but decomposed each pathway into independent ROI--caption pairs. Each sample contained one ROI and its scale-specific description, without the aligned 10$\times$--40$\times$--200$\times$ sequence or the integrated reasoning target. The all-scale variant used ROI--caption pairs from all three magnifications, and three further variants each removed one magnification (10$\times$--40$\times$, 10$\times$--200$\times$ and 40$\times$--200$\times$). All variants used the same backbone, optimization recipe and training schedule as \ours{}, excluded all held-out benchmark, downstream and clinical-validation data, and were evaluated on the same Triplet-VQA questions (Supplementary Table~\ref{tab:scale_vqa}).

The cumulative TCGA training subsets specified for the data-scale comparison contained 6,882 pathways (seed data and round~1), 12,814 pathways (seed data and rounds~1--2) and 16,667 pathways (seed data and rounds~1--3). All three runs used the Qwen3.5-9B backbone. We evaluated each ablation on the same 4,810 held-out questions. Dimension-specific and overall 95\% confidence intervals used 10,000 bootstrap resamples of questions within each dimension (Methods~\ref{m:stats}). The overall comparison of the seed-plus-round-1 run with the final model used an exact paired permutation test that exchanged the two models within each WSI. The remaining comparisons with the final model used two-sided exact McNemar tests.

\mheading{Evaluation}\label{m:evaluation}

\mhheading{Overview}\label{m:eval_overview}

We evaluated \ours{} at three levels of increasing clinical realism. First, cross-scale reasoning was assessed with 4,810 Triplet-VQA questions. Second, transfer to standard pathology tasks was assessed without task-specific fine-tuning on three ROI and three whole-slide classification datasets. Third, clinical evaluation used an external cohort from nine centers: model-only diagnostic reports for 160 WSIs under two input conditions; the editing burden of diagnostic paths drafted by three models on 457 WSIs (Study~1); paired report-preparation time on 248 WSIs at four centers (Study~2); and blinded review of 249 matched report pairs at four centers (Study~3). Confidence-guided triage was evaluated retrospectively in an exploratory cohort of 100 liver WSIs and a test cohort of 1,000 liver WSIs from the same archive. Unless otherwise specified, all evaluation data were excluded from pathway construction, candidate generation and model training.

\mhheading{Baselines and inference protocol}\label{m:baselines}

We compare \ours{} against general-domain, medical and pathology-specific vision--language models. General-domain baselines include Qwen2.5-VL-7B, Qwen3.5-9B (the base model for \ours{}), and the proprietary API models Qwen3-VL-Plus~\cite{bai2025qwen3vl} and Gemini~2.5 Pro~\cite{comanici2025gemini25}. Medical comparators include QoQ-Med-VL-7B~\cite{dai2025qoqmed}, OctoMed-7B~\cite{ossowski2025octomed}, HuatuoGPT-V-7B~\cite{chen2024huatuogptvision} and Lingshu-7B~\cite{lasa2025lingshu}, which support medical image understanding and biomedical reasoning. Pathology-specific baselines include Quilt-LLaVA~\cite{zhang2023quiltllava}, CLOVER~\cite{chen2025clover}, Patho-R1-7B~\cite{zhang2025patho} and PRISM2~\cite{vorontsov_end--end_2026}, which are optimized for pathology image understanding, report generation or pathology reasoning and therefore provide the most relevant comparison for the proposed cross-scale paradigm. In the editing-burden study (Study~1), \ours{} was compared with the proprietary models Qwen3-VL-Plus and Gemini~2.5 Pro~\cite{comanici2025gemini25}.

For the baselines shown in Fig.~\ref{fig:benchmark_results}, PRISM2, Lingshu-7B and Patho-R1-7B used greedy decoding with a default limit of 1,024 new tokens. The Qwen3.5-9B base model used a temperature of 0.0 with thinking enabled and a default limit of 16,384 new tokens. The API scripts requested Qwen3-VL-Plus and Gemini~2.5 Pro, with temperature left at the respective provider defaults.

For all benchmark tasks, models were prompted to return a reasoning process and a final answer in the format
\[
\langle think \rangle r \langle /think \rangle
\langle answer \rangle a \langle /answer \rangle.
\]
Only the answer field was scored: the selected option was compared with the ground truth by exact match, with all questions or samples of the evaluated set in the denominator.

\mhheading{Cross-scale reasoning: Triplet-VQA}\label{m:tvqa}

In the held-out Triplet-VQA benchmark, each multiple-choice question is paired with the three aligned ROIs (10$\times$, 40$\times$ and 200$\times$) of one held-out pathway, so that answering requires integrating evidence across magnifications of the same lesion. It comprises 4,810 multiple-choice questions, 962 in each of five reasoning dimensions, drawn from the 962 pathways of the 99 round-3 test WSIs (one question per pathway in each dimension), which were excluded from training and cover five organs: lung (23 WSIs), liver and intrahepatic bile ducts (21), colorectum (20), stomach (20) and breast (15). To construct it, we applied our previously described cross-scale question-generation framework~\cite{phan2026enhancing} to these pathways and generated a new question set: the scale-specific findings of each held-out pathway were decomposed into question units, multiple-choice questions were generated under cross-scale reasoning constraints, questions answerable from text alone or containing semantic cues to the answer were filtered out, and pathologists verified that the retained questions depended on visual evidence. All ROIs from the same WSI remain within a single split.

The five dimensions, defined in that work~\cite{phan2026enhancing}, are: \textbf{correspondence}, identifying the same pathological structures and patterns across magnifications, which requires linking low-magnification tissue organization with intermediate- or high-magnification evidence; \textbf{confirmation}, judging whether higher-magnification findings support, refine or contradict hypotheses formed at lower magnification; \textbf{localization}, associating diagnostically relevant subregions across scales; \textbf{explanation}, linking morphological observations with pathological interpretation; and \textbf{diagnosis}, synthesizing multi-scale evidence into a unified diagnostic conclusion. We report exact-match accuracy for each dimension, computed with all questions in that dimension as the denominator, together with the unweighted mean of the five dimensions; results for the base model and the training-format variants are given in Supplementary Table~\ref{tab:scale_vqa}. Each model received the same question, four options and fixed instruction (Supplementary Note~\ref{note:prompts}).
Models with native multi-image support received the three ROIs as separate images in one prompt, whereas PRISM2 can take their concatenated Virchow2 tile embeddings as a single visual input~\cite{vorontsov_end--end_2026}.
Supplementary Figs.~\ref{fig:tvqa_A}--\ref{fig:tvqa_E} show one question per dimension and illustrative responses from six models.

\mhheading{Pathology classification}\label{m:single_image}

Classification benchmarks were converted into multiple-choice questions rather than solved with task-specific classification heads, so that all multimodal models share the same input--output format. For each image, the class labels of the dataset form the candidate options \(\mathcal{O} = \{o_1, o_2, \ldots, o_K\}\), where \(K\) is the number of diagnostic categories, and the model receives the image with the prompt ``Classify this pathology image into one of the following categories: \(\mathcal{O}\).'' A prediction is correct if the selected option matches the ground-truth class label. We report accuracy and macro-averaged F1 score; macro-F1 gives equal weight to each class to account for class imbalance.

\mhheading{Public benchmark datasets}\label{m:public_datasets}

\paragraph{Chaoyang} is a colorectal histopathology image classification benchmark collected from Beijing Chaoyang Hospital, China. The dataset contains 6,160 H\&E-stained histopathology image patches at 20$\times$ magnification from four diagnostic categories: adenocarcinoma, adenoma, serrated lesions and normal mucosa~\cite{zhuhard}. The training set contains 1,111 normal, 842 serrated, 1,404 adenocarcinoma and 664 adenoma samples, and the test set contains 705 normal, 321 serrated, 840 adenocarcinoma and 273 adenoma samples. We evaluated a class-stratified subset of 1,071 patches from the test split (420 adenocarcinoma, 353 normal, 161 serrated and 137 adenoma).

\paragraph{Herlev} is a public cervical cytology benchmark for ROI-level classification, originally introduced as the Pap-smear benchmark dataset~\cite{jantzen2005pap}. It contains 917 single-cell Pap smear images collected at Herlev University Hospital, each annotated into one of seven cell categories: three normal epithelial categories and four dysplastic or malignant categories. Because the dataset has no official train--test split, we evaluated a class-stratified subset of approximately 30\% of each class, comprising 274 images (45 carcinoma in situ; 54 mild, 43 moderate and 59 severe dysplasia; and 29 normal columnar, 21 normal intermediate and 23 normal superficial cells). This benchmark provides a fine-grained test of cervical morphology recognition at the single-cell level.

\paragraph{GasHisSDB} is a gastric histopathology benchmark for abnormality detection~\cite{HU2022105207}. Its images were cropped from 2,048$\times$2,048-pixel H\&E-stained images acquired at 20$\times$ magnification into three sub-databases with image sizes of 160$\times$160, 120$\times$120 and 80$\times$80 pixels. Each image is labeled normal or abnormal. Because the dataset has no official train--test split, we formed a 9,856-image test pool by taking 10\% of each class, rounded up, from the 160$\times$160 sub-database (1,313 abnormal and 2,016 normal images) and the 120$\times$120 sub-database (2,481 abnormal and 4,046 normal images). Our evaluation set is a class-stratified 25\% sample of this pool, rounded down within each class, comprising 2,463 images (948 abnormal and 1,515 normal); 1,617 of these images measure 120$\times$120 pixels and 846 measure 160$\times$160 pixels.

\paragraph{CAMELYON-16}
is a benchmark for detecting breast cancer metastases in
haematoxylin and eosin (H\&E)-stained lymph node
sections~\cite{bejnordi2017diagnostic}.
We used the 270 slides in the original challenge training split as
the evaluation cohort for slide-level binary classification.
The evaluation manifest contained 159 slides labelled normal and
111 labelled tumour.

\paragraph{BRACS}
is an H\&E-stained breast histopathology benchmark for classifying
lesions into seven categories at the whole-slide
level~\cite{brancati2022bracs}.
We evaluated 86 slides from the official test partition.
The evaluation set included 7 normal slides, 16 with pathological
benign lesions and 9 with usual ductal hyperplasia.
It also included 11 with flat epithelial atypia, 11 with atypical
ductal hyperplasia, 12 with ductal carcinoma in situ and 20 with
invasive carcinoma.

\paragraph{CPTAC-LUNG}
is a whole-slide benchmark for distinguishing lung adenocarcinoma
from lung squamous cell carcinoma.
We constructed the evaluation set by sampling slides separately
from the CPTAC-LUAD and CPTAC-LSCC
collections~\cite{cptac_luad_tcia,cptac_lscc_tcia}.
The evaluation set contained 445 slides, including 228 lung
adenocarcinomas and 217 lung squamous cell carcinomas.

For models evaluated on thumbnails, we represented each slide
with a single low-resolution JPEG overview.
We capped the longest edge at 1,024 pixels while preserving the
aspect ratio.
The model received the thumbnail and the dataset-specific
multiple-choice options.

\mhheading{External multicenter cohort}\label{m:external_cohort}

To evaluate clinical performance under real-world distribution shift, we assembled an independent external cohort of de-identified whole-slide images and matched sign-out reports from nine partner centers: Liaoning Cancer Hospital \& Institute (LNCH), Shanghai Sixth People's Hospital (SSPH), Shanghai General Hospital (SGH), Shanxi Province Cancer Hospital (SXCH), Fujian Cancer Hospital (FJCH), Peking Union Medical College Hospital (PUMCH), Ningbo Clinical Pathology Diagnosis Center (NBPC), Beijing Chest Hospital, Capital Medical University (BCH) and Eastern Hepatobiliary Surgery Hospital (EHBH). The cohort covers five organ systems: breast, lung, stomach, colorectum and hepatobiliary. Seven centers contributed multi-organ series, whereas BCH contributed lung cases only and EHBH, a hepatobiliary-specialist center, contributed hepatobiliary cases only. Each clinical study is analyzed on its own pre-specified data lock rather than on the cohort as a whole. The Study~1 lock comprises 481 reviewed WSIs, of which 457 met the inclusion criteria of Study~1 (Methods~\ref{m:assisted}): 107 lung, 99 hepatobiliary, 92 colorectal, 87 breast and 72 gastric WSIs (per-center counts in Fig.~\ref{fig:clinical_results}a). The cohort spans heterogeneous scanners, staining protocols and local reporting conventions. None of these cases were used during training, candidate generation or model selection. Within each study, all models receive the same cases, organ information, output schema and decoding settings unless a missing run is explicitly stated.

\mhheading{ROI selection at inference}\label{m:roi_selection}

\ours{} reasons over ROIs rather than over the gigapixel WSI directly, and at inference its ROIs come from one of three sources. In the benchmarks, the ROIs are fixed by the evaluation set: the three aligned ROIs of a held-out pathway in Triplet-VQA and the benchmark-provided images or fields used for classification. When a model must work from a whole WSI without a pathologist, its ROIs are selected and annotated with the same script used for candidate pathway generation (Methods~\ref{m:candidate_generation}). For \ours{}, as in pathway generation, Qwen3-VL-Plus proposes the 10$\times$ fields and \ours{} selects the aligned 40$\times$ and 200$\times$ fields within them and writes all text; each comparison model selects its fields at all three magnifications itself and writes all text. This model-selected setting is used in the autonomous-diagnosis study (Methods~\ref{m:autonomous}; Fig.~\ref{fig:report_examples}), in which no pathologist checks or edits any step; the same script generates the drafts that pathologists revise in Study~1 and the diagnostic paths used for confidence-guided triage (Methods~\ref{m:assisted} and~\ref{m:triage}). In the AI-assisted workflow of Studies~2 and~3, the pathologist instead delineates the ROIs on the PuzzleVision platform, and \ours{} drafts descriptions only for the regions that the pathologist selected (Methods~\ref{m:assisted}; Fig.~\ref{fig:clinical_results}).

\mhheading{Autonomous-diagnosis study}\label{m:autonomous}

The autonomous-diagnosis study (Fig.~\ref{fig:report_examples}) evaluates model-only diagnostic reports under two WSI-level input conditions, with no pathologist interaction, editing or follow-up prompting after the WSI was supplied. The analysis set is a data-locked nine-center multi-organ subset of 160 WSIs with matched clinical reference diagnoses; per-center accuracy and rubric scores are given in Supplementary Tables~\ref{tab:clinical_autonomous} and~\ref{tab:clinical_autonomous_rubric}. Seven centers contributed 20 WSIs each; BCH and EHBH, whose accrued series were organ-restricted at the time of the data lock, contributed 10 WSIs each. Within each center, we sampled WSIs at random while seeking approximate balance across the available organs. The archive contains the 160 final case identifiers and their scores. The archived selection labels reference local-model performance at all nine centers and a rank target at EHBH. The pre-scoring list was unavailable for comparison with the final case identifiers. The subset includes breast (n=46), lung (n=44), stomach (n=32), colorectum (n=22) and hepatobiliary (n=16) cases.

In the TRIPLET-pipeline condition, each model receives the WSI itself and runs the same ROI-selection and annotation script (Methods~\ref{m:roi_selection}): the model selects diagnostically informative regions at 10$\times$, 40$\times$ and 200$\times$ magnification (for \ours{}, the 10$\times$ fields are proposed by Qwen3-VL-Plus, as in pathway generation), writes scale-specific observations and an integrated case-level summary, and then drafts the diagnostic report from its own pathways. Because the script, prompts and output schema are identical across models, differences between models in this condition reflect region selection, scale-specific annotation and report generation together. \ours{}, Gemini~2.5 Pro and Qwen3-VL-Plus were evaluated in this condition. The Qwen3-VL-Plus and Gemini~2.5 Pro thumbnail arms each received a predefined slide overview and the organ-specific output schema. All five model $\times$ input-condition arms were executed on the complete 160-WSI grid, and cases that returned no parsable diagnosis were scored as incorrect rather than excluded. Pathology-specific baselines constrained to single ROIs or limited context are not included because they cannot execute either WSI-level protocol without changing their native input setting. All systems use the same available cases, organ information, diagnostic output schema, temperature, maximum output length and failure-handling rules, and outputs are scored with model and condition identity withheld.

The primary endpoint is basic cancer-type accuracy. Under the standard scoring rule, only the explicitly favored diagnosis in the model's conclusion is evaluated; diagnoses mentioned solely as differentials, candidates for further typing or entities to be excluded receive no credit. A prediction is considered correct when its basic cancer type is semantically equivalent to the clinical reference diagnosis, irrespective of grade, differentiation, growth pattern or component proportion. Generic conclusions such as ``malignant tumor'' or ``primary lung cancer'' are considered incorrect when the reference specifies a histological cancer type.

GPT-4.1 was used as a model- and condition-blinded judge under a pathologist-defined structured rubric. The judge received a slide identifier, the reference and predicted organ labels, the clinical reference diagnosis, the explicitly favored model conclusion and any review recommendation. The evaluated model name, input condition and other model outputs were withheld. The scoring prompt specified a binary basic-cancer-type decision, normalized reference and predicted diagnoses, a brief rationale and component scores. The analysis used the archived scores for all five arms on each of the 160 slides. Supplementary Note~\ref{note:autonomous_prompts} describes report generation and scoring for both input conditions. Supplementary Data~4 provides the report-generation templates, the complete judge system prompt and the judge input template.

At eight centers, the judge compared the predicted basic cancer type with a normalized primary reference label. At EHBH, the ten reference reports included mixed primary liver carcinomas. The scoring policy, recorded as candidate-compatible, credited a compound diagnosis that included the reference entity as a component. The score export does not distinguish candidate-only mentions from favored components. Supplementary Table~\ref{tab:clinical_autonomous} gives results with and without EHBH.

The secondary total diagnostic score is a 0--100 rubric with four components: diagnosis direction (0 or 20 points), basic cancer type (0 or 50 points), histological detail (0--20 points) and case-specific review recommendations (0--10 points). The histological-detail component is awarded only when the basic cancer type is correct and comprises subtype, growth pattern or special type (0--8 points), differentiation or grade (0--6 points), and visible pathological features such as necrosis, invasion, margin or residual-tumor status when verifiable from the reference diagnosis (0--6 points). Recommendation points are awarded only when the diagnostic direction is correct, with credit for clinically relevant further typing, high-power or full-slide review, immunohistochemistry, special stains or clinical correlation; generic boilerplate recommendations receive little or no credit. We report basic cancer-type accuracy and the mean total and component rubric scores for each system across all ground-truth cases (Supplementary Tables~\ref{tab:clinical_autonomous} and~\ref{tab:clinical_autonomous_rubric}).

\mhheading{AI-assisted clinical studies}\label{m:assisted}

In the AI-assisted studies, pathologists reviewed and edited model-generated ROI descriptions or WSI-level drafts when preparing their final reports. Model outputs and pathologist edit histories are used for evaluation only and remain outside model training.

\paragraph{Study 1: Editability of AI-generated diagnostic paths.}

Study~1 compares how much pathologists must revise model-generated cross-scale diagnostic paths before path approval. The design is a randomized complete block design in which the whole-slide image is the block and the center-level data lock is the analysis stratum. On each WSI, \ours{}, Qwen3-VL-Plus and Gemini~2.5 Pro received the same slide, organ information, data pipeline, prompt, output schema and decoding settings, and each independently selected and annotated its own candidate diagnostic paths; no model was given the regions selected by another. The drafts for a slide were then reviewed on the same web-based annotation platform used for pathologist review in the iterative rounds, by the same pathologist, who was blinded to model identity, saw the drafts in randomized order, and edited each draft until it was clinically acceptable.

Nine center-level data locks, one per center, were analyzed. A WSI entered the analysis only when drafts from all three models were present, so that the block was complete, and when every annotation step on that slide was exported with a completed status; exclusion was applied at slide level, so a single unfinished step removed the whole slide from all analyses. This yielded 457 analyzed WSIs out of 481 reviewed (LNCH 49, SSPH 52, SGH 50, SXCH 68, FJCH 71, PUMCH 43, NBPC 78, BCH 26, EHBH 20), reviewed by six pathologists. Draft fields that were empty or that contained a fixed non-response placeholder were excluded from both the numerator and the denominator. Pathologists also assigned a path-level quality score during review; these scores were not used as inclusion criteria.

Editing was quantified at the level of the editable item. Each diagnostic path contributes the eight reviewable fields defined in Methods~\ref{m:pathway_rep}: three scale-selection reasons, three scale-specific ROI captions, one integrated path description and one short path summary. An item was counted as edited when the pathologist-approved text differed from the model draft in any character, and as retained otherwise. The primary endpoint is the editable-item edit rate,
\[
\mathrm{IER} = \frac{\text{number of edited editable items}}{\text{number of editable items}} \times 100\%,
\]
which measures the breadth of revision and does not depend on draft length. IER is computed for each WSI--model pair by pooling the editable items of all of that model's paths on the slide.

\paragraph{Study 2: Reporting efficiency.}

Reporting efficiency was measured on the PuzzleVision annotation platform, on which each whole-slide image was reported twice by the same pathologist under two workflow modes. In the manual mode, the pathologist delineated regions of interest and typed the scale-specific morphological findings without invoking the model, recording low-magnification architecture, intermediate-magnification tissue organization and high-magnification cytological detail in turn, and then wrote the integrated slide-level impression. In the AI-assisted mode, the pathologist delineated regions of interest, invoked our model to draft region-level descriptions and a preliminary integrated impression, and then reviewed and edited each field as needed before confirming it. In both modes, the pathologist subsequently selected the regions to be carried into the report, applied the organ-specific report template prepared in advance for that organ, and produced the formatted report. Text-consolidation and report-formatting utilities were available in both modes; the two arms therefore differ in whether the region-level morphological description and the integrated impression were drafted by the model.

Report-preparation time was defined as the platform-recorded operation time between the explicit start and end of an annotation session for one slide in one mode, with sessions for the same slide and mode summed. A session was treated as a genuine annotation only when the exported log contained at least one annotation region or one annotation-creation event; opening a slide, or accepting a default template without editing, was not counted.

Timing readouts were handled at the center level. A slide entered a center-specific readout only when both the manual and AI-assisted modes had genuine annotation sessions after log audit; slides without a matched pair were excluded from that center's paired analysis. Efficiency was summarized within center as the mean report-preparation time per case in each mode together with the corresponding relative time saving, and matched slide-level times were compared within center using two-sided paired Wilcoxon signed-rank tests. The center-specific paired means, rather than a cross-center pooled estimate, are the quantities shown in Fig.~\ref{fig:clinical_results}d.

\paragraph{Study 3: Blinded report-quality review.}

Blinded report-quality review was analyzed as four center-level readouts whose report preparers differed in years of practice: 0--5 years at SXCH, 5--15 years at NBPC and 15 years or more (director level) at FJCH and SSPH. At each center, all reports were scored by a single senior pathologist from another participating center who had not participated in preparing them; one reviewer scored the SXCH and NBPC reports and another the FJCH and SSPH reports, and no report was scored by more than one reviewer. The design supports within-reviewer paired comparison of the two workflows on the same case, and center-level scores are therefore reported separately rather than pooled. For display, the two centers with preparers of 15 years or more are summarized in Fig.~\ref{fig:clinical_results}e by the unweighted mean of their center-level means and preference proportions.

Reviewers selected an integer from 0 to 5 inclusive for each of five dimensions: diagnostic accuracy, microscopic-description completeness and accuracy, logical consistency between the microscopic description and final diagnosis, linguistic clarity and terminology standardization, and overall impression. For each dimension, 5 indicated a highly accurate report ready for immediate clinical use, 4 an essentially accurate report requiring only minor edits, 3 a report correct in diagnostic direction but with notable omissions or local errors, 2 a partially correct report with issues that could affect clinical judgment, 1 a major diagnostic content error, and 0 an entirely incorrect report. Recorded zero scores were included in the paired analysis. We counted reports with an overall-impression score of 2 or lower. The review interface separately flagged reports with a diagnostic-accuracy score of 2 or lower. In addition, for each matched case, the reader selected the report more suitable for entry into the clinical reporting system, or marked the two reports as equivalent.

\mhheading{Confidence-guided case triage}\label{m:triage}

Both cohorts comprised H\&E-stained liver tumor WSIs from the EHBH pathology archive. The exploratory cohort contained 70 HCC, 20 cHCC-CCA and 10 iCCA slides. The registry contained 70 distinct inpatient identifiers for HCC, 20 for cHCC-CCA and two for the ten iCCA slides. Reference diagnoses and available immunohistochemistry results were withheld from the model in this cohort. Supplementary Table~\ref{tab:confidence_cohort} summarizes the grades, growth patterns, microvascular invasion and background liver recorded in the sign-out reports. Diagnostic difficulty was not annotated at the WSI level.

The HCC-dominant test cohort comprised 1,000 WSIs from 687 pathology IDs. We excluded exploratory slides and any slides sharing a pathology ID with them. The exploratory cohort contained 80 slides scanned in April--June 2021 and 20 in April 2024. The corresponding counts in the test cohort were 990 and 10.

We extracted reference diagnosis groups for the test cohort from the diagnostic reports. Mixed carcinoma took precedence over HCC and cholangiocarcinoma when assigning reference groups. The cHCC-CCA group included report-defined combined and mixed-phenotype carcinomas. These rules yielded 977 HCC, 21 cHCC-CCA and two cholangiocarcinoma WSIs. We used the report-derived groups without additional slide-level adjudication. In both cohorts, cHCC-CCA and cholangiocarcinoma (iCCA in the exploratory cohort) formed the rare-carcinoma reference group. Model diagnoses were mapped separately to HCC, cHCC-CCA, cholangiocarcinoma or other.

Both cohorts used the same diagnostic inference workflow (Methods~\ref{m:roi_selection}). For each WSI, \ours{} structured scale-specific captions using the corresponding ROI images and integrated evidence from three diagnostic paths to generate candidate diagnoses and confidence scores. Routing used the recorded final confidence for the selected diagnosis. Supplementary Note~\ref{note:confidence_prompts} gives the confidence-scoring prompts and describes request validation and score processing.

We chose the cutoff in the exploratory cohort by comparing enhanced-review volume with rare-carcinoma capture at 0.70, 0.75, and 0.80 (Supplementary Table~\ref{tab:confidence_thresholds}). Raising the cutoff from 0.70 to 0.75 added nine slides to enhanced review and captured three more rare carcinoma slides, whereas raising it to 0.80 added 18 slides for the same gain. We fixed 0.75 and applied it unchanged to the test cohort. Slides with scores below 0.75 were assigned to enhanced review. Scores of 0.75 or above were assigned to routine pathologist verification and sign-off. Assignments used only the model score, and reference groups were used to evaluate the resulting subsets. Both proposed routes retained pathologist verification, with ancillary testing considered at the reviewing pathologist's discretion. Assignments were retrospective and did not alter clinical care or model training.

The EHBH series of the external clinical evaluation came from the same archive as the two triage cohorts. It included 26 distinct WSIs (20 in Study~1 and 10 in autonomous diagnosis, with four used in both). Twenty matched the test cohort by pathology ID only. The other six shared a pathology ID with the exploratory cohort, including three identical WSIs. The clinical and triage analyses were conducted separately, and all of these slides were held out of model training.

\mheading{Statistical analysis}\label{m:stats}

For benchmark evaluations, accuracy and macro-F1 are computed with all questions or samples of each evaluated set as the denominator, and we report mean performance across datasets or subsets when appropriate. Unless specified otherwise, 95\% confidence intervals use the 2.5th and 97.5th percentiles of 1,000 bootstrap resamples of the evaluation samples (Supplementary Table~\ref{tab:roi_ci}).

For the Triplet-VQA caption-mode controls and the three data-scale runs in Fig.~\ref{fig:benchmark_results}b,c, overall 95\% intervals used 10,000 bootstrap resamples of questions within the five dimensions. Each replicate combined the five sets of 962 questions to compute overall accuracy. For the seed-plus-round-1 run and the final model in Fig.~\ref{fig:benchmark_results}c, we simulated this bootstrap by drawing the number of correct answers from a binomial distribution within each dimension. For the benchmark model rows in Supplementary Table~\ref{tab:scale_vqa}, including \ours{}, we computed the corresponding percentiles analytically from the sum of five independent binomial counts. Each count has 962 trials and uses that dimension's observed accuracy as its success probability. The question-level intervals treat questions from the same pathway as independent.

Differences between \ours{} and a comparator on the same evaluation set are tested with two-sided paired tests on per-sample predictions: accuracy with the exact McNemar test, which is based on the samples answered correctly by only one of the two models, and macro-F1 with a paired permutation test in which the two models' predictions are exchanged at random within each sample (10,000 permutations).

For the clinical studies, statistical testing is restricted to the predefined endpoints. In the autonomous-diagnosis study, basic cancer-type accuracy is reported as correct cases over all ground-truth cases, with percentages and Wilson 95\% confidence intervals, and the two input conditions are compared within each general-purpose model with the exact McNemar test on paired cases. Mean total diagnostic scores are reported as mean $\pm$ s.d., and rubric components as means, across all ground-truth cases. Because hepatobiliary cases from EHBH were adjudicated against the verbatim reference diagnosis rather than a normalized closed-set label, we repeated the pooled analysis with that center excluded as a sensitivity analysis (Supplementary Table~\ref{tab:clinical_autonomous}).

For editing effort (Study~1), the whole-slide image is the block and the center-level data lock is the analysis stratum, and all primary analyses are conducted within stratum. Because every model on a given slide was reviewed by the same pathologist, annotator composition is exactly balanced across models; paired and unpaired point estimates therefore coincide, and blocking increases precision rather than correcting bias. It follows that within-slide paired differences are comparable across centers, whereas absolute edit rates, which reflect each center's reviewer composition, are not compared between centers. Within each center we first tested for any difference in IER among the three models with a Friedman test using the WSI as block, then compared all three model pairs with two-sided Wilcoxon signed-rank tests on the within-slide IER differences, discarding zero differences, and controlled the family-wise error rate with Holm correction over the three $P$ values obtained in that center. Effect sizes are reported as the mean paired difference with a 95\% percentile confidence interval from a bootstrap that resamples WSIs with replacement (5,000 iterations), together with the win rate, defined as the proportion of slides on which \ours{} required fewer edits. Center-level estimates were reported separately, without random-effects meta-analysis. The ``All centers'' estimate in Fig.~\ref{fig:clinical_results}c applies the same Wilcoxon signed-rank, Holm and bootstrap procedure to all 457 slides, with every slide weighted equally; it is a descriptive summary rather than a meta-analytic pooled effect.

For reporting efficiency (Study~2), per-slide report-preparation times are summarized as mean minutes per case in each mode for each center, and matched slide-level times are compared within center using two-sided Wilcoxon signed-rank tests on paired times (normal approximation with tie and continuity corrections, omitting zero differences). The center-specific paired means are reported without cross-center pooling. We also report the proportion of matched slides on which the AI-assisted report was faster and the median per-slide relative saving, computed as (manual $-$ AI-assisted)/manual time. The FJCH timing analysis includes a post hoc subtraction of platform network latency; without this adjustment, AI-assisted time was 0.2\% longer than manual time ($P=0.956$). For final-report quality (Study~3), AI-assisted and manual scores are summarized separately for each center and scoring dimension as mean $\pm$ s.d. Matched AI-assisted and manual scores are compared using two-sided Wilcoxon signed-rank tests, without adjustment for multiplicity across the five dimensions. Blinded pairwise preferences are summarized as the proportion of matched cases preferring the AI-assisted workflow, rated equivalent or preferring the manual workflow; for directional preference testing, equivalent ratings are excluded, and the remaining AI-assisted versus manual preferences are compared with a two-sided exact binomial test.

The main triage analysis was descriptive and used the WSI as the unit of analysis. In the exploratory cohort, we plotted observed diagnosis-group agreement against mean confidence in five 0.1-wide bins spanning 0.40 to 0.90. The bins included the lower boundary and excluded the upper boundary, except that the final bin included 0.90. From the lowest to the highest bin, the counts were 2, 4, 38, 27 and 29 WSIs. Exact agreement required the predicted and reference diagnosis groups to match. Lineage-aware agreement additionally credited a cHCC-CCA prediction for HCC or iCCA and either single-lineage prediction for cHCC-CCA. Expected calibration error was the mean absolute gap between bin-level mean confidence and exact agreement, weighted by the number of WSIs in each bin. The Brier score was the mean squared difference between confidence and the binary exact-agreement outcome.
%

Rare-carcinoma capture was the proportion of reference rare carcinoma slides assigned to enhanced review. Enrichment was the ratio of the rare-carcinoma proportion in the enhanced-review subset to that in the routine subset. We calculated a 95\% Wilson interval for test-cohort rare-carcinoma capture, as each rare carcinoma slide had a distinct pathology ID. In the sensitivity analysis, we counted each test-cohort pathology ID once. An ID was assigned to enhanced review if any linked slide scored below 0.75. Slides sharing a pathology ID had the same reference group. We compared enhanced-review proportions between rare carcinoma and HCC pathology IDs using a two-sided Fisher's exact test (Supplementary Table~\ref{tab:confidence_pathology_id}).

\heading{Ethics}
This retrospective study was conducted with approval from the relevant institutional review boards or ethics committees at the participating centers. Whole-slide images and associated reports were anonymized before computational analysis. TCGA data and the public benchmark datasets were used in accordance with their data-use terms. The clinician-facing workflow studies evaluated AI-assisted report drafting and revision by pathologists; model outputs did not alter clinical care, and final diagnostic authority remained with the participating pathologists throughout the study.

\heading{Data availability}
The Triplet-VQA test set, comprising 4,810 questions with answer keys and the associated 10$\times$, 40$\times$ and 200$\times$ ROI images from 99 TCGA diagnostic slides, will be made publicly available upon acceptance of the manuscript. TCGA diagnostic whole-slide images are available from the NCI Genomic Data Commons (\url{https://portal.gdc.cancer.gov/})~\cite{weinstein2013tcga,heath2021gdc}. Pathology-CoT~\cite{wang_pathology-cot_2026}, Chaoyang~\cite{zhuhard}, Herlev~\cite{jantzen2005pap} and GasHisSDB~\cite{HU2022105207} are available from their original sources. The pathologist-verified TRIPLET training corpus is available from the corresponding authors upon reasonable request. Atlas-derived training cases cannot be redistributed because of copyright. Whole-slide images, reports and pathologist annotations from the nine clinical centers and the liver cohorts are not publicly available because of patient-privacy regulations and institutional policies; requests for de-identified data should be addressed to the corresponding authors and require approval from the ethics committees of the contributing centers.

\heading{Code availability}
\ifdefined\TripletArxivVersion
The code for candidate pathway generation, model training, inference and evaluation, together with installation instructions, will be publicly released upon acceptance of the manuscript. For further information about TRIPLET, see the PuzzleLogic website (\url{https://puzzlelogic.com/}).
\else
During peer review, we will provide editors and reviewers with a ZIP archive containing the code for candidate pathway generation, model training, inference and evaluation. Upon acceptance of the manuscript, we will publicly release the code and installation instructions for each module.
\IfFileExists{review-weights.local.tex}{\input{review-weights.local.tex}}{}
\ifdefined\TripletReviewWeightsURL
The final TRIPLET model weights and an example inference script are hosted in a private \href{\TripletReviewWeightsURL}{Google Drive folder}. Editors and reviewers may request access from the corresponding authors.
\else
The final TRIPLET model weights and an example inference script will be shared with editors and reviewers upon request.
\fi
Use of the weights is subject to the license of the Qwen3.5-9B base model.
\fi
Supplementary Data~3 provides the machine-readable prompt templates and annotation settings for confidence-guided liver WSI triage.
The PuzzleVision annotation platform used in the clinical studies is proprietary software of PuzzleLogic Pte Ltd and is not part of this release.

\heading{Acknowledgements}
We thank the participating pathologists and clinical collaborators for helping define the annotation criteria, report templates and workflow evaluation endpoints. This research is supported by A*STAR, Singapore under its IRG YIRG (Award ref no. M25N8c0137), and Ministry of Education Tier 2 grant, Singapore (MOE-000935-01).

\heading{Author contributions}
Q.X., T.Z., D.H., Ze.L. and Y.J. conceived the study. Q.X., T.Z. and C.P. designed the TRIPLET data formulation, model training workflow and evaluation protocol. Q.X., T.Z., N.X., L.C. and Ze.L. developed the data annotation platform, model pipeline and benchmarking code. D.H. led clinical pathology guidance, annotation criteria and workflow validation design. Y.W., Y.X. and S.Ly., contributed to data curation and pipeline development. G.C., J.L., D.Z., L.W., Zhiy.L., Yo.Z., X.S., Z.Z., Y.L., J.Z., L.Y., C.L., Ya.Z., N.C., W.D., S.Lu., H.D., H.L. and C.Z. contributed clinical cases and domain expertise and took part in data collection and clinical evaluation at their centers. Q.X. and T.Z. prepared the manuscript and figures with input from all authors. D.H., Ze.L., L.L., G.C. and Y.J. supervised the project. All authors reviewed and approved the final manuscript.

\heading{Competing interests}
The authors declare no competing interests.

\clearpage
\renewcommand{\refname}{REFERENCES}
\bibliography{main}

\onecolumn
\clearpage
\setcounter{page}{1}
\renewcommand{\thepage}{S\arabic{page}}
\pdfbookmark[0]{Supplementary Information}{triplet.si.start}
\renewcommand{\arraystretch}{1.2}
\begin{flushleft}
{\Large\bfseries Supplementary Information\par}
\vspace{4pt}
{\large TRIPLET: Interactive Cross-scale Reasoning for Pathology Diagnosis\par}
\vspace{2pt}
{\normalsize Xue \emph{et al.}\par}
\end{flushleft}
\vspace{6pt}
{\small
\noindent\textbf{Contents}\par\vspace{3pt}
\noindent\begin{tabular}{@{}p{0.2\textwidth}>{\raggedright\arraybackslash}p{0.7\textwidth}r@{}}
\toprule
\multicolumn{3}{@{}l}{\textit{Supplementary Notes}}\\
Supplementary Note~\ref{note:fov} & Physical field-of-view definition of TRIPLET magnifications & \pageref{note:fov}\\
Supplementary Note~\ref{note:prompts} & Prompts used for pathway synthesis and Triplet-VQA evaluation & \pageref{note:prompts}\\
Supplementary Note~\ref{note:confidence_prompts} & Prompts for confidence-guided liver WSI triage & \pageref{note:confidence_prompts}\\
Supplementary Note~\ref{note:autonomous_prompts} & Report generation and scoring in the autonomous-diagnosis study & \pageref{note:autonomous_prompts}\\
Supplementary Note~\ref{note:pathway_training_example} & An example of a serialized pathway training sample & \pageref{note:pathway_training_example}\\
\addlinespace
\multicolumn{3}{@{}l}{\textit{Supplementary Figures}}\\
Supplementary Fig.~\ref{fig:edf_triplet_record_format} & Structure of a pathologist-verified TRIPLET record & \pageref{fig:edf_triplet_record_format}\\
Supplementary Fig.~\ref{fig:physical_fov} & Physical field-of-view definition of TRIPLET magnifications & \pageref{fig:physical_fov}\\
Supplementary Fig.~\ref{fig:edf_triplet_corpus_diversity} & Diversity of TRIPLET reasoning paths across organs and diagnosis directions & \pageref{fig:edf_triplet_corpus_diversity}\\
Supplementary Fig.~\ref{fig:tvqa_A} & Representative Triplet-VQA question: correspondence & \pageref{fig:tvqa_A}\\
Supplementary Fig.~\ref{fig:tvqa_B} & Representative Triplet-VQA question: confirmation & \pageref{fig:tvqa_B}\\
Supplementary Fig.~\ref{fig:tvqa_C} & Representative Triplet-VQA question: localization & \pageref{fig:tvqa_C}\\
Supplementary Fig.~\ref{fig:tvqa_D} & Representative Triplet-VQA question: explanation & \pageref{fig:tvqa_D}\\
Supplementary Fig.~\ref{fig:tvqa_E} & Representative Triplet-VQA question: diagnosis & \pageref{fig:tvqa_E}\\
\addlinespace
\multicolumn{3}{@{}l}{\textit{Supplementary Tables}}\\
Supplementary Table~\ref{tab:classification_complete} & ROI classification across comparison models & \pageref{tab:classification_complete}\\
Supplementary Table~\ref{tab:roi_ci} & ROI classification with 95\% confidence intervals and paired tests & \pageref{tab:roi_ci}\\
Supplementary Table~\ref{tab:wsi_classification} & Whole-slide classification across comparison models & \pageref{tab:wsi_classification}\\
Supplementary Table~\ref{tab:clinical_autonomous} & Per-center accuracy in the autonomous-diagnosis study & \pageref{tab:clinical_autonomous}\\
Supplementary Table~\ref{tab:clinical_autonomous_rubric} & Rubric scores in the autonomous-diagnosis study & \pageref{tab:clinical_autonomous_rubric}\\
Supplementary Table~\ref{tab:clinical_blinded_review_by_center} & Blinded report quality and reader preference by center & \pageref{tab:clinical_blinded_review_by_center}\\
Supplementary Table~\ref{tab:scale_vqa} & Triplet-VQA accuracy and 95\% confidence intervals & \pageref{tab:scale_vqa}\\
Supplementary Table~\ref{tab:scale_vqa_p} & Paired tests on Triplet-VQA & \pageref{tab:scale_vqa_p}\\
Supplementary Table~\ref{tab:confidence_cohort} & Composition of the exploratory liver tumor cohort & \pageref{tab:confidence_cohort}\\
Supplementary Table~\ref{tab:confidence_pathology_id} & Confidence-guided triage sensitivity analysis by pathology ID & \pageref{tab:confidence_pathology_id}\\
Supplementary Table~\ref{tab:confidence_thresholds} & Enhanced-review volume and rare-carcinoma capture at three exploratory confidence cutoffs & \pageref{tab:confidence_thresholds}\\
\addlinespace
\multicolumn{3}{@{}l}{\textit{Supplementary Data (provided as separate files)}}\\
Supplementary Data 1 & Verbatim field content of the ten records in Supplementary Fig.~\ref{fig:edf_triplet_corpus_diversity} & Excel\\
Supplementary Data 2 & English prompt templates and organ-specific guidance for pathway synthesis & Excel\\
Supplementary Data 3 & Machine-readable templates for confidence-guided liver WSI triage & JSON\\
Supplementary Data 4 & Report-generation and scoring prompts for autonomous diagnosis & JSON\\
Supplementary Data 5 & Serialized pathway training sample and its three original ROI images & ZIP\\
\bottomrule
\end{tabular}\par}
\vspace{10pt}

\setcounter{figure}{0}
\renewcommand{\figurename}{Supplementary Figure}
\setcounter{table}{0}
\renewcommand{\tablename}{Supplementary Table}

\clearpage
\ifdefined\TripletArxivVersion
  \newcommand{\TripletSINoteBreak}{\par\addvspace{\medskipamount}}
\else
  \newcommand{\TripletSINoteBreak}{\clearpage}
\fi
\refstepcounter{suppnote}\label{note:fov}
\noindent{\large\textbf{Supplementary Note \thesuppnote\ $|$ Physical field-of-view definition of TRIPLET magnifications}}\par\vspace{6pt}

\noindent The 10$\times$, 40$\times$ and 200$\times$ values in TRIPLET are operational magnifications defined from the physical tissue field of view (FOV) of a selected region of interest (ROI). FOV denotes the width and height of tissue covered before the crop is resized for model input. It is measured in micrometres rather than output-image pixels: for a stored level-0 bounding box of width $w$ and height $h$ pixels, $F_x=w\,mpp_x$ and $F_y=h\,mpp_y$, where $mpp_x$ and $mpp_y$ are the slide's horizontal and vertical micrometres-per-pixel metadata. Thus, the physical FOV of a saved ROI is recoverable from its \texttt{bbox\_wsi} and source-slide metadata when both directional MPP values are present; if only one is available, the other dimension is approximate. Within a given slide calibration, a smaller physical FOV defines a higher TRIPLET magnification (Supplementary Fig.~\ref{fig:physical_fov}).

\par\vspace{5pt}\noindent The current ROI-generation script first takes the mean of the available $mpp_x$ and $mpp_y$ values, denoted $mpp_0$. For requested TRIPLET magnification $M$, it calculates the square crop width in level-0 pixels as
\[
\begin{aligned}
N_M&=\max\!\left\{1,\operatorname{round}\!\left[224\left(\frac{0.5}{mpp_0}\right)\left(\frac{P_{\mathrm{eff}}}{M}\right)\right]\right\},\\
F_M&\simeq N_M mpp_0\quad [\mu\mathrm{m\ per\ side}].
\end{aligned}
\]
\noindent The constants define a reference physical width of $224\times0.5=112\,\mu$m, with MPP in $\mu$m per pixel. $P_{\mathrm{eff}}$ is an internal scale coefficient: when scanner-objective metadata are available at 100$\times$ or below, the script multiplies the recorded objective value by ten; values above 100 are used directly, and missing objective metadata trigger a default of 400. The factor of ten is part of the numerical calibration and does not represent a physical eyepiece in a digital WSI. In the production generation path, slides without MPP metadata are excluded.

\par\vspace{5pt}\noindent As an example, a WSI acquired with a nominal 40$\times$ objective at $0.25\,\mu$m per pixel has $P_{\mathrm{eff}}=400$. The formula gives level-0 crop widths of 17,920, 4,480 and 896 pixels for the 10$\times$, 40$\times$ and 200$\times$ definitions, corresponding to physical FOV widths of 4.48, 1.12 and 0.224\,mm. The 200$\times$ field is therefore one-fifth the width of the 40$\times$ field and one-twentieth that of the 10$\times$ field. The extraction routine sets its target reading MPP to $mpp_0$, selecting level 0, the highest-resolution WSI pyramid layer, for all three crops. The level-0 coordinates and calculated crop width determine what tissue is read; each crop is subsequently resized to $1{,}024\times1{,}024$ pixels. In this example, the 896-pixel-wide 200$\times$ crop is enlarged for output, which changes display size but adds no optical information.

\par\vspace{5pt}\noindent This definition differs from uses of 10$\times$ or 40$\times$ to report scanner-objective power or approximate acquisition sampling. Scanner objective describes how the source WSI was acquired; the TRIPLET value specifies a selected physical tissue field under the pipeline's calibration. Because $P_{\mathrm{eff}}$ depends on scanner-objective metadata, the same TRIPLET value does not guarantee one universal absolute FOV across scan settings. For example, a nominal 20$\times$ scan at $0.5\,\mu$m per pixel has $P_{\mathrm{eff}}=200$ and a 200$\times$ crop 112\,$\mu$m wide, whereas the 40$\times$ example above gives 224\,$\mu$m. Cross-slide comparisons should therefore report the actual ROI FOV and source MPP alongside the TRIPLET magnification. In particular, a TRIPLET 200$\times$ ROI does not imply acquisition with a 200$\times$ objective or image detail beyond the scanner's original resolution.

\TripletSINoteBreak
\begingroup
\setlength{\parskip}{0pt}
\newcommand{\promptbox}[2]{%
  \par\medskip\noindent
  \ifdefined\TripletArxivVersion\else\begin{minipage}[t]{\linewidth}\fi
  \textbf{#1}\par
  \ifdefined\TripletArxivVersion\nobreak\fi
  {\footnotesize\ttfamily\raggedright\noindent #2\par}%
  \ifdefined\TripletArxivVersion\else\end{minipage}\fi
  \par}
\refstepcounter{suppnote}\label{note:prompts}
\noindent{\large\textbf{Supplementary Note \thesuppnote\ $|$ Prompts used for pathway synthesis and Triplet-VQA evaluation}}\par\vspace{6pt}
\noindent This note reproduces the English prompts for pathway synthesis (Methods~\ref{m:candidate_generation}) and Triplet-VQA evaluation. Braces in the synthesis templates mark values inserted at runtime. Supplementary Data~2 contains the code-defined templates and the available organ-specific configurations for overview, captions, next-field selection and summary guidance. The default instructions are followed by breast-specific prompt templates. Supplementary Fig.~\ref{fig:edf_triplet_record_format} shows a complete pathologist-verified record. Supplementary Note~\ref{note:pathway_training_example} shows how a different pathway was serialized for training.\par\vspace{8pt}
\noindent\textbf{Pathway-synthesis prompts}\par
\ifdefined\TripletArxivVersion\nobreak\fi
\vspace{4pt}
\promptbox{Whole-slide overview}{You are an assistant focused on histopathology. Base your description on the histological features actually visible on the whole slide, and strictly avoid speculating about or inventing structures that are not clearly shown in the image. Describe only what can genuinely be observed in this field, for example the overall tissue distribution pattern, the proportions of the different tissue components, conspicuous architectural changes, differences in density, large areas of fibrosis or inflammation, and suspicious regions that may be worth examining at higher magnification. Do not infer the tissue of origin, do not use diagnostic language, and do not mention any tissue structure that is unclear or not visible in the image (such as glands, ducts, myoepithelium or necrosis). Your description should remain objective, neutral and based on visible evidence.}
\medskip\noindent\textbf{Ranking of candidate 10$\times$ fields (Qwen3-VL-Plus)}\par\nobreak
\noindent The client inserted the canonical organ and any configured \texttt{wsi\_to\_10} guidance before the ranking instructions. The global rule used \texttt{global.wsi\_to\_10}, with \texttt{global.10\_to\_40} as a fallback. The client then appended each candidate's ID, coordinates and 10$\times$ image.\par\smallskip
{\footnotesize\ttfamily\raggedright
\noindent Organ: \{canonical\_organ\}. WSI-to-10x selection guidance: \{organ\_guideline\}\par
\noindent Global WSI-to-10x rules: \{global\_guideline\}\par
\noindent Use these rules only for structures visible in each actual 10x candidate crop. Do not infer slide-wide context absent from the crop.\par
\smallskip
\noindent You will rank all 10x ROIs by diagnostic value. Judge only architecture and\par
\noindent tissue relationships clearly visible at this magnification; do not infer cell-level details.\par
\smallskip
\noindent [What counts as a tissue interface]\par
\noindent An informative interface is a visible transition within tissue between distinct\par
\noindent architectures or between a lesion and preserved stroma. A white slide-background gap,\par
\noindent tear, fold, or space between detached fragments is not a tissue interface. Judge\par
\noindent fragments on either side of a gap by their own visible architecture.\par
\smallskip
\noindent ===========================\par
\noindent [Ranking principle]\par
\noindent Rank first by visible architectural abnormality and the amount of preserved,\par
\noindent interpretable suspicious tissue. Prefer representative lesion-rich regions, including\par
\noindent solid areas when present, and cover distinct abnormal patterns. A boundary is optional;\par
\noindent do not reward an ROI merely for being at a lesion edge. An interface adds value only\par
\noindent when the crop retains substantial suspicious tissue and shows a clear transition.\par
\noindent Compare tissue amount within the available specimen so small biopsy fragments are not\par
\noindent rejected merely for their absolute size.\par
\noindent Dark purple staining, homogeneous appearance, high cellular density, large area,\par
\noindent or abundant tissue alone must NOT determine priority or imply a tumour.\par
\noindent A paler, fibrous-stroma-rich ROI can score 4-5 when it contains visible irregular\par
\noindent glands/tubules or other substantial abnormal epithelial structures.\par
\noindent Pale colour or fibrosis alone is not sufficient evidence either.\par
\smallskip
\noindent ===========================\par
\noindent [High priority: score 4-5 when clearly supported]\par
\noindent - Clearly abnormal organization such as irregular epithelial nests, cords, solid\par
\noindent   sheets, or glandular/tubular structures within well-preserved tissue.\par
\noindent - A distinct representative architectural pattern that remains interpretable at 10x.\par
\noindent - Irregular, angulated, branching, or closely packed glands/tubules within fibrous\par
\noindent   or sclerotic stroma, when their distribution is visibly abnormal.\par
\noindent - Solid or trabecular regions with convincing architectural disruption also qualify;\par
\noindent   glandular morphology and a visible lesion boundary are not mandatory.\par
\noindent Do not downgrade a suspicious glandular or stromal interface solely because another\par
\noindent ROI is darker or more densely cellular.\par
\noindent Do not invent fine lumina or other structures that cannot be resolved at 10x.\par
\smallskip
\noindent ===========================\par
\noindent [Intermediate priority: score 2-3]\par
\noindent - Visible architectural alteration whose boundary or epithelial-stromal relationship\par
\noindent   remains equivocal at this magnification and merits further examination.\par
\noindent - An area with some informative tissue structure but insufficient evidence to place\par
\noindent   it above candidates showing clear architectural disruption.\par
\smallskip
\noindent ===========================\par
\noindent [Low priority: score 0-1]\par
\noindent - Preserved, orderly native architecture without independently suspicious structures,\par
\noindent   even if dark or close to an irregular tissue edge.\par
\noindent - Blank or fat-dominant regions, or pure fibrous bands with no suspicious epithelial\par
\noindent   structures; do not confuse these with fibrous stroma containing irregular glands.\par
\noindent - Detached fragments separated by blank background when the gap or cut edge is the\par
\noindent   only claimed abnormality.\par
\noindent - Preserved normal tissue structures or regular fibrous septa without architectural\par
\noindent   disruption. Density or staining intensity alone must not elevate them.\par
\noindent - Folds, crush, marker ink, or poorly resolved tissue whose architecture cannot be assessed.\par
\smallskip
\noindent ===========================\par
\noindent [Strict rules]\par
\noindent - Use the supplied organ metadata and organ-specific selection guidelines as the\par
\noindent   anatomical context. Do not infer a different organ from morphological resemblance.\par
\noindent - Score all candidates using the same morphological criteria, not a preferred diagnosis.\par
\noindent - Do not infer inflammation, necrosis, mitoses, mucin, or cell type from colour alone.\par
\noindent - Do not fabricate glands, ducts, invasion, or other unseen structures.\par
\noindent - Do not provide diagnostic labels or features only assessable at higher magnification.\par
\smallskip
\noindent ===========================\par
\noindent [Output format]\par
\noindent Return a single JSON array sorted by score descending.\par
\noindent Score must be a single integer from 0 to 5 (no ranges or text).\par
\noindent For every ROI, provide a reason of 25-40 words identifying the visible architectural\par
\noindent feature and why it merits further review. Describe a boundary or stromal relationship\par
\noindent only when it is visible and informative; do not invent one for an interior ROI.\par
\noindent State limitations when the relevant structure is not resolved. Do not use darkness\par
\noindent or cellular density as the sole reason for a high score.\par
\smallskip
\noindent [\par
\noindent   \{"id": 3, "score": 5, "reason": "Irregular gland-like structures are scattered through pale fibrous stroma and interrupt the adjacent native architecture. Their uneven distribution and irregular tissue interface make this region valuable for higher-magnification review."\},\par
\noindent   \{"id": 1, "score": 4, "reason": "Confluent solid nests replace the native tissue pattern and meet the surrounding parenchyma along an irregular interface. Architectural disruption, rather than staining intensity, makes this region worth closer examination."\},\par
\noindent   \{"id": 0, "score": 1, "reason": "The region retains an orderly tissue pattern with a smooth boundary and no clearly visible irregular epithelial structures in the stroma. Dark staining alone provides little additional diagnostic value here."\}\par
\noindent ]\par
}
\promptbox{Next field, 10$\times$ to 40$\times$}{Look for the region with the most disordered native architecture, with loss of normal tissue units and an accompanying stromal reaction; give priority to the interface between normal and abnormal tissue (the invasive front), and avoid large areas of pure stroma and structureless necrosis. [Artifacts] Red/magenta/black/blue/green marker pen and coverslip smudges: uniform color, no nuclear structure, stroke-like edges, running across both tissue and bare glass --- these are neither hemorrhage nor necrosis and must never be selected. [Do not equate dark staining with tumor] Select a region only when the native architecture is destroyed AND is accompanied by a desmoplastic or inflammatory stromal reaction or an irregular infiltrative interface; normal glands/crypts/follicles/epithelium with smooth, regular contours, lymphocyte aggregates, smooth muscle, crush and folding areas, and section edges are all excluded. Invasive foci are often paler rather than the darkest area, so do not use staining intensity as the primary criterion.}
\promptbox{Next field, 40$\times$ to 200$\times$}{Within a region of confirmed architectural abnormality, locate the point with the most marked cytological atypia: obvious variation in nuclear size, irregular nuclear membranes, coarse chromatin, an abnormally increased nuclear-to-cytoplasmic ratio, or clearly identifiable pathological mitoses. [Artifacts] Marker pen ink (including red/magenta) and smudges contain no nuclear structure and must not be selected. [Do not equate hyperchromatic nuclei with atypia] Exclude normal and reactive epithelium with retained polarity, lymphocytic/plasma cell infiltrates, crush and drying artifacts, and uniformly overstained areas; select cells with variable nuclear size, irregular nuclear membranes, coarse chromatin and a high nuclear-to-cytoplasmic ratio that can be compared with adjacent normal cells.}
\promptbox{Caption at 10$\times$}{This is an image of tissue at 10x magnification. In 3-5 concise sentences, describe the tissue morphology that is genuinely visible, which may include the gross architectural pattern (such as sheet-like, fascicular, solid, nested, glandular/tubular), colour distinctions, tissue density, and the approximate distribution of fibrous tissue or stroma. Describe only features that are genuinely visible in the image, and do not mention structures that are indistinct or invisible. Do not describe cellular detail, and do not infer structures or a tissue of origin that are not clearly shown. Do not add background content unrelated to the image and do not write explanatory or analytical paragraphs; when the morphology is highly typical and requires no inference, a small number of mildly diagnostic morphological terms may be used. Stay objective, direct and concise.}
\promptbox{Caption at 40$\times$}{This is an image of tissue at 40x magnification. In 3-5 brief sentences, describe the cellular and stromal morphology that can be clearly seen, for example the cellular arrangement (whether polarity is lost, degree of piling up), the nuclei (shape and colour), the cytoplasm (amount and colour), and coarse stromal features (fibrosis, inflammatory cell infiltration). Describe only the cellular and stromal features that can be clearly seen in the image, and do not add structures absent from the image or speculative content. Do not mention fine structures that require higher magnification to confirm (such as definite nucleoli or mitotic figures), and do not infer components that are not clearly shown, such as glands, vessel type or the nature of the inflammation. Avoid long paragraphs, explanatory language or any diagnostic expression. When the morphology is highly typical and requires no inference, a small number of mildly diagnostic morphological terms may be used.}
\promptbox{Caption at 200$\times$}{This is an image of tissue at 200x magnification. In 3-5 concise sentences, describe the cytological features visible in the image, such as nuclear size and shape, chromatin pattern, nuclear-to-cytoplasmic ratio, cytoplasmic texture and cell density. If a structure is unclear, do not force a description. If a very clear pathological mitotic figure is present in the image, it should be described; if it is unclear, do not mention it at all. Focus on cytological detail that can be clearly observed in the image, and do not mention any structure that is invisible or unclear. Do not infer the tissue of origin or diagnostic significance; when the morphology is highly typical and requires no inference, a small number of mildly diagnostic morphological terms may be used. Do not invent unseen structures such as lumina, ducts, myoepithelium or vessels, and do not add background or technical description unrelated to the image. The output must be short, specific and based on visible morphology.}
\medskip\noindent\textbf{Path description and summary}\par\nobreak
\noindent The client inserted the specimen organ, the serialized path records and the optional organ-specific \texttt{summary.suffix}. The script supplied the opening instructions and the final organ-consistency rule.\par\smallskip
{\footnotesize\ttfamily\raggedright
\noindent Specimen organ metadata: \{organ\}. Use this as the anatomical context and describe only clearly visible morphology. Do not identify a different organ solely from morphological resemblance; use neutral structural terms when appropriate. If the image genuinely conflicts with the supplied organ, explicitly state uncertainty and the need for review. Do not silently change organ origin or turn conflicting descriptions into a diagnosis.\par
\smallskip
\noindent Below are the multi-scale ROI steps (10x -\textgreater{} 40x -\textgreater{} 200x), each with reason and caption:\par
\noindent \{steps\_json\}\par
\smallskip
\noindent Please write:\par
\noindent 1) path\_description: one concise paragraph (about 50 words) that emphasizes reasoning across scales. Do not just restate the captions; synthesize them into a causal chain (because A at 10x, we examined B at 40x, which revealed C, therefore 200x shows D).\par
\noindent 2) path\_summary: one sentence (\textless{}= 25 words), no definitive diagnosis.\par
\smallskip
\noindent Output format (JSON):\par
\noindent \{\par
\noindent   "path\_description": "...",\par
\noindent   "path\_summary": "..."\par
\noindent \}\par
\noindent Return ONLY the JSON object above.\par
\smallskip
\smallskip
\noindent \{organ\_summary\_suffix\}\par
\noindent Before summarizing, check all steps against the specimen organ metadata. A selection reason is a quality/selection rationale, not diagnostic evidence. If captions or reasons conflict on organ identity, report the conflict and need for review; do not synthesize a definitive organ-origin conclusion.\par
}
\medskip
\noindent\textbf{Organ-specific prompt templates: breast}\par\nobreak\vspace{4pt}
\promptbox{Next field, 10$\times$ to 40$\times$}{Look for disruption of the normal lobular distribution rhythm and areas where TDLUs have been replaced; give priority to zones within pale pink collagenized stroma showing irregular cords, small clusters or single infiltrating epithelial cells, as well as isolated epithelial islands within fat. Exclude clustered benign ducts/TDLUs/sclerosing adenosis --- although densely cellular and darkly stained, their ducts have smooth contours, a regular distribution, a continuous myoepithelial layer and a sharp boundary with the stroma. [Artifacts] Red/magenta/black/blue/green marker pen and coverslip smudges: uniform color, no nuclear structure, stroke-like edges, running across both tissue and bare glass --- these are neither hemorrhage nor necrosis and must never be selected. [Do not equate dark staining with tumor] Select a region only when the native architecture is destroyed AND is accompanied by a desmoplastic or inflammatory stromal reaction or an irregular infiltrative interface; normal glands/crypts/follicles/epithelium with smooth, regular contours, lymphocyte aggregates, smooth muscle, crush and folding areas, and section edges are all excluded. Invasive foci are often paler rather than the darkest area, so do not use staining intensity as the primary criterion.}
\promptbox{Next field, 40$\times$ to 200$\times$}{At the invasive front, locate the area with the most striking nuclear pleomorphism; preferentially select scattered infiltrating cell clusters or single-file cells within collagenized stroma. Also exclude benign ductal and lobular epithelium (backed by a continuous myoepithelial layer --- even when densely dark it is not the target) and myoepithelial nuclei. [Artifacts] Marker pen ink (including red/magenta) and smudges contain no nuclear structure and must not be selected. [Do not equate hyperchromatic nuclei with atypia] Exclude normal and reactive epithelium with retained polarity, lymphocytic/plasma cell infiltrates, crush and drying artifacts, and uniformly overstained areas; select cells with variable nuclear size, irregular nuclear membranes, coarse chromatin and a high nuclear-to-cytoplasmic ratio that can be compared with adjacent normal cells.}
\promptbox{Caption at 10$\times$}{These are the microscopic findings of breast tissue at 10x magnification. Describe from the standpoint of gross architecture: 1. Tissue distribution (the proportion of cell-dense parenchymal areas to stromal areas); 2. Growth pattern (whether atypical cell nests, solid, trabecular or glandular/tubular arrangements are visible); 3. Stromal background (degree of fibrosis, myxoid change); 4. Architectural integrity (whether the pre-existing lobular or ductal structures are present or destroyed).}
\promptbox{Diagnostic range appended to the path-summary prompt}{Range of diagnostic hints (to be used only for a tendency-based summary when supported by morphological evidence; do not force a definitive diagnosis): tumour types may refer to invasive ductal carcinoma (NST), invasive lobular carcinoma, ductal carcinoma in situ (DCIS), fibroadenoma, phyllodes tumour, mucinous carcinoma, medullary carcinoma, tubular carcinoma, papillary carcinoma, metaplastic carcinoma, metastatic carcinoma, benign proliferative lesions, inflammatory/reactive lesions, no definite abnormality, or unclassifiable. Grading/reporting points include Nottingham grade 1-3 for invasive carcinoma, low/intermediate/high-grade DCIS, comedo necrosis, calcification, lymphovascular invasion, perineural invasion, the non-neoplastic breast background, and the need for ancillary tests such as ER, PR, HER2, Ki-67 and E-cadherin.}
\par\vspace{6pt}\noindent\begin{minipage}{\textwidth}\noindent\textbf{Triplet-VQA evaluation prompt}\par\vspace{4pt}
\noindent Every model received the three ROIs of a held-out pathway (10$\times$, 40$\times$ and 200$\times$) together with the user message below, in which \texttt{\{question\}} and \texttt{\{options\}} are replaced by the question and its four lettered options. No system prompt or other text was provided.\par\vspace{4pt}
\promptbox{User message}{\{question\}\\ Options:\\ \{options\}\\ You are a pathology expert. Read the question and options about the image carefully.\\ You must answer concisely. Do not repeat analysis. Do not reconsider a rejected option unless new visual evidence is introduced.\\ Think inside \textless{}think\textgreater{} \textless{}/think\textgreater{} Then output ONLY the SINGLE best option letter inside \textless{}answer\textgreater{} \textless{}/answer\textgreater{}.\\ Example: \textless{}answer\textgreater{}A\textless{}/answer\textgreater{}. Do not include the option text or any extra words.}
\end{minipage}
\par\endgroup

\TripletSINoteBreak
\begingroup
\setlength{\parskip}{0pt}
\refstepcounter{suppnote}\label{note:confidence_prompts}
\noindent{\large\textbf{Supplementary Note \thesuppnote\ $|$ Prompts for confidence-guided liver WSI triage}}\par\vspace{6pt}
\noindent Both liver cohorts used the same confidence-scoring workflow (Methods~\ref{m:triage}). Braces in the templates below mark inputs inserted at runtime. Supplementary Data~3 provides the machine-readable templates and request instructions.\par\smallskip
\noindent\textbf{Configuration files for pathway preparation}\par\nobreak
\noindent The triage workflow reused existing annotations. It generated missing annotations using the English v5 description and v2 ROI-selection configurations. The same configuration files accompany the autonomous-diagnosis implementation described in Supplementary Note~\ref{note:autonomous_prompts}. Supplementary Data~3 includes their liver and default settings. Supplementary Data~2 documents the training pathway-synthesis templates, which differ in the liver instructions and some ROI-selection rules.

\medskip\noindent\textbf{System message for confidence scoring}\par\nobreak
{\footnotesize\ttfamily\raggedright
\noindent /no\_think\par
\noindent Return only the requested JSON. Do not output reasoning.\par
}

\medskip\noindent\textbf{Diagnostic-path relevance}\par\nobreak
\noindent The model received the path records as text.\par\nobreak
{\footnotesize\ttfamily\raggedright
\noindent Score each path\textquotesingle{}s relevance to malignant morphology from its rationale.\par
\noindent Return JSON only: \{\char34{}paths\char34{}:[\{\char34{}path\_id\char34{}:\char34{}path1\char34{},\char34{}selection\_confidence\char34{}:0.0\}]\}.\par
\noindent This is relevance confidence, not diagnosis confidence.\par
\noindent INPUT=\{json.dumps(records, ensure\_ascii=False)\}\par
}

\medskip\noindent\textbf{Image-grounded caption structuring}\par\nobreak
\noindent The model received the existing caption, magnification and corresponding ROI image.\par\nobreak
{\footnotesize\ttfamily\raggedright
\noindent Inspect this liver H\&E ROI and structure the existing caption.\par
\noindent Do not infer IHC or unsupported lineage. Caption confidence means support by this image, not diagnosis certainty.\par
\noindent Return JSON only with caption, entities (list of entity, entity\_type, supports list, contradicts list,\par
\noindent entity\_confidence 0-1), caption\_confidence 0-1, uncertainty\_reason, diagnosis\_hint list.\par
\noindent Scale=\{scale\}; existing\_caption=\{step.get(\textquotesingle{}caption\textquotesingle{}, \textquotesingle{}\textquotesingle{})\}\par
}

\medskip\noindent\textbf{Cross-path evidence coverage}\par\nobreak
\noindent The model received structured captions, entity names and evidence-support scores as text.\par\nobreak
{\footnotesize\ttfamily\raggedright
\noindent Assess coverage across three malignancy-guided liver tumour paths.\par
\noindent Separate malignancy from lineage/subtype coverage. Return JSON only with malignancy\_evidence\par
\noindent (sufficient|limited|insufficient), malignancy\_confidence 0-1, lineage\_evidence object containing\par
\noindent hepatocytic, cholangiocytic, mixed\_or\_transition values from present|absent|uncertain|not\_observed,\par
\noindent coverage\_confidence 0-1, coverage\_limitation, recommended\_next\_step list.\par
\noindent EVIDENCE=\{json.dumps(evidence, ensure\_ascii=False)\}\par
}

\TripletSINoteBreak

\medskip\noindent\textbf{Whole-slide diagnosis and confidence}\par\nobreak
\noindent The model received the structured evidence and the coverage assessment as text.\par\nobreak
{\footnotesize\ttfamily\raggedright
\noindent Integrate liver H\&E evidence. Return JSON only with diagnosis\_candidates\par
\noindent (list of label, display\_name, confidence 0-1, supporting\_evidence list, evidence\_limitations list),\par
\noindent cross\_path\_consistency 0-1, reason\_for\_uncertainty list, pathologist\_prompt,\par
\noindent recommended\_action from report\_draft\_ok|differential\_diagnosis|additional\_review\_or\_ihc|insufficient\_evidence.\par
\noindent Return 2-5 distinct candidate conclusions, each with its own confidence and supporting evidence and limitations.\par
\noindent Use the level of diagnostic specificity supported by the evidence; a broader conclusion is allowed when\par
\noindent the origin or subtype remains uncertain. Do not invent evidence or force a specific disease name.\par
\noindent Alternatives are hypotheses, not confirmed diagnoses; assign low confidence when support is weak.\par
\noindent Confidence scores are independent evidence-support scores and need not sum to 1.\par
\noindent Use one conclusion per candidate; do not combine alternatives with \textquotesingle{}/\textquotesingle{} or \textquotesingle{}or\textquotesingle{}. The label must be a\par
\noindent lowercase snake\_case label. Order candidates from highest to lowest confidence. Do not generate a\par
\noindent separate final diagnosis: the pipeline deterministically uses the highest-confidence candidate.\par
\noindent Do not claim IHC results.\par
\noindent Also return cross\_scale\_biliary\_conflicts: a list (empty if none) of objects with\par
\noindent lower and higher evidence references, each containing path\_id, scale, and an exact caption quote.\par
\noindent Flag unresolved conflicts when 10x/40x captions positively describe or suspect tumour-associated\par
\noindent true glands, ducts, or biliary differentiation, but 200x captions fail to confirm that component\par
\noindent (absent, unassessable, or hepatocellular-only morphology). Examine all paths; a different high-power\par
\noindent ROI cannot exclude the lower-power finding. Do not invent spatial correspondence.\par
\noindent Do not flag mere negations of glands, HCC pseudoglands alone, or explicitly benign/reactive ducts.\par
\noindent If captions explicitly resolve the suspected component as benign or pseudoglandular, do not flag it.\par
\noindent This uncertainty limits confidence in pure HCC; it does not establish mixed carcinoma or iCCA.\par
\noindent Return candidate scores before the deterministic conflict cap; the pipeline caps pure HCC at 0.70\par
\noindent and re-ranks candidates when a cited conflict is present. Keep evidence quotes verbatim.\par
\noindent COVERAGE=\{json.dumps(coverage, ensure\_ascii=False)\}\par
\noindent EVIDENCE=\{json.dumps(evidence, ensure\_ascii=False)\}\par
}

\medskip\noindent\textbf{Post-integration caption audit}\par\nobreak
\noindent After integrating the slide evidence, the model checked each structured caption against its ROI image. The workflow recorded the audit separately from the confidence calculation.\par\nobreak
{\footnotesize\ttfamily\raggedright
\noindent Verify whether this liver H\&E caption is visually supported by the ROI.\par
\noindent Return only three JSON keys: caption\_supported (yes|partial|no|not\_assessable),\par
\noindent verified\_caption\_confidence (0-1), and unsupported\_claims (at most 2 phrases, each under 15 words).\par
\noindent Do not rewrite, repeat, or expand the caption. Never infer IHC.\par
\noindent INPUT=\{json.dumps(verification\_input, ensure\_ascii=False)\}\par
}

\medskip\noindent\begin{minipage}{\linewidth}
\textbf{Request formatting and validation}\par\smallskip
\noindent The client requested strict JSON with a stage-specific schema. Confidence scoring used a temperature of 0, top-$p$ of 0.9 and a limit of 4,096 output tokens. The request instructions specify brevity limits, retry messages, and exceptions that require all input paths in relevance scoring and two to five candidates in diagnostic integration. The full wording is in Supplementary Data~3 (\texttt{request\_instructions}).
\end{minipage}\par

\medskip\noindent\textbf{From candidate confidence to review assignment}\par\nobreak\smallskip
\noindent The pipeline checked the quoted evidence for cross-scale conflicts against the source captions. When the quotes matched, it capped pure HCC candidates at 0.70 before reranking the candidates and selecting the top diagnosis. A cap of 0.60 applied when coverage confidence or cross-path consistency was below 0.50. A cap of 0.65 applied to slides marked as having poor image quality. For the selected candidate, \texttt{raw\_final\_confidence} records the score before caps, and \texttt{final\_confidence} records the resulting score. Triage used the recorded final score, with scores below 0.75 assigned to enhanced review.
\endgroup

\TripletSINoteBreak
\begingroup
\setlength{\parskip}{0pt}
\refstepcounter{suppnote}\label{note:autonomous_prompts}
\noindent{\large\textbf{Supplementary Note \thesuppnote\ $|$ Report generation and scoring in the autonomous-diagnosis study}}\par\vspace{6pt}

\noindent Supplementary Data~4 groups the report integration templates, the WSI-thumbnail prompt configuration and the GPT-4.1 scoring prompt and input template for this study.\par\smallskip

\noindent\textbf{Report generation from cross-scale pathways}\par\smallskip
\noindent In the pathway condition, each model generated observations at 10$\times$, 40$\times$ and 200$\times$ from the whole slide (Methods~\ref{m:autonomous}). For \ours{}, Qwen3-VL-Plus ranked candidate 10$\times$ fields on a 0--5 scale using architecture and tissue relationships. Supplementary Note~\ref{note:confidence_prompts} identifies the configuration files for pathway preparation.\par\smallskip

\noindent In the report integration template below, \texttt{\{evidence\_json\}} contains the slide overview and path records. The field \texttt{\{routing\_json\}} supplies organ-specific guidance and reporting constraints. The report gives a favored conclusion, supporting path identifiers and a confidence label (low, medium or high). Liver triage uses the separate numeric candidate scores described in Supplementary Note~\ref{note:confidence_prompts}. The report client appended a conclusion length limit and retried responses that failed validation.

\medskip\noindent\textbf{English report integration template}\par\nobreak
{\footnotesize\ttfamily\raggedright
\noindent You are a senior pathologist. A WSI has been sampled into several suspicious\par
\noindent multi-scale paths. Each path contains 10x, 40x and 200x observations, ROI\par
\noindent selection reasons, captions, and path-level summaries.\par
\smallskip
\noindent Integrate all paths into one whole-slide diagnostic conclusion. Use only the\par
\noindent provided evidence. If the evidence is insufficient for a specific diagnosis,\par
\noindent state the most likely diagnostic direction and uncertainty.\par
\noindent Do not include internal thinking, planning notes, draft text, chain-of-thought,\par
\noindent or \textless{}think\textgreater{}...\textless{}/think\textgreater{} content in any JSON field.\par
\smallskip
\noindent Evidence:\par
\noindent \{evidence\_json\}\par
\smallskip
\noindent Organ-specific diagnostic routing (use as decision guidance, not as observed evidence):\par
\noindent \{routing\_json\}\par
\smallskip
\noindent For every plausible routing category, explicitly mark it supported, partially\_supported, not\_supported, or not\_assessable. Cite path IDs for visible evidence. Do not select combined HCC-CCA unless definite hepatocellular and definite biliary/glandular morphology arise from separate or mixed regions.\par
\smallskip
\noindent Return valid JSON only:\par
\noindent \{\par
\noindent   \char34{}diagnosis\_conclusion\char34{}: \char34{}...\char34{},\par
\noindent   \char34{}diagnostic\_basis\char34{}: [\char34{}...\char34{}],\par
\noindent   \char34{}routing\_assessment\char34{}: [\{\char34{}category\char34{}: \char34{}...\char34{}, \char34{}status\char34{}: \char34{}supported\textbar{}partially\_supported\textbar{}not\_supported\textbar{}not\_assessable\char34{}, \char34{}supporting\_path\_ids\char34{}: [\char34{}path1\char34{}], \char34{}supporting\_evidence\char34{}: [\char34{}...\char34{}], \char34{}contradicting\_or\_missing\_evidence\char34{}: [\char34{}...\char34{}]\}],\par
\noindent   \char34{}lineage\_evidence\char34{}: \{\char34{}hepatocellular\char34{}: \char34{}present\textbar{}absent\textbar{}uncertain\textbar{}not\_observed\char34{}, \char34{}cholangiocytic\char34{}: \char34{}present\textbar{}absent\textbar{}uncertain\textbar{}not\_observed\char34{}, \char34{}mixed\_or\_transition\char34{}: \char34{}present\textbar{}absent\textbar{}uncertain\textbar{}not\_observed\char34{}\},\par
\noindent   \char34{}key\_regions\char34{}: [\par
\noindent     \{\par
\noindent       \char34{}path\_id\char34{}: \char34{}path1\char34{},\par
\noindent       \char34{}role\char34{}: \char34{}why this path matters\char34{}\par
\noindent     \}\par
\noindent   ],\par
\noindent   \char34{}differential\_diagnosis\char34{}: [\char34{}...\char34{}],\par
\noindent   \char34{}confidence\char34{}: \char34{}low\textbar{}medium\textbar{}high\char34{},\par
\noindent   \char34{}recommended\_review\char34{}: \char34{}...\char34{}\par
\noindent \}\par
}

\TripletSINoteBreak
\noindent\textbf{Report generation from WSI thumbnails}\par\smallskip
\noindent In the thumbnail-only condition, the Qwen3-VL-Plus and Gemini~2.5 Pro arms each received a predefined WSI overview image and the organ hint (Methods~\ref{m:autonomous}). The system message and default English instructions below are reproduced from the thumbnail API configuration. The thumbnail configuration in Supplementary Data~4 includes organ-specific guidance and Chinese variants.\par\smallskip

\noindent\textbf{Thumbnail API system message}\par\nobreak
{\footnotesize\ttfamily\raggedright
\noindent You are a careful pathology assistant. Return only valid JSON.\par
}

\medskip\noindent\textbf{Default English instructions for thumbnail diagnosis}\par\nobreak
{\footnotesize\ttfamily\raggedright
\noindent You are a senior pathologist reviewing a high-resolution whole-slide overview thumbnail, not a high-power ROI crop.\par\smallskip
\noindent Give a whole-slide level diagnostic assessment based only on visible overview morphology and the organ hint. Do not claim cellular details that cannot be confirmed from the thumbnail and do not invent unavailable findings.\par\smallskip
\noindent Use overview-level evidence such as tissue distribution, stain-density differences, architectural disorder, lesion boundary, necrosis, hemorrhage, fibrosis, and other clearly visible global patterns.\par\smallskip
\noindent Since this run has no triplet paths, set key\_regions to [] unless you can clearly describe an overview region. In recommended\_review, state the focus for manual review or high-power ROI review.\par
}

\medskip
\noindent GPT-4.1 scored the explicitly favored diagnosis under a pathologist-defined rubric (Methods~\ref{m:autonomous}). The same prompt and input fields were used for both report-generation conditions. The system prompt was versioned as \texttt{lnzl\_\allowbreak judge\_\allowbreak v7\_\allowbreak cross\_\allowbreak language\_\allowbreak semantic\_\allowbreak 100\_\allowbreak point}. Each user message was a JSON object with six fields: \texttt{slide\_id}, \texttt{ground\_truth\_organ}, \texttt{predicted\_organ}, \texttt{ground\_truth}, \texttt{explicit\_conclusion} and \texttt{review\_recommendation}. The model and input-condition labels were withheld. The scoring entry in Supplementary Data~4 contains the verbatim system prompt, including the bilingual examples and output schema, and the user-message template. Scores from this evaluation are shown in Fig.~\ref{fig:report_examples} and Supplementary Tables~\ref{tab:clinical_autonomous} and~\ref{tab:clinical_autonomous_rubric}.\par\smallskip

\noindent For the breast WSI in Fig.~\ref{fig:report_examples}, the sign-out reference recorded invasive breast carcinoma of no special type, grade II, with 15\% high-grade DCIS. The judge credited the favored invasive cancer type and considered the possible DCIS component and reported atypia partially concordant with the reference. The model did not specify grade II or the proportion of DCIS. The judge awarded 93 of 100 points, including 3 of 6 for visible features. The coloured links connect verbatim report excerpts with the displayed path observations.

\medskip\noindent Selected passages from the scoring system prompt are reproduced below.\par\nobreak
{\footnotesize\ttfamily\raggedright
\noindent - Score only the provided explicit\_conclusion.\par
\noindent - Evaluate pathology semantics independent of output language. The prediction may be in Chinese, English, or mixed Chinese-English.\par
\noindent - Score four dimensions independently on a 100-point scale: diagnosis direction 20, basic cancer type 50, histologic details 20, and case-specific review recommendations 10.\par
\noindent - Return one JSON object only. No markdown.\par
}
\endgroup

\TripletSINoteBreak
\begingroup
\refstepcounter{suppnote}\label{note:pathway_training_example}
\noindent{\large\textbf{Supplementary Note \thesuppnote\ $|$ An example of a serialized pathway training sample}}\par
\ifdefined\TripletArxivVersion\nobreak\fi
\vspace{5pt}
\noindent This breast pathology example (TCGA-A1-A0SJ-01Z-00-DX1, \texttt{path1}) was used for pathway supervised fine-tuning (Methods~\ref{m:sft}). The loader record contains a system message and four user--assistant turns. The first three \texttt{\textless{}image\textgreater{}} tokens refer to the ROIs below, in order. The fourth turn integrates the preceding observations. The assistant messages are the training targets. Message text is reproduced verbatim, with line breaks adapted for display. Supplementary Data~5 provides the JSON record and the three original ROI image files.\par
\smallskip
\noindent\makebox[\linewidth][c]{\includegraphics[width=84mm]{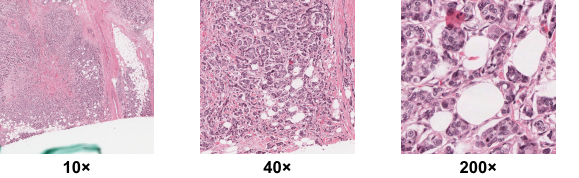}}\par\smallskip
{\fontsize{9.5}{11.2}\selectfont\raggedright
\setlength{\parskip}{2pt}

\noindent\textbf{System} You are a helpful pathology assistant.\par
\vspace{3pt}\noindent\textbf{Turn 1, user} \textless{}image\textgreater{} Organ/site: Breast This image shows tissue at 10\ensuremath{\times} magnification. In one to two concise sentences, describe the overall architectural pattern and tissue distribution, including growth arrangement, relative cellular density, and the general stromal background. Use professional morphological terms only, and describe strictly what is visible without inference or diagnosis.\par
\noindent\textbf{Turn 1, assistant} \textless{}low\textgreater{} Microscopically, tumor cells are densely distributed, exhibiting irregular glandular structures and solid sheet-like infiltration, with some areas forming a trabecular arrangement. The nuclear atypia is prominent. The stromal background shows a fibroproliferative response, accompanied by moderately dense lymphocyte infiltration, with uneven distribution. Ductal structures are present locally but are mostly destroyed or replaced, indicating an invasive growth pattern. \textless{}/low\textgreater{}\par
\vspace{3pt}\noindent\textbf{Turn 2, user} \textless{}image\textgreater{} Organ/site: Breast This image shows tissue at 40\ensuremath{\times} magnification. In one to two sentences, describe the dominant cellular arrangement and cytological appearance, including nuclear size and staining intensity, cytoplasmic amount, and associated stromal features if present. Avoid diagnostic language and describe only clearly observable features.\par
\noindent\textbf{Turn 2, assistant} \textless{}mid\textgreater{} Under high magnification, tumor cells are observed to be arranged in irregular nests and clusters with loss of polarity and marked cellular overlapping. The cytoplasm is moderate in amount, displays mild eosinophilia, and the staining is relatively uniform. The nuclei vary in size, exhibit marked hyperchromasia, with an increased nuclear/cytoplasmic ratio. The chromatin is coarsely granular, and prominent nucleoli are observed in some sections. There is minor vascular infiltration within the stroma, and no calcification or comedonecrosis is identified. \textless{}/mid\textgreater{}\par
\vspace{3pt}\noindent\textbf{Turn 3, user} \textless{}image\textgreater{} Organ/site: Breast This image shows tissue at 200\ensuremath{\times} magnification. In one to two sentences, describe the visible cytological features, focusing on nuclear morphology, chromatin pattern, nuclear-to-cytoplasmic ratio, and cellular density. Mention mitotic figures only if they are clearly identifiable, and avoid any speculative or diagnostic interpretation.\par
\noindent\textbf{Turn 3, assistant} \textless{}high\textgreater{} Under high magnification, tumor cells can be seen arranged in nest-like structures, with marked nuclear atypia, variation in nuclear size, irregular shapes, thickened and irregular nuclear membranes, and coarse granular and unevenly distributed chromatin. Some nuclei contain prominent eosinophilic nucleoli, numbering 1 to 2. The cytoplasmic volume is relatively low, with an increased nuclear-to-cytoplasmic ratio, and some cells contain vacuole-like structures within the cytoplasm. Occasional pathological mitotic figures are observed in the stroma, indicating active proliferation. \textless{}/high\textgreater{}\par
\vspace{3pt}\noindent\textbf{Turn 4, user} Organ/site: Breast Based on the preceding descriptions of multiple images, synthesize and analyze their histologic relationships, then provide the chain of thinking and the final diagnosis.\par
\noindent\textbf{Turn 4, assistant} \textless{}think\textgreater{} Because under the 10\ensuremath{\times} magnification, deeply purple solid areas with significant increase in cellular density, compact structure and unclear boundaries were observed, suggesting the presence of a suspicious neoplastic lesion. Further focus on this region was employed to verify its histological characteristics. At 40\ensuremath{\times} magnification, a region with high cellular density and disordered structure was found at coordinate (600, 700), accompanied by a conspicuous aggregation of atypical cells and disruption of glandular structures, along with features such as enlarged and hyperchromatic nuclei. These features supported the suggestion of malignant potential observed at the 10\ensuremath{\times} level and reinforced the suspicion of a neoplastic lesion. Subsequently, under 200\ensuremath{\times} magnification, tumor cells were observed arranged in nests, with marked nuclear atypia, prominent nucleoli, increased N/C ratio, and occasional pathological mitotic figures in the stroma. These high magnification details not only confirmed the structural abnormalities seen at low magnification but also revealed evidence of active proliferation, ultimately leading to the conclusion that this area exhibits definitive malignant morphological characteristics, consistent with the typical manifestations of an invasive tumor. \textless{}/think\textgreater{} \textless{}answer\textgreater{} This area exhibits significant cellular atypia, structural disarray, and increased proliferative activity, suggesting invasive carcinoma. \textless{}/answer\textgreater{}\par
}
\endgroup


\begin{figure*}[!t]
\centering
\includegraphics[width=179mm]{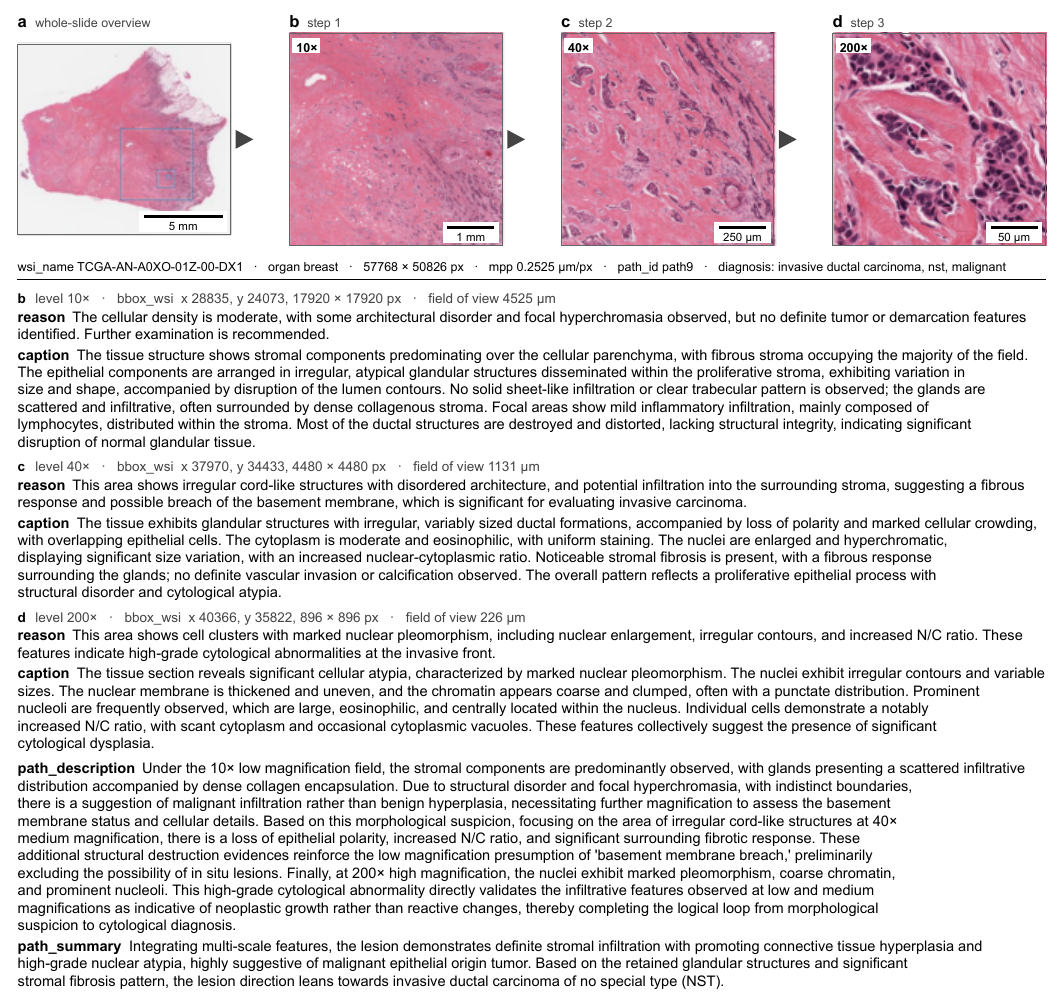}
\caption{\textbf{Structure of a pathologist-verified TRIPLET record.} One complete record from the TRIPLET corpus, shown field by field with no text abridged. \textbf{a}, Whole-slide image with the three regions of interest (ROIs) visited by the reasoning path outlined in blue; the 200$\times$ ROI is drawn at a minimum box size so that it remains visible at print scale. \textbf{b}--\textbf{d}, The corresponding fields at 10$\times$, 40$\times$ and 200$\times$; arrows mark the zoom actions between consecutive steps. Beneath the panels, the record-level fields (\texttt{wsi\_name}, \texttt{organ}, whole-slide size, \texttt{mpp}, \texttt{path\_id}) are followed, for each step, by \texttt{level} and \texttt{bbox\_wsi} and then the two step-level fields: \texttt{reason}, the observation that motivated moving to that region, and \texttt{caption}, the morphology recorded there. The record closes with \texttt{path\_description}, the multi-scale narrative that ties the three steps together, and \texttt{path\_summary}, the diagnostic conclusion the chain supports. Field names and text are reproduced verbatim from the English-language records. The record shown is a breast case (slide TCGA-AN-A0XO-01Z-00-DX1, \texttt{path9}) whose chain terminates in an invasive ductal carcinoma (no special type) diagnosis direction. Scale bars, 5\,mm (\textbf{a}), 1\,mm (\textbf{b}), 250\,$\mu$m (\textbf{c}) and 50\,$\mu$m (\textbf{d}).}
\label{fig:edf_triplet_record_format}
\end{figure*}

\begin{figure*}[!t]
\centering
\includegraphics[width=180mm]{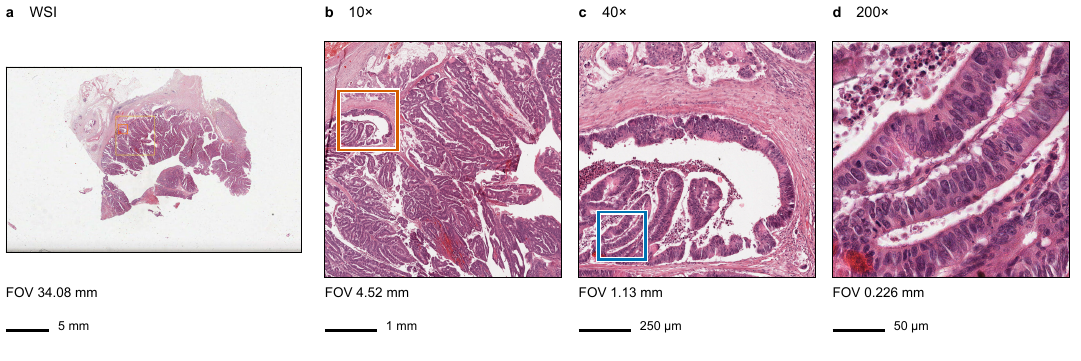}
\caption{\textbf{Physical field-of-view definition of TRIPLET magnifications.} \textbf{a}, Overview of one TCGA colorectal WSI (TCGA-D5-6538) with a selected pathway marked on the tissue. \textbf{b}--\textbf{d}, Spatially nested 10$\times$, 40$\times$ and 200$\times$ ROIs from that pathway. Outlines in \textbf{b} and \textbf{c} indicate the location of the next ROI. All three crops use level-0 WSI coordinates. The values beneath the images give physical field-of-view (FOV) widths, calculated from the recorded \texttt{bbox\_wsi} and slide MPP (0.252\,$\mu$m per pixel), not from the $1{,}024\times1{,}024$-pixel output. Scale bars, 5\,mm (\textbf{a}), 1\,mm (\textbf{b}), 250\,$\mu$m (\textbf{c}) and 50\,$\mu$m (\textbf{d}). These saved ROIs originated in an earlier generation batch, so their recorded crop widths differ slightly from the current pipeline's recalculation at this MPP. The TRIPLET 200$\times$ definition specifies a physical tissue field, not 200$\times$ optical acquisition.}
\label{fig:physical_fov}
\end{figure*}

\begin{figure*}[!t]
\centering
\includegraphics[width=180mm]{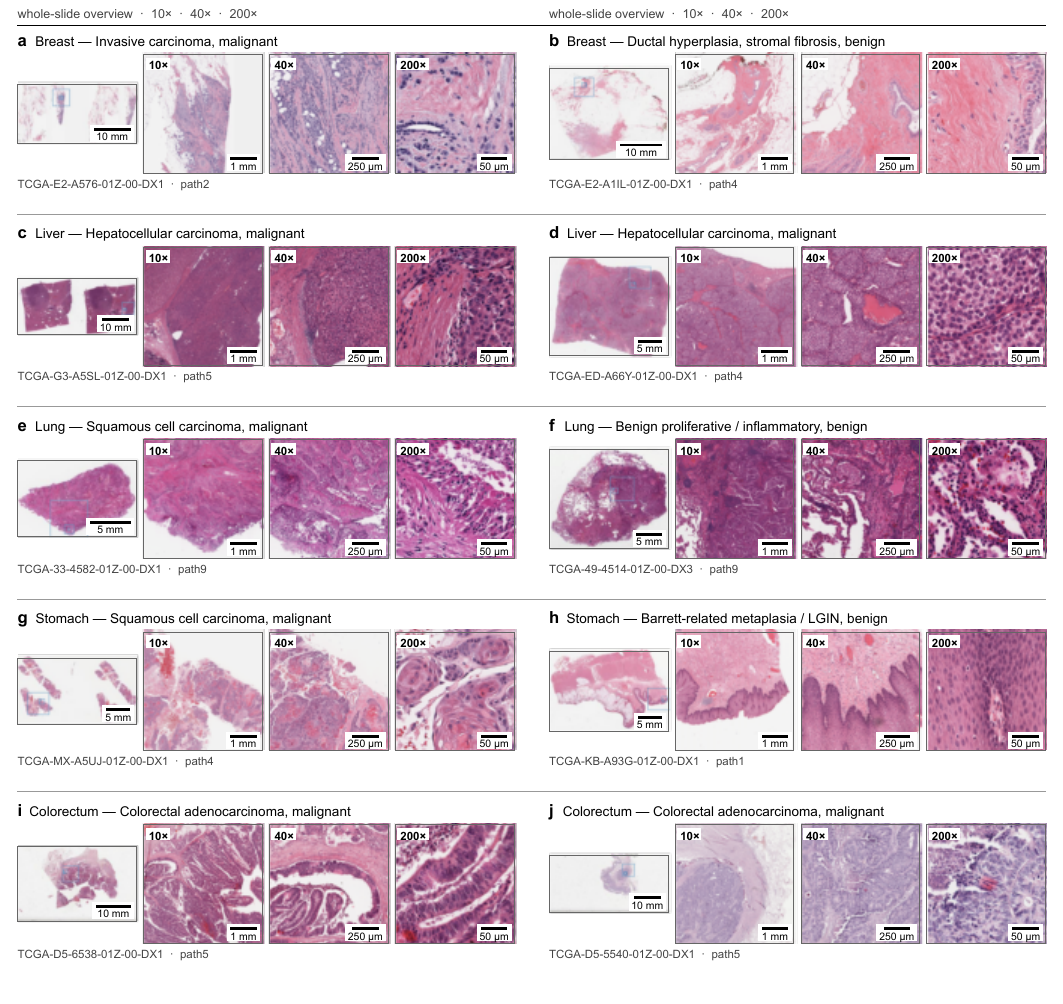}
\caption{\textbf{Diversity of TRIPLET reasoning paths across organs and diagnosis directions.} \textbf{a}--\textbf{j}, Ten pathologist-verified reasoning paths, each with the maximum reviewer quality score, drawn from ten distinct whole-slide images and covering five organ systems, two paths per organ: \textbf{a},\textbf{b}, breast; \textbf{c},\textbf{d}, liver; \textbf{e},\textbf{f}, lung; \textbf{g},\textbf{h}, stomach; \textbf{i},\textbf{j}, colorectum. Seven chains terminate in a malignant diagnosis direction and three in a benign one (\textbf{b}, \textbf{f} and \textbf{h}), showing that the corpus contains inspection pathways that argue against malignancy as well as pathways that support it. For each record, the leftmost panel is the whole-slide overview with the three ROIs visited by the path outlined in blue (the 200$\times$ ROI is drawn at a minimum box size to remain visible at print scale), followed by the corresponding fields at 10$\times$, 40$\times$ and 200$\times$. None of these records is the one shown in Supplementary Fig.~\ref{fig:edf_triplet_record_format}. Field text is deliberately omitted here so that no passage is truncated; the complete \texttt{reason}, \texttt{caption}, \texttt{path\_description} and \texttt{path\_summary} of every record shown in this figure are provided verbatim in Supplementary Data~1. Slide identifiers are TCGA diagnostic-slide barcodes. Scale bars are annotated in each panel.}
\label{fig:edf_triplet_corpus_diversity}
\end{figure*}

\begin{figure*}
\centering
\includegraphics[width=\textwidth]{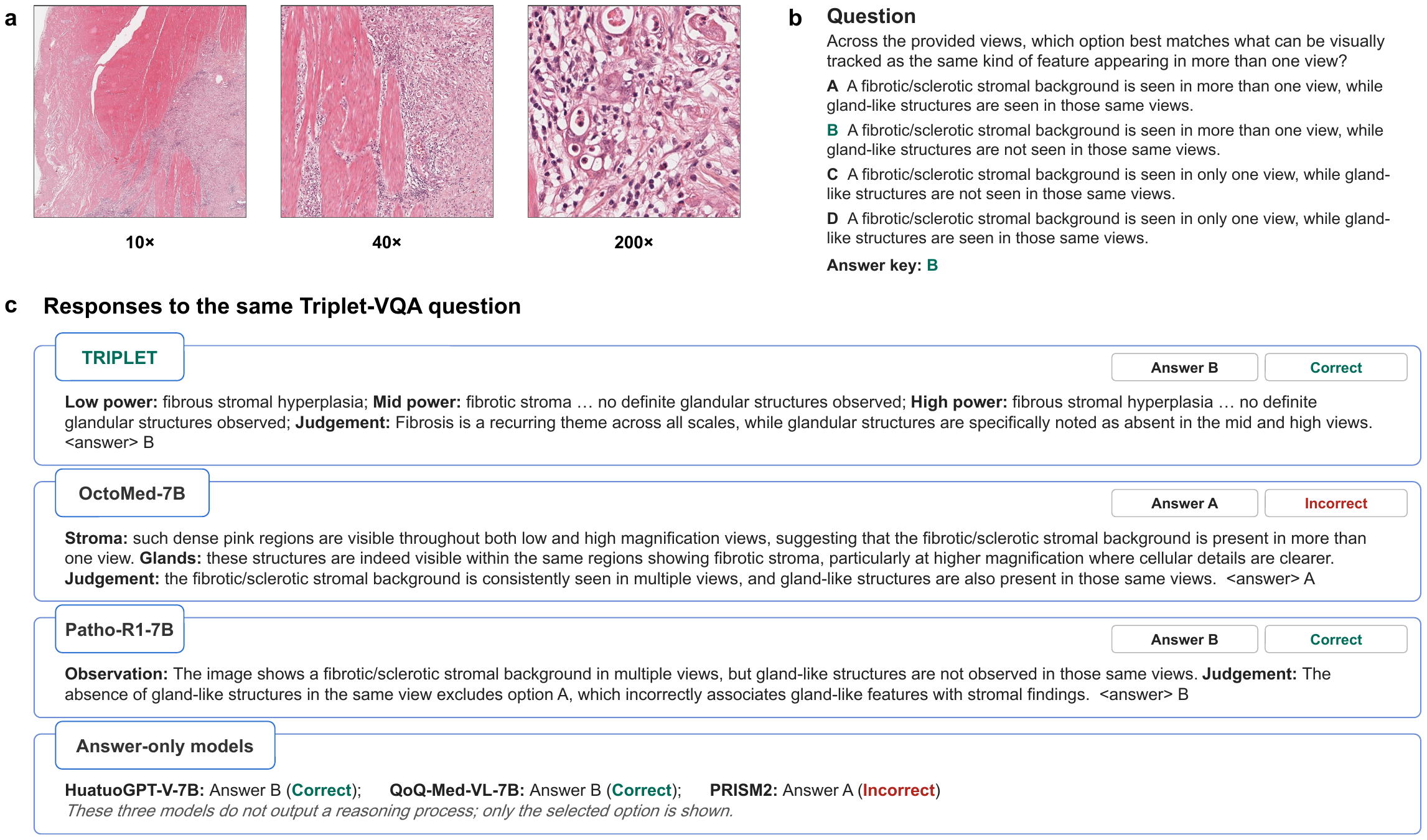}
\caption{\textbf{Representative Triplet-VQA question: correspondence.} \textbf{a}, The three aligned ROIs (10$\times$, 40$\times$ and 200$\times$) of one held-out gastric pathway, provided with the question. \textbf{b}, Question, options and answer key. The reference rationale, derived from the pathologist-verified scale-specific findings, is that fibrotic or sclerotic stroma is recorded at intermediate and high magnification, whereas glandular structures are recorded as absent at intermediate magnification and are not recorded in any other view. \textbf{c}, Illustrative responses from six models. The responses of \ours{}, OctoMed-7B and Patho-R1-7B are each condensed to no more than 100 words; excerpts are verbatim fragments of each model's reasoning, ellipses mark omitted text, and the bold labels were added to indicate the part of the response. Some responses, including those of \ours{}, refer to the model's own scale-wise observations as `descriptions' or `lists'; these phrases were omitted, and no text other than the question and options was provided (Supplementary Note~\ref{note:prompts}). HuatuoGPT-V-7B, QoQ-Med-VL-7B and PRISM2 do not output a reasoning process; only the option each selected is shown. Correct and incorrect labels refer to the selected option, not to the validity of every statement in a model response. Supplementary Figs.~\ref{fig:tvqa_B}--\ref{fig:tvqa_E} show questions for the confirmation, localization, explanation and diagnosis dimensions in the same layout. The questions in these figures were selected post hoc, one per dimension and each from a different organ system, from a random sample of 50 test questions (ten per dimension), among those answered correctly by \ours{}; they illustrate the dimensions and do not indicate average performance (Supplementary Table~\ref{tab:scale_vqa}).}
\label{fig:tvqa_A}
\end{figure*}

\begin{figure*}
\centering
\includegraphics[width=\textwidth]{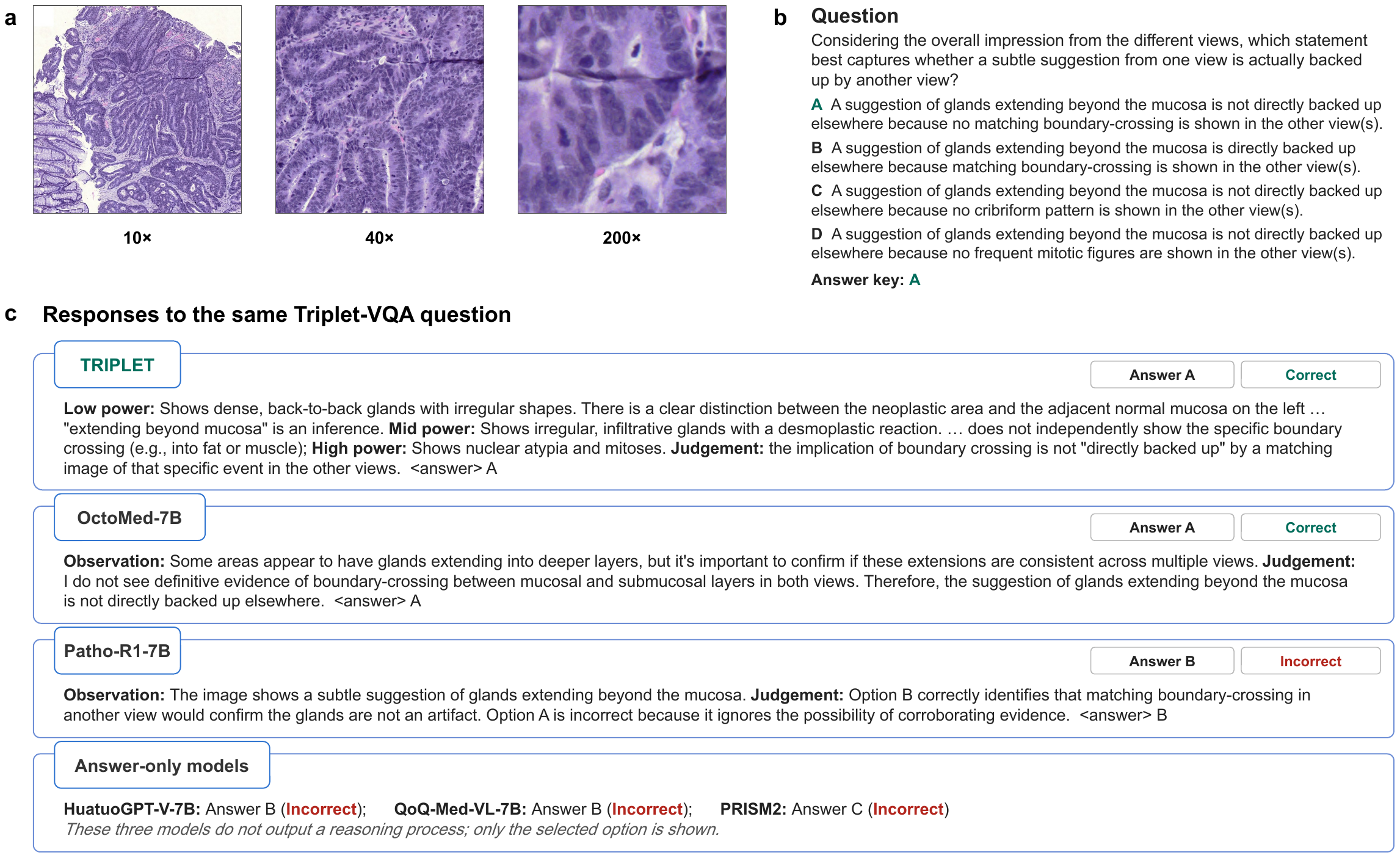}
\caption{\textbf{Representative Triplet-VQA question: confirmation.} Layout as in Supplementary Fig.~\ref{fig:tvqa_A}, for a held-out colorectal pathway. The reference rationale is that extension of glands into the submucosa is recorded in only one view, and no other view records a matching boundary-crossing feature.}
\label{fig:tvqa_B}
\end{figure*}

\begin{figure*}
\centering
\includegraphics[width=\textwidth]{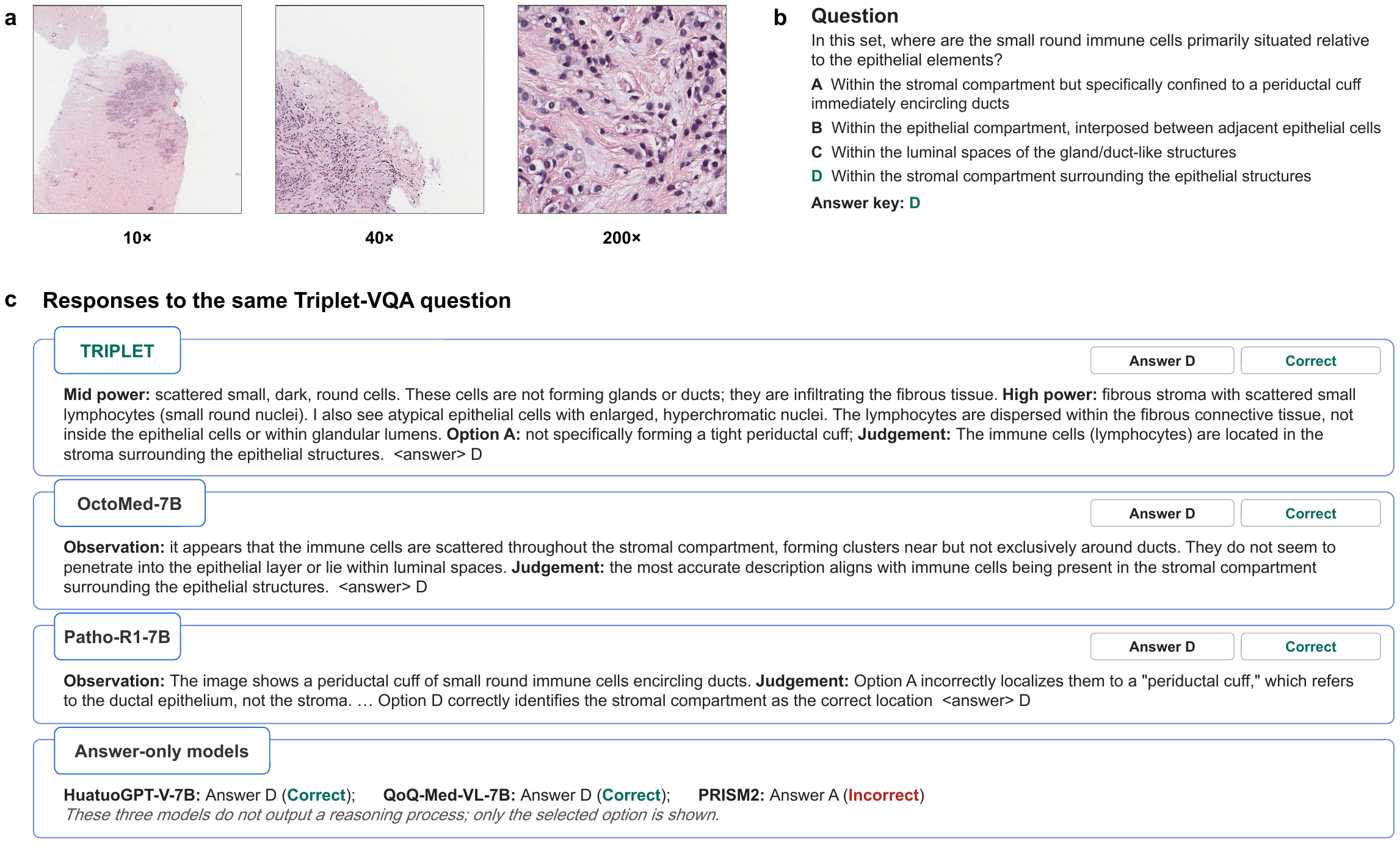}
\caption{\textbf{Representative Triplet-VQA question: localization.} Layout as in Supplementary Fig.~\ref{fig:tvqa_A}, for a held-out breast pathway. The reference rationale is that the immune cells are recorded as aggregates and diffuse populations in the stroma, not within epithelial layers or luminal spaces, and not in an exclusively periductal distribution.}
\label{fig:tvqa_C}
\end{figure*}

\begin{figure*}
\centering
\includegraphics[width=\textwidth]{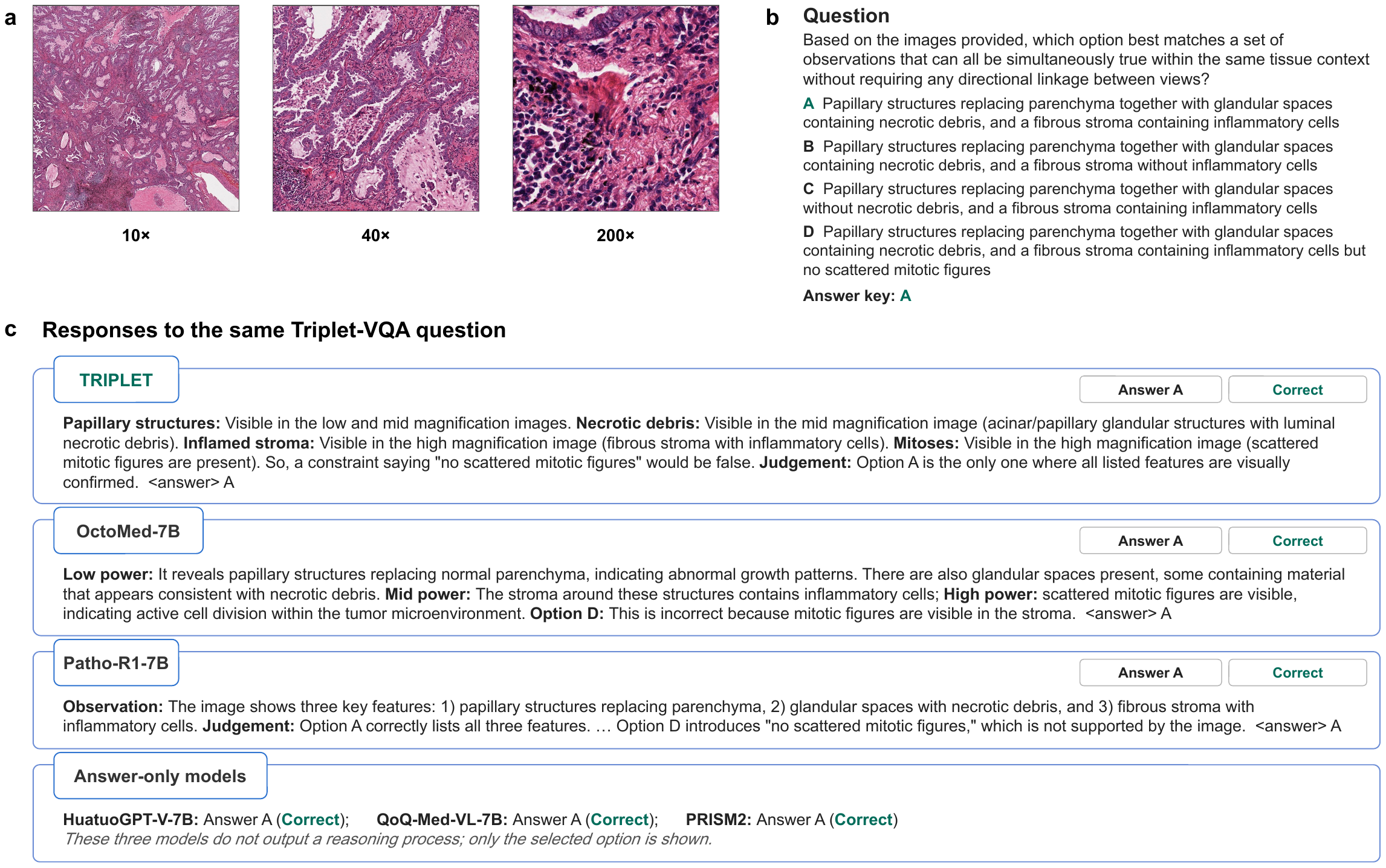}
\caption{\textbf{Representative Triplet-VQA question: explanation.} Layout as in Supplementary Fig.~\ref{fig:tvqa_A}, for a held-out lung pathway. The reference rationale is that the views show papillary structures at low magnification, necrotic debris within glandular spaces at intermediate magnification and fibrous stroma with inflammatory cells at high magnification; options B and C alter one of these observations, whereas option D adds an unsupported claim that scattered mitotic figures are absent. All six models selected the correct option for this question.}
\label{fig:tvqa_D}
\end{figure*}

\begin{figure*}
\centering
\includegraphics[width=\textwidth]{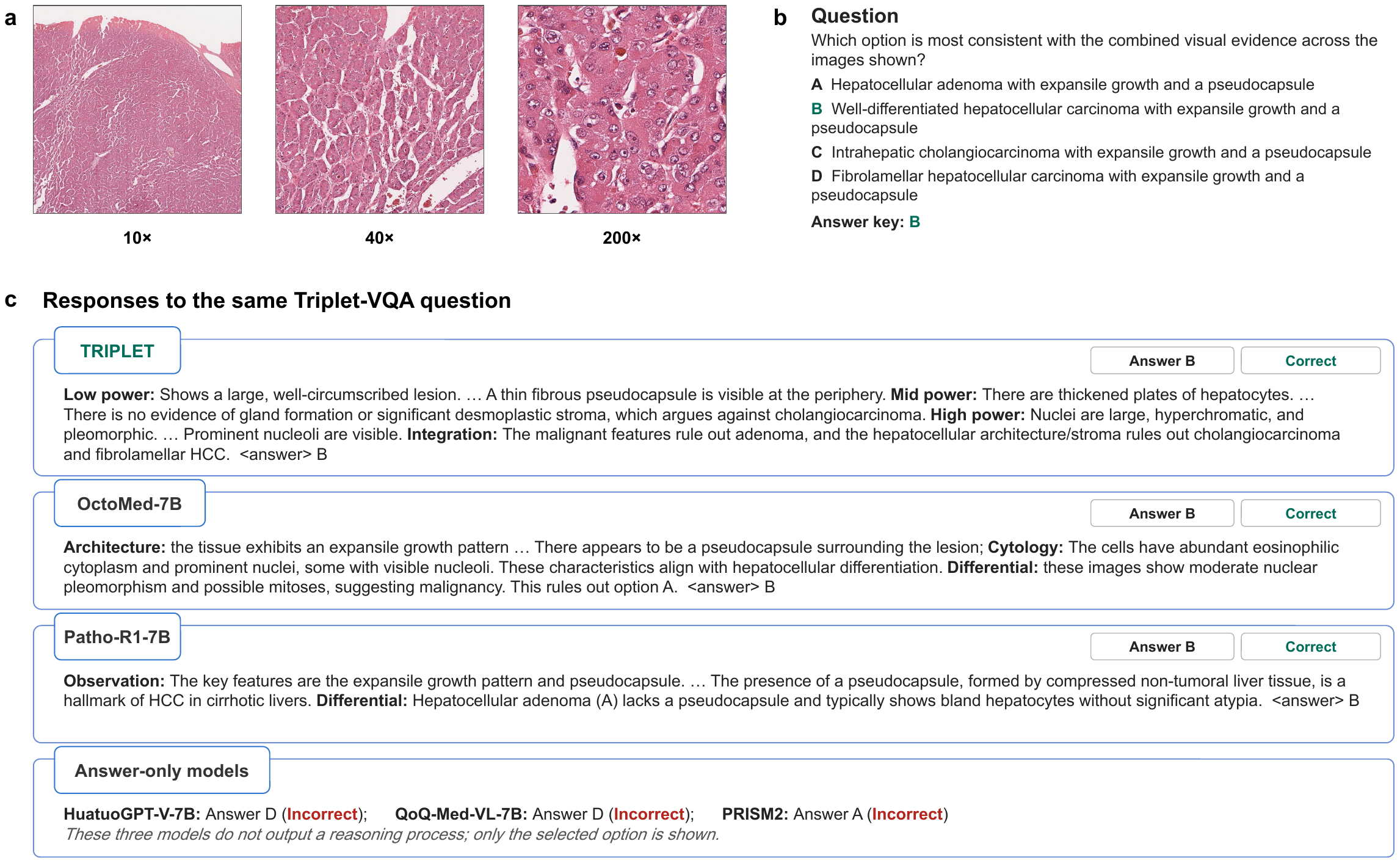}
\caption{\textbf{Representative Triplet-VQA question: diagnosis.} Layout as in Supplementary Fig.~\ref{fig:tvqa_A}, for a held-out liver pathway. The reference rationale cites an expansile, pseudocapsulated mass with thickened hepatocyte plates and malignant cytologic atypia in hepatocyte-lineage cells, without the bland cytology of adenoma, the gland formation of cholangiocarcinoma or the lamellar fibrosis of fibrolamellar carcinoma.}
\label{fig:tvqa_E}
\end{figure*}


\clearpage

\ifdefined\TripletArxivVersion
  \makeatletter
  \setlength{\@fpsep}{8pt plus 2pt}
  \makeatother
  \begin{table*}[!p]
\else
  \begin{table*}[!htb]
\fi
\centering
\caption{\textbf{ROI classification across comparison models.}}
\label{tab:classification_complete}
\footnotesize
\setlength{\tabcolsep}{3.5pt}
\begin{lrbox}{\sitabbox}
\begin{adjustbox}{max width=\textwidth}
\begin{tabular*}{\textwidth}{@{\extracolsep{\fill}}l*{9}{c}@{}}
\toprule
 & \multicolumn{4}{c}{Medical} & \multicolumn{4}{c}{Pathology-specific} & \\
\cmidrule(lr){2-5}\cmidrule(lr){6-9}
Benchmark & \shortstack{HuatuoGPT-\\V-7B} & \shortstack{Lingshu-\\7B} & \shortstack{QoQ-Med-\\VL-7B} & \shortstack{OctoMed-\\7B} & \shortstack{Quilt-\\LLaVA} & CLOVER & \shortstack{Patho-R1-\\7B} & PRISM2 & \ours{} \\
\midrule
\multicolumn{10}{@{}l}{\emph{ROI classification, accuracy (\%)}} \\
\tabindent Chaoyang & 40.7 & 53.0 & 48.6 & 48.8 & 21.0 & 45.9 & 54.8 & 35.2 & \textbf{61.1} \\
\tabindent Herlev & 13.9 & 17.9 & 20.8 & 21.5 & 12.8 & 24.8 & 18.3 & 22.6 & \textbf{26.6} \\
\tabindent GasHisSDB & 43.2 & 54.0 & 52.4 & 47.4 & 53.8 & 57.7 & 43.6 & 46.1 & \textbf{61.6} \\
\addlinespace
\multicolumn{10}{@{}l}{\emph{ROI classification, macro-F1 (\%)}} \\
\tabindent Chaoyang & 17.7 & 25.6 & 28.8 & 32.4 & 15.6 & 32.7 & 27.5 & 29.7 & \textbf{43.3} \\
\tabindent Herlev & \phantom{0}4.4 & \phantom{0}9.0 & \phantom{0}9.0 & 18.1 & \phantom{0}9.5 & 17.7 & 14.4 & 10.2 & \textbf{20.8} \\
\tabindent GasHisSDB & 14.8 & 52.6 & 50.9 & 44.8 & 53.1 & 37.6 & 24.7 & 45.3 & \textbf{61.3} \\
\bottomrule
\end{tabular*}
\end{adjustbox}
\end{lrbox}\usebox{\sitabbox}
\par\vspace{3pt}
\begin{minipage}{\wd\sitabbox}\footnotesize\raggedright
Accuracy and macro-F1 are reported as percentages for nine models on the three ROI datasets in Fig.~\ref{fig:benchmark_results}d. Highest values in each row are in bold. Confidence intervals and paired tests are given in Supplementary Table~\ref{tab:roi_ci}.
\end{minipage}
\end{table*}

\begin{table*}[!p]
\centering
\caption{\textbf{ROI classification with 95\% confidence intervals and paired tests.}}
\label{tab:roi_ci}
\scriptsize
\setlength{\tabcolsep}{4pt}
\begin{lrbox}{\sitabbox}
\begin{tabular*}{\textwidth}{@{\extracolsep{\fill}}lcccc@{}}
\toprule
Dataset and model & Accuracy (95\% CI) & $P$ & Macro-F1 (95\% CI) & $P$ \\
\midrule
\multicolumn{5}{@{}l}{\emph{Chaoyang}} \\
\tabindent HuatuoGPT-V-7B & 40.7 (37.9--43.7) & $<$0.0001 & 17.7 (16.6--18.8) & $<$0.0001 \\
\tabindent Lingshu-7B & 53.0 (50.1--55.9) & $<$0.0001 & 25.6 (23.8--27.5) & $<$0.0001 \\
\tabindent QoQ-Med-VL-7B & 48.6 (45.4--51.5) & $<$0.0001 & 28.8 (26.4--31.2) & 0.0020 \\
\tabindent OctoMed-7B & 48.8 (45.8--51.9) & $<$0.0001 & 32.4 (29.9--34.7) & $<$0.0001 \\
\tabindent Quilt-LLaVA & 21.0 (18.5--23.4) & $<$0.0001 & 15.6 (13.5--17.6) & $<$0.0001 \\
\tabindent CLOVER & 45.9 (42.8--48.8) & $<$0.0001 & 32.7 (30.6--35.0) & $<$0.0001 \\
\tabindent Patho-R1-7B & 54.8 (51.7--57.8) & $<$0.0001 & 27.5 (26.3--28.6) & $<$0.0001 \\
\tabindent PRISM2 & 35.2 (32.4--38.2) & $<$0.0001 & 29.7 (27.1--32.4) & $<$0.0001 \\
\tabindent \ours{} & 61.1 (58.1--63.9) & Ref. & 43.3 (41.0--45.6) & Ref. \\
\multicolumn{5}{@{}l}{\emph{Herlev}} \\
\tabindent HuatuoGPT-V-7B & 13.9 (9.5--17.9) & 6.1$\times$10$^{-4}$ & 4.4 (3.0--5.7) & $<$0.0001 \\
\tabindent Lingshu-7B & 17.9 (13.2--22.7) & 0.028 & 9.0 (6.7--14.3) & 3.0$\times$10$^{-4}$ \\
\tabindent QoQ-Med-VL-7B & 20.8 (16.1--25.6) & 0.16 & 9.0 (5.8--12.0) & 0.0019 \\
\tabindent OctoMed-7B & 21.5 (16.4--26.3) & 0.28 & 18.1 (13.1--22.8) & 0.14 \\
\tabindent Quilt-LLaVA & 12.8 (8.8--16.8) & 3.0$\times$10$^{-4}$ & 9.5 (6.3--12.7) & 5.0$\times$10$^{-4}$ \\
\tabindent CLOVER & 24.8 (19.7--30.3) & 0.84 & 17.7 (13.4--21.8) & 0.30 \\
\tabindent Patho-R1-7B & 18.3 (13.9--23.0) & 0.048 & 14.4 (10.1--18.4) & 0.016 \\
\tabindent PRISM2 & 22.6 (17.9--27.7) & 0.29 & 10.2 (7.3--13.8) & 0.0018 \\
\tabindent \ours{} & 26.6 (21.5--32.1) & Ref. & 20.8 (16.4--25.2) & Ref. \\
\multicolumn{5}{@{}l}{\emph{GasHisSDB}} \\
\tabindent HuatuoGPT-V-7B & 43.2 (41.2--45.1) & $<$0.0001 & 14.8 (14.1--15.5) & $<$0.0001 \\
\tabindent Lingshu-7B & 54.0 (52.1--55.9) & $<$0.0001 & 52.6 (50.7--54.5) & $<$0.0001 \\
\tabindent QoQ-Med-VL-7B & 52.4 (50.4--54.2) & $<$0.0001 & 50.9 (48.8--52.8) & $<$0.0001 \\
\tabindent OctoMed-7B & 47.4 (45.5--49.5) & $<$0.0001 & 44.8 (42.8--46.8) & $<$0.0001 \\
\tabindent Quilt-LLaVA & 53.8 (51.9--56.0) & $<$0.0001 & 53.1 (51.1--55.2) & $<$0.0001 \\
\tabindent CLOVER & 57.7 (56.7--60.5) & 0.020 & 37.6 & -- \\
\tabindent Patho-R1-7B & 43.6 (41.7--45.6) & $<$0.0001 & 24.7 (23.6--25.9) & $<$0.0001 \\
\tabindent PRISM2 & 46.1 (44.1--48.0) & $<$0.0001 & 45.3 (43.4--47.2) & $<$0.0001 \\
\tabindent \ours{} & 61.6 (59.6--63.3) & Ref. & 61.3 (59.3--63.1) & Ref. \\
\bottomrule
\end{tabular*}
\end{lrbox}\usebox{\sitabbox}
\par\vspace{3pt}
\begin{minipage}{\wd\sitabbox}\footnotesize\raggedright
Accuracy and macro-F1 (\%) for the three ROI datasets in Supplementary Table~\ref{tab:classification_complete}; point estimates match that table. Confidence intervals are 95\% percentile intervals from 1,000 bootstrap resamples of the images. $P$, two-sided paired test of each model against \ours{} on per-image predictions (accuracy, exact McNemar test; macro-F1, permutation test with 10,000 permutations), not adjusted for multiple comparisons. Ref., reference model; --, not available.
\end{minipage}
\end{table*}

\begin{table*}[!p]
\centering
\caption{\textbf{Whole-slide classification across comparison models.}}
\label{tab:wsi_classification}
\footnotesize
\setlength{\tabcolsep}{4pt}
\begin{tabular*}{\textwidth}{@{\extracolsep{\fill}}l*{6}{c}@{}}
\toprule
 & \multicolumn{2}{c}{CAMELYON-16} & \multicolumn{2}{c}{BRACS} & \multicolumn{2}{c}{CPTAC-LUNG} \\
\cmidrule(lr){2-3}\cmidrule(lr){4-5}\cmidrule(lr){6-7}
Model & ACC (\%) & Macro-F1 (\%) & ACC (\%) & Macro-F1 (\%) & ACC (\%) & Macro-F1 (\%) \\
\midrule
Qwen2.5-VL-7B & 44.44 & 36.40 & 15.12 & 6.70 & 48.09 & 39.46 \\
Qwen3.5-9B & 51.48 & \textbf{51.48} & 16.28 & 10.36 & 48.09 & 47.62 \\
HuatuoGPT-V-7B & 42.96 & 33.90 & 9.30 & 7.76 & 48.99 & 37.91 \\
Lingshu-7B & 44.81 & 40.20 & 12.79 & 2.94 & 53.03 & 39.24 \\
QoQ-Med-VL-7B & 42.96 & 35.10 & 23.26 & 17.69 & 48.54 & 48.92 \\
OctoMed-7B & 41.85 & 32.39 & 1.16 & 1.85 & 49.66 & 40.73 \\
Quilt-LLaVA & 49.26 & 48.39 & 20.93 & 11.79 & 47.64 & 47.38 \\
CLOVER & 50.74 & 50.69 & 16.28 & 12.02 & 44.49 & 44.45 \\
Patho-R1-7B & 53.70 & 42.07 & 12.79 & 5.12 & 51.91 & 39.89 \\
PRISM2 & 42.22 & 32.60 & 9.30 & 4.49 & 50.79 & 44.29 \\
\ours{} & \textbf{57.78} & 48.62 & \textbf{24.42} & \textbf{18.36} & \textbf{53.26} & \textbf{53.06} \\
\bottomrule
\end{tabular*}
\par\vspace{3pt}
\begin{minipage}{\textwidth}\footnotesize\raggedright
ACC denotes accuracy. Macro-F1 is the unweighted mean of class-wise F1 scores. Bold indicates the highest value in each column. The accuracy values for the models shown in Fig.~\ref{fig:benchmark_results}d are taken from the same benchmark results.
\end{minipage}
\end{table*}

\begin{table*}[!t]
\centering
\caption{\textbf{Per-center accuracy in the autonomous-diagnosis study.}}
\label{tab:clinical_autonomous}
\footnotesize
\setlength{\tabcolsep}{4pt}
\begin{lrbox}{\sitabbox}
\begin{adjustbox}{max width=\textwidth}
\begin{tabular*}{\textwidth}{@{\extracolsep{\fill}}l*{9}{c}cc@{}}
\toprule
 & \multicolumn{9}{c}{Basic cancer-type accuracy by center (\%)} & \multicolumn{2}{c}{Pooled accuracy, \% (95\% CI)} \\
\cmidrule(lr){2-10} \cmidrule(l){11-12}
Model & LNCH & SSPH & SGH & SXCH & FJCH & PUMCH & NBPC & BCH & EHBH & All centers & Excluding EHBH \\
WSIs, \textit{n} & 20 & 20 & 20 & 20 & 20 & 20 & 20 & 10 & 10 & 160 & 150 \\
\midrule
\multicolumn{12}{@{}l}{\textit{TRIPLET pipeline}} \\
\textbf{\ours}     & \textbf{100} & \textbf{100} & \textbf{100} & \textbf{100} & \textbf{100} & \textbf{100} & \textbf{100} & \textbf{100} & \textbf{80} & \textbf{98.8 (95.6--99.7)} & \textbf{100.0 (97.5--100.0)} \\
Gemini~2.5 Pro           & \textbf{100} & 95 & 90 & 95 & 90 & 95 & 90 & 90 & 70 & 91.9 (86.6--95.2) & 93.3 (88.2--96.3) \\
Qwen3-VL-Plus       & 95 & 85 & \textbf{100} & 95 & 90 & 95 & 90 & 70 & \textbf{80} & 90.6 (85.1--94.2) & 91.3 (85.7--94.9) \\
\addlinespace
\multicolumn{12}{@{}l}{\textit{WSI thumbnail only}} \\
Gemini~2.5 Pro           & 55 & 50 & 75 & 80 & 40 & 50 & 35 & 0 & 0 & 48.1 (40.5--55.8) & 51.3 (43.4--59.2) \\
Qwen3-VL-Plus       & 55 & 55 & 80 & 70 & 40 & 55 & 35 & 0 & 0 & 48.8 (41.1--56.4) & 52.0 (44.1--59.8) \\
\bottomrule
\end{tabular*}
\end{adjustbox}
\end{lrbox}\usebox{\sitabbox}
\par\vspace{3pt}
\begin{minipage}{\wd\sitabbox}\footnotesize\raggedright
Basic cancer-type accuracy (\%) of model-only reports for the 160 WSIs in Fig.~\ref{fig:report_examples}a, judged against the clinical sign-out diagnosis (Methods~\ref{m:autonomous}). TRIPLET pipeline, each model ran the same ROI-selection and annotation script on the WSI; WSI thumbnail only, each arm received a single slide overview. Thumbnail results are reported under the study arm names Qwen3-VL-Plus and Gemini~2.5 Pro (Methods~\ref{m:autonomous}). Cases without a parsable diagnosis were counted as incorrect. EHBH references include mixed primary liver carcinomas and were adjudicated against the verbatim reference diagnosis (Methods~\ref{m:autonomous}); the last column is the sensitivity analysis excluding EHBH. Pooled accuracies are given with Wilson 95\% confidence intervals. Highest values in each column are in bold. LNCH, Liaoning Cancer Hospital \& Institute; SSPH, Shanghai Sixth People's Hospital; SGH, Shanghai General Hospital; SXCH, Shanxi Province Cancer Hospital; FJCH, Fujian Cancer Hospital; PUMCH, Peking Union Medical College Hospital; NBPC, Ningbo Clinical Pathology Diagnosis Center; BCH, Beijing Chest Hospital, Capital Medical University; EHBH, Eastern Hepatobiliary Surgery Hospital.
\end{minipage}
\end{table*}

\begin{table*}[!t]
\centering
\caption{\textbf{Rubric scores in the autonomous-diagnosis study.}}
\label{tab:clinical_autonomous_rubric}
\footnotesize
\setlength{\tabcolsep}{4.5pt}
\begin{lrbox}{\sitabbox}
\begin{tabular*}{\textwidth}{@{\extracolsep{\fill}}l*{8}{c}@{}}
\toprule
 & & & \multicolumn{4}{c}{Histological detail} & & \\
\cmidrule(lr){4-7}
 & Diagnosis & Basic & Subtype or & Differentiation & Visible & & Review & \\
Model & direction & cancer type & pattern & or grade & features & Subtotal & recommendations & Total \\
Maximum points & 20 & 50 & 8 & 6 & 6 & 20 & 10 & 100 \\
\midrule
\multicolumn{9}{@{}l}{\textit{TRIPLET pipeline}} \\
\textbf{\ours}     & \textbf{20.0} & \textbf{49.4} & \textbf{3.8} & 1.3 & \textbf{1.9} & \textbf{6.9} & \textbf{8.0} & \textbf{84.3 $\pm$ 8.5} \\
Gemini~2.5 Pro           & \textbf{20.0} & 45.9 & 2.4 & 0.8 & 0.6 & 3.8 & 6.7 & 76.4 $\pm$ 16.4 \\
Qwen3-VL-Plus       & \textbf{20.0} & 45.3 & 3.7 & \textbf{1.9} & 0.8 & 6.4 & 7.0 & 78.7 $\pm$ 18.0 \\
\addlinespace
\multicolumn{9}{@{}l}{\textit{WSI thumbnail only}} \\
Gemini~2.5 Pro           & 17.5 & 24.1 & 0.8 & 0.0 & 0.5 & 1.3 & 3.8 & 46.6 $\pm$ 31.0 \\
Qwen3-VL-Plus       & 15.5 & 24.4 & 0.4 & 0.2 & 0.4 & 1.0 & 5.5 & 46.4 $\pm$ 33.7 \\
\bottomrule
\end{tabular*}
\end{lrbox}\usebox{\sitabbox}
\par\vspace{3pt}
\begin{minipage}{\wd\sitabbox}\footnotesize\raggedright
Mean points per WSI on the 0--100 rubric (Methods~\ref{m:autonomous}) for the WSIs and arms in Supplementary Table~\ref{tab:clinical_autonomous}; totals are mean $\pm$ s.d. Histological-detail points were awarded only when the basic cancer type was correct, and review-recommendation points only when the diagnosis direction was correct. Components may not sum to the total because of rounding. Highest values in each column are in bold.
\end{minipage}
\end{table*}

\begin{table*}[!t]
\centering
\ifdefined\TripletArxivVersion
  \captionsetup{skip=3pt}
  \renewcommand{\arraystretch}{0.94}
  \setlength{\defaultaddspace}{2pt}
\fi
\caption{\textbf{Blinded report quality and reader preference by center.}}
\label{tab:clinical_blinded_review_by_center}
\footnotesize
\setlength{\tabcolsep}{4pt}
\begin{lrbox}{\sitabbox}
\begin{adjustbox}{max width=\textwidth}
\begin{tabular*}{\textwidth}{@{\extracolsep{\fill}}l cccc cccc@{}}
\toprule
 & \multicolumn{4}{c}{SXCH, 0--5 years of practice ($n=60$)} & \multicolumn{4}{c}{NBPC, 5--15 years of practice ($n=78$)} \\
\cmidrule(lr){2-5} \cmidrule(l){6-9}
Dimension & AI-assisted & Manual & $\Delta$ & $P$ & AI-assisted & Manual & $\Delta$ & $P$ \\
\midrule
Accuracy & 4.55 $\pm$ 0.75 & 4.37 $\pm$ 0.64 & +0.18 & 0.081 & 4.96 $\pm$ 0.19 & 4.69 $\pm$ 0.46 & +0.27 & $2.7\times10^{-5}$ \\
Description & 4.80 $\pm$ 0.40 & 3.40 $\pm$ 0.67 & +1.40 & $7.1\times10^{-11}$ & 4.92 $\pm$ 0.27 & 4.50 $\pm$ 0.50 & +0.42 & $5.8\times10^{-8}$ \\
Consistency & 4.65 $\pm$ 0.63 & 3.93 $\pm$ 0.66 & +0.72 & $6.6\times10^{-7}$ & 4.90 $\pm$ 0.31 & 4.87 $\pm$ 0.34 & +0.03 & 0.617 \\
Terminology & 4.72 $\pm$ 0.56 & 3.58 $\pm$ 0.65 & +1.13 & $1.8\times10^{-9}$ & 4.96 $\pm$ 0.19 & 4.92 $\pm$ 0.27 & +0.04 & 0.317 \\
Overall & 4.70 $\pm$ 0.46 & 3.97 $\pm$ 0.45 & +0.73 & $5.3\times10^{-9}$ & 4.95 $\pm$ 0.22 & 4.45 $\pm$ 0.50 & +0.50 & $6.1\times10^{-9}$ \\
Low overall impression (overall $\leq$2) & 0 & 0 & \textemdash{} & \textemdash{} & 0 & 0 & \textemdash{} & \textemdash{} \\
\addlinespace
\multicolumn{9}{@{}l}{\textit{Preferred for entry into the clinical reporting system}} \\
AI-assisted preferred                  & \multicolumn{4}{c}{45/60 (75.0\%)} & \multicolumn{4}{c}{59/78 (75.6\%)} \\
Equivalent                           & \multicolumn{4}{c}{9/60 (15.0\%)} & \multicolumn{4}{c}{12/78 (15.4\%)} \\
Manual preferred                     & \multicolumn{4}{c}{6/60 (10.0\%)} & \multicolumn{4}{c}{7/78 (9.0\%)} \\
$P$ (AI-assisted versus manual)        & \multicolumn{4}{c}{$1.8\times10^{-8}$} & \multicolumn{4}{c}{$2.4\times10^{-11}$} \\
\midrule
 & \multicolumn{4}{c}{FJCH, 15 years or more ($n=59$)} & \multicolumn{4}{c}{SSPH, 15 years or more ($n=52$)} \\
\cmidrule(lr){2-5} \cmidrule(l){6-9}
Dimension & AI-assisted & Manual & $\Delta$ & $P$ & AI-assisted & Manual & $\Delta$ & $P$ \\
\midrule
Accuracy & 4.53 $\pm$ 0.50 & 4.61 $\pm$ 0.49 & $-$0.08 & 0.317 & 4.52 $\pm$ 0.61 & 3.81 $\pm$ 1.03 & +0.71 & $9.0\times10^{-5}$ \\
Description & 4.58 $\pm$ 0.50 & 4.37 $\pm$ 0.49 & +0.20 & 0.034 & 4.79 $\pm$ 0.50 & 4.04 $\pm$ 0.84 & +0.75 & $5.2\times10^{-6}$ \\
Consistency & 4.53 $\pm$ 0.50 & 4.58 $\pm$ 0.50 & $-$0.05 & 0.549 & 4.83 $\pm$ 0.38 & 4.29 $\pm$ 1.02 & +0.54 & $4.1\times10^{-4}$ \\
Terminology & 4.53 $\pm$ 0.50 & 4.73 $\pm$ 0.45 & $-$0.20 & 0.034 & 4.85 $\pm$ 0.36 & 4.65 $\pm$ 0.52 & +0.19 & 0.018 \\
Overall & 4.29 $\pm$ 0.46 & 4.29 $\pm$ 0.46 & 0.00 & 1.000 & 4.44 $\pm$ 0.61 & 3.62 $\pm$ 0.89 & +0.83 & $9.8\times10^{-6}$ \\
Low overall impression (overall $\leq$2) & 0 & 0 & \textemdash{} & \textemdash{} & 0 & 2 & \textemdash{} & \textemdash{} \\
\addlinespace
\multicolumn{9}{@{}l}{\textit{Preferred for entry into the clinical reporting system}} \\
AI-assisted preferred                  & \multicolumn{4}{c}{16/59 (27.1\%)} & \multicolumn{4}{c}{36/52 (69.2\%)} \\
Equivalent                           & \multicolumn{4}{c}{17/59 (28.8\%)} & \multicolumn{4}{c}{8/52 (15.4\%)} \\
Manual preferred                     & \multicolumn{4}{c}{26/59 (44.1\%)} & \multicolumn{4}{c}{8/52 (15.4\%)} \\
$P$ (AI-assisted versus manual)        & \multicolumn{4}{c}{0.164} & \multicolumn{4}{c}{$2.5\times10^{-5}$} \\
\bottomrule
\end{tabular*}
\end{adjustbox}
\end{lrbox}\usebox{\sitabbox}
\par\vspace{3pt}
\begin{minipage}{\wd\sitabbox}\footnotesize\raggedright
Scores are mean $\pm$ s.d. on five anchored 0--5 dimensions for matched AI-assisted and manual reports of the same cases; years refer to the report preparers' years of practice. At each center, all reports were scored by one senior pathologist from another center who had not prepared them (one reviewer for SXCH and NBPC, another for FJCH and SSPH). FJCH includes 59 of 62 matched cases after excluding three incomplete records. Accuracy, diagnostic accuracy; Description, microscopic-description completeness and accuracy; Consistency, logical consistency between microscopic description and final diagnosis; Terminology, linguistic clarity and terminology standardization; Overall, overall impression. The low overall-impression count includes reports scoring $\leq$2 on overall impression. An em dash (\textemdash{}) indicates a statistic that was not calculated. $\Delta$, AI-assisted minus manual, calculated from unrounded means; $P$, two-sided paired Wilcoxon signed-rank test without adjustment for multiplicity. Preference is the forced-choice judgment of which report was more suitable for entry into the clinical reporting system; its $P$ is a two-sided exact binomial test of AI-assisted versus manual preferences, excluding equivalent ratings. Scores are not pooled across centers because each center contributed one reviewer. SXCH, Shanxi Province Cancer Hospital; NBPC, Ningbo Clinical Pathology Diagnosis Center; FJCH, Fujian Cancer Hospital; SSPH, Shanghai Sixth People's Hospital.
\end{minipage}
\end{table*}

\begin{table*}[!p]
\centering
\caption{\textbf{Triplet-VQA accuracy and 95\% confidence intervals.}}
\label{tab:scale_vqa}
\label{tab:caption_mode_ablation}
\label{tab:magnification_ablation}
\footnotesize
\renewcommand{\arraystretch}{1.18}
\begin{lrbox}{\sitabbox}
\begin{adjustbox}{max width=\textwidth}
\begin{tabular*}{\textwidth}{@{\extracolsep{\fill}}lcccccc@{}}
\toprule
Model or training variant & Correspondence & Confirmation & Localization & Explanation & Diagnosis & Mean \\
\midrule
\multicolumn{7}{@{}l}{\emph{General-purpose}} \\
\tabindent Qwen2.5-VL-7B & \shortstack{42.8\\(39.6--45.9)} & \shortstack{44.8\\(41.6--47.8)} & \shortstack{66.5\\(63.5--69.3)} & \shortstack{48.1\\(45.0--51.2)} & \shortstack{45.1\\(41.9--48.2)} & \shortstack{49.5\\(48.1--50.9)} \\
\tabindent Qwen3.5-9B & \shortstack{56.5\\(51.7--58.3)} & \shortstack{62.7\\(58.2--64.3)} & \shortstack{75.4\\(71.5--77.0)} & \shortstack{45.5\\(42.3--48.5)} & \shortstack{60.2\\(56.7--63.3)} & \shortstack{60.1\\(58.7--61.4)} \\
\tabindent Gemini 2.5 Pro & \shortstack{51.0\\(48.0--54.1)} & \shortstack{55.4\\(52.4--58.4)} & \shortstack{71.7\\(68.8--74.5)} & \shortstack{46.7\\(43.5--49.8)} & \shortstack{66.0\\(62.8--68.8)} & \shortstack{58.2\\(56.8--59.5)} \\
\tabindent Qwen3-VL-Plus & \shortstack{56.3\\(53.0--59.6)} & \shortstack{57.0\\(54.0--59.9)} & \shortstack{77.2\\(74.6--79.9)} & \shortstack{52.6\\(49.6--55.9)} & \shortstack{60.7\\(57.7--63.6)} & \shortstack{60.8\\(59.4--62.1)} \\
\addlinespace
\multicolumn{7}{@{}l}{\emph{Medical}} \\
\tabindent HuatuoGPT-V-7B & \shortstack{39.1\\(36.0--42.1)} & \shortstack{50.3\\(47.1--53.6)} & \shortstack{67.1\\(63.0--70.0)} & \shortstack{45.5\\(42.6--49.5)} & \shortstack{46.3\\(43.0--49.5)} & \shortstack{49.6\\(48.3--51.0)} \\
\tabindent Lingshu-7B & \shortstack{56.8\\(53.6--59.9)} & \shortstack{68.9\\(65.9--71.9)} & \shortstack{75.4\\(72.7--78.1)} & \shortstack{57.9\\(54.8--61.0)} & \shortstack{52.1\\(48.9--55.3)} & \shortstack{62.2\\(60.9--63.6)} \\
\tabindent QoQ-Med-VL-7B & \shortstack{49.7\\(46.3--52.8)} & \shortstack{54.7\\(51.4--57.7)} & \shortstack{68.9\\(66.0--71.8)} & \shortstack{41.5\\(38.5--44.4)} & \shortstack{57.1\\(54.2--60.3)} & \shortstack{54.4\\(53.0--55.8)} \\
\tabindent OctoMed-7B & \shortstack{43.5\\(40.4--46.7)} & \shortstack{61.9\\(58.6--64.9)} & \shortstack{76.0\\(73.3--78.9)} & \shortstack{47.5\\(44.5--50.5)} & \shortstack{60.8\\(57.7--63.8)} & \shortstack{57.9\\(56.6--59.3)} \\
\addlinespace
\multicolumn{7}{@{}l}{\emph{Pathology-specific}} \\
\tabindent Quilt-LLaVA & \shortstack{25.5\\(22.8--28.1)} & \shortstack{20.6\\(18.0--23.1)} & \shortstack{37.2\\(34.4--40.3)} & \shortstack{26.1\\(23.5--28.7)} & \shortstack{25.3\\(22.7--28.0)} & \shortstack{26.9\\(25.7--28.2)} \\
\tabindent CLOVER & \shortstack{48.0\\(44.9--51.1)} & \shortstack{64.5\\(61.5--67.5)} & \shortstack{79.2\\(76.8--81.8)} & \shortstack{48.7\\(45.5--51.9)} & \shortstack{51.7\\(48.5--54.7)} & \shortstack{58.4\\(57.1--59.8)} \\
\tabindent Patho-R1-7B & \shortstack{32.5\\(29.5--35.6)} & \shortstack{35.9\\(33.0--39.1)} & \shortstack{63.0\\(59.8--65.7)} & \shortstack{44.9\\(41.7--47.9)} & \shortstack{52.6\\(49.2--55.4)} & \shortstack{45.8\\(44.4--47.2)} \\
\tabindent PRISM2 & \shortstack{31.2\\(28.4--34.2)} & \shortstack{38.1\\(35.0--41.1)} & \shortstack{29.9\\(27.1--32.6)} & \shortstack{29.7\\(27.0--32.7)} & \shortstack{25.5\\(22.7--28.2)} & \shortstack{30.9\\(29.6--32.2)} \\
\addlinespace
\multicolumn{7}{@{}l}{\emph{This work}} \\
\tabindent \ours{} & \shortstack{\textbf{70.2}\\(67.4--73.3)} & \shortstack{\textbf{83.6}\\(81.2--85.8)} & \shortstack{\textbf{88.3}\\(86.1--90.3)} & \shortstack{\textbf{60.4}\\(57.4--63.4)} & \shortstack{\textbf{84.2}\\(81.8--86.4)} & \shortstack{\textbf{77.3}\\(76.2--78.5)} \\
\midrule
\multicolumn{7}{@{}l}{\emph{Caption-mode training controls}} \\
\tabindent All three magnifications & \shortstack{50.1\\(46.9--53.2)} & \shortstack{53.4\\(50.3--56.5)} & \shortstack{73.6\\(70.8--76.3)} & \shortstack{44.3\\(41.2--47.5)} & \shortstack{67.7\\(64.8--70.6)} & \shortstack{57.8\\(56.4--59.1)} \\
\tabindent 10$\times$ and 40$\times$ & \shortstack{46.6\\(43.5--49.7)} & \shortstack{54.0\\(50.7--57.1)} & \shortstack{75.3\\(72.5--78.0)} & \shortstack{44.9\\(41.8--48.0)} & \shortstack{63.9\\(60.9--66.9)} & \shortstack{56.9\\(55.6--58.3)} \\
\tabindent 10$\times$ and 200$\times$ & \shortstack{47.1\\(43.9--50.3)} & \shortstack{55.9\\(52.7--59.0)} & \shortstack{76.7\\(73.9--79.3)} & \shortstack{41.6\\(38.5--44.6)} & \shortstack{68.0\\(65.0--70.9)} & \shortstack{57.9\\(56.5--59.2)} \\
\tabindent 40$\times$ and 200$\times$ & \shortstack{52.7\\(49.6--55.8)} & \shortstack{59.6\\(56.4--62.7)} & \shortstack{77.1\\(74.4--79.7)} & \shortstack{47.5\\(44.4--50.7)} & \shortstack{66.3\\(63.3--69.3)} & \shortstack{60.6\\(59.3--62.0)} \\
\midrule
\multicolumn{7}{@{}l}{\emph{Data-scale controls}} \\
\tabindent Seed data and round 1 & \shortstack{53.2\\(50.0--56.4)} & \shortstack{61.2\\(58.2--64.3)} & \shortstack{76.5\\(73.9--79.2)} & \shortstack{37.4\\(34.4--40.4)} & \shortstack{62.2\\(59.0--65.3)} & \shortstack{58.1\\(56.8--59.5)} \\
\tabindent Seed data and rounds 1--2 & \shortstack{52.0\\(48.8--55.2)} & \shortstack{62.5\\(59.5--65.5)} & \shortstack{76.5\\(73.8--79.2)} & \shortstack{40.0\\(36.9--43.1)} & \shortstack{60.6\\(57.5--63.6)} & \shortstack{58.3\\(57.0--59.6)} \\
\bottomrule
\end{tabular*}
\end{adjustbox}
\end{lrbox}\usebox{\sitabbox}
\par\vspace{3pt}
\begin{minipage}{\wd\sitabbox}\footnotesize\raggedright
Exact-match accuracy (\%) with 95\% confidence intervals in parentheses. Triplet-VQA comprises 4,810 questions (962 per dimension). Mean is the unweighted mean of the five dimensions. For the ablation controls, mean and dimension-specific intervals use 10,000 bootstrap resamples of questions within dimensions. The benchmark model rows use the analytical percentiles of the corresponding question-level resampling distribution for the mean (Methods~\ref{m:stats}). Caption-mode controls were trained on independent ROI--caption pairs from the same source corpus at the magnifications shown. The smaller data-scale controls are labelled by their intended TCGA training subsets (6,882 and 12,814 pathways). Both smaller runs use Qwen3.5-9B (Methods~\ref{m:ablations}). Bold identifies the highest accuracy among the comparison models and \ours{}. Paired $P$ values are in Supplementary Table~\ref{tab:scale_vqa_p}.
\end{minipage}
\end{table*}

\begin{table*}[!p]
\centering
\caption{\textbf{Paired tests on Triplet-VQA.}}
\label{tab:scale_vqa_p}
\footnotesize
\begin{lrbox}{\sitabbox}
\begin{adjustbox}{max width=\textwidth}
\begin{tabular}{@{}lcccccc@{}}
\toprule
Model or training variant & Correspondence & Confirmation & Localization & Explanation & Diagnosis & Mean \\
\midrule
\multicolumn{7}{@{}l}{\emph{General-purpose}} \\
\tabindent Qwen2.5-VL-7B & $<0.0001$ & $<0.0001$ & $<0.0001$ & $<0.0001$ & $<0.0001$ & \textemdash{} \\
\tabindent Qwen3.5-9B & $<0.0001$ & $<0.0001$ & $<0.0001$ & $<0.0001$ & $<0.0001$ & \textemdash{} \\
\tabindent Gemini 2.5 Pro & $<0.0001$ & $<0.0001$ & $<0.0001$ & $<0.0001$ & $<0.0001$ & \textemdash{} \\
\tabindent Qwen3-VL-Plus & $<0.0001$ & $<0.0001$ & $<0.0001$ & $<0.0001$ & $<0.0001$ & \textemdash{} \\
\addlinespace
\multicolumn{7}{@{}l}{\emph{Medical}} \\
\tabindent HuatuoGPT-V-7B & $<0.0001$ & $<0.0001$ & $<0.0001$ & $<0.0001$ & $<0.0001$ & \textemdash{} \\
\tabindent Lingshu-7B & $<0.0001$ & $<0.0001$ & $<0.0001$ & 0.2453 & $<0.0001$ & \textemdash{} \\
\tabindent QoQ-Med-VL-7B & $<0.0001$ & $<0.0001$ & $<0.0001$ & $<0.0001$ & $<0.0001$ & \textemdash{} \\
\tabindent OctoMed-7B & $<0.0001$ & $<0.0001$ & $<0.0001$ & $<0.0001$ & $<0.0001$ & \textemdash{} \\
\addlinespace
\multicolumn{7}{@{}l}{\emph{Pathology-specific}} \\
\tabindent Quilt-LLaVA & $<0.0001$ & $<0.0001$ & $<0.0001$ & $<0.0001$ & $<0.0001$ & \textemdash{} \\
\tabindent CLOVER & $<0.0001$ & $<0.0001$ & $<0.0001$ & $<0.0001$ & $<0.0001$ & \textemdash{} \\
\tabindent Patho-R1-7B & $<0.0001$ & $<0.0001$ & $<0.0001$ & $<0.0001$ & $<0.0001$ & \textemdash{} \\
\tabindent PRISM2 & $<0.0001$ & $<0.0001$ & $<0.0001$ & $<0.0001$ & $<0.0001$ & \textemdash{} \\
\addlinespace
\multicolumn{7}{@{}l}{\emph{This work}} \\
\tabindent \ours{} & Ref. & Ref. & Ref. & Ref. & Ref. & Ref. \\
\midrule
\multicolumn{7}{@{}l}{\emph{Caption-mode training controls}} \\
\tabindent All three magnifications & $6.62\times 10^{-25}$ & $1.77\times 10^{-57}$ & $7.65\times 10^{-23}$ & $2.48\times 10^{-15}$ & $2.72\times 10^{-24}$ & $5.96\times 10^{-129}$ \\
\tabindent 10$\times$ and 40$\times$ & $2.17\times 10^{-33}$ & $5.85\times 10^{-54}$ & $8.99\times 10^{-18}$ & $2.57\times 10^{-14}$ & $8.44\times 10^{-33}$ & $4.72\times 10^{-137}$ \\
\tabindent 10$\times$ and 200$\times$ & $1.90\times 10^{-31}$ & $9.15\times 10^{-51}$ & $2.26\times 10^{-16}$ & $6.60\times 10^{-21}$ & $3.48\times 10^{-22}$ & $1.41\times 10^{-130}$ \\
\tabindent 40$\times$ and 200$\times$ & $3.73\times 10^{-20}$ & $6.98\times 10^{-40}$ & $8.96\times 10^{-15}$ & $7.54\times 10^{-11}$ & $8.67\times 10^{-26}$ & $1.87\times 10^{-98}$ \\
\midrule
\multicolumn{7}{@{}l}{\emph{Data-scale controls}} \\
\tabindent Seed data and round 1 & $1.10\times 10^{-16}$ & $2.66\times 10^{-32}$ & $4.98\times 10^{-15}$ & $1.17\times 10^{-26}$ & $1.48\times 10^{-34}$ & $7.57\times 10^{-29}$ \\
\tabindent Seed data and rounds 1--2 & $5.32\times 10^{-19}$ & $7.96\times 10^{-30}$ & $2.58\times 10^{-15}$ & $1.59\times 10^{-21}$ & $2.03\times 10^{-38}$ & $1.38\times 10^{-113}$ \\
\bottomrule
\end{tabular}
\end{adjustbox}
\end{lrbox}\usebox{\sitabbox}
\par\vspace{3pt}
\begin{minipage}{\wd\sitabbox}\footnotesize\raggedright
The overall $P$ value for the seed-plus-round-1 run is from a two-sided exact paired permutation test across 99 WSIs. Other $P$ values are from two-sided exact McNemar tests comparing each row with \ours{} on paired Triplet-VQA questions (962 per dimension and 4,810 for the mean where available). Values given as bounds retain the reporting threshold in the source data. Ref., reference model. An em dash indicates that a paired result for the reported run was unavailable.
\end{minipage}
\end{table*}


\begin{table*}[!t]
\centering
\caption{\textbf{Composition of the exploratory liver tumor cohort.}}
\label{tab:confidence_cohort}
\footnotesize
\setlength{\tabcolsep}{6pt}
\begin{lrbox}{\sitabbox}
\begin{adjustbox}{max width=\textwidth}
\begin{tabularx}{\textwidth}{@{}l*{3}{>{\centering\arraybackslash}X}@{}}
\toprule
Characteristic & HCC & cHCC-CCA & iCCA \\
\midrule
Whole-slide images & 70 & 20 & 10 \\
Distinct inpatient identifiers & 70 & 20 & 2$^{e}$ \\
\addlinespace
\multicolumn{4}{@{}l}{\emph{Grade or differentiation}} \\
\tabindent Edmondson--Steiner grade II--III & 5 & 0 & 0 \\
\tabindent Edmondson--Steiner grade III & 59 & 9$^{a}$ & 0 \\
\tabindent Edmondson--Steiner grade III--IV & 6 & 0 & 0 \\
\tabindent Moderately differentiated & 0 & 11 & 3 \\
\tabindent Moderately to poorly differentiated & 0 & 0 & 7 \\
\addlinespace
\multicolumn{4}{@{}l}{\emph{Growth pattern}} \\
\tabindent Macrotrabecular & 56 & --- & --- \\
\tabindent Other$^{b}$ & 14 & --- & --- \\
\addlinespace
\multicolumn{4}{@{}l}{\emph{Component proportion in the report}} \\
\tabindent Quantified$^{c}$ & --- & 5 & --- \\
\tabindent Not quantified & --- & 15 & --- \\
\addlinespace
\multicolumn{4}{@{}l}{\emph{Microvascular invasion}} \\
\tabindent M0 & 2 & 8 & 3 \\
\tabindent M1 & 45 & 4 & 0 \\
\tabindent M2 & 23 & 6 & 7 \\
\tabindent Not reported & 0 & 2 & 0 \\
\addlinespace
\multicolumn{4}{@{}l}{\emph{Background liver}} \\
\tabindent Cirrhosis$^{d}$ & 16 & 11 & 0 \\
\tabindent Chronic hepatitis, no cirrhosis recorded & 51 & 8 & 7 \\
\tabindent Neither recorded & 3 & 1 & 3 \\
\bottomrule
\end{tabularx}
\end{adjustbox}
\end{lrbox}\usebox{\sitabbox}
\par\vspace{3pt}
\begin{minipage}{\wd\sitabbox}\footnotesize\raggedright
Characteristics were extracted from diagnostic sign-out reports. Counts refer to WSIs except in the row counting distinct inpatient identifiers. Dashes indicate characteristics outside the reporting convention for that group. HCC denotes hepatocellular carcinoma, cHCC-CCA denotes combined hepatocellular--cholangiocarcinoma and iCCA denotes intrahepatic cholangiocarcinoma.\\
$^{a}$Four cHCC-CCA tumors were graded as a whole. Five had separately graded components, with grade III assigned to the hepatocellular component in all five.\\
$^{b}$Clear-cell (5), solid (3), scirrhous (3), thin-trabecular (2) and lipid-rich (1). The HCC subset further included 10 tumors designated small HCC, 2 recurrent tumors, 1 tumor with residual carcinoma after transarterial intervention, 1 tumor with focal bile-duct epithelial differentiation and 1 tumor with a focal pseudoglandular component.\\
$^{c}$In all five reports that quantified the components, the hepatocellular component was macrotrabecular and accounted for 60--90\% of the tumor. The biliary component was moderately differentiated in four and poorly differentiated in one. Four cHCC-CCA tumors had satellite or perilesional micronodules. One had portal vein tumor thrombus and one showed perineural involvement. Three resection reports also documented a separate HCC or iCCA nodule.\\
$^{d}$One cHCC-CCA report described chronic hepatitis G2S4 with early cirrhosis and is counted as cirrhosis.\\
$^{e}$The two iCCA inpatient identifiers accounted for seven and three slides, respectively.
\end{minipage}
\end{table*}

\clearpage

\begin{table*}[!t]
\centering
\caption{\textbf{Confidence-guided triage sensitivity analysis by pathology ID.}}
\label{tab:confidence_pathology_id}
\footnotesize
\begin{tabularx}{\textwidth}{@{}l*{3}{>{\centering\arraybackslash}X}@{}}
\toprule
Reference diagnosis group & Total IDs & Enhanced review & Routine verification \\
\midrule
HCC & 664 & 159 (23.9\%) & 505 (76.1\%) \\
Rare carcinomas & 23 & 17 (73.9\%) & 6 (26.1\%) \\
\tabindent cHCC-CCA & 21 & 16 (76.2\%) & 5 (23.8\%) \\
\tabindent Cholangiocarcinoma & 2 & 1 (50.0\%) & 1 (50.0\%) \\
\midrule
All pathology IDs & 687 & 176 (25.6\%) & 511 (74.4\%) \\
\bottomrule
\end{tabularx}
\par\vspace{3pt}
\begin{minipage}{\textwidth}\footnotesize\raggedright
We counted each pathology ID once and assigned it to enhanced review if any linked slide scored below 0.75. Percentages use the row total as the denominator. The indented rows are the two subgroups of rare carcinomas. Rare carcinomas accounted for 17 of 176 IDs (9.7\%) in enhanced review and 6 of 511 (1.2\%) in routine verification. Enrichment was 8.2-fold using the unrounded proportions. Enhanced-review proportions for rare carcinoma and HCC IDs were compared using a two-sided Fisher's exact test ($P=1.1\times10^{-6}$).
\end{minipage}
\end{table*}

\begin{table*}[!t]
\centering
\caption{\textbf{Enhanced-review volume and rare-carcinoma capture at three exploratory confidence cutoffs.}}
\label{tab:confidence_thresholds}
\footnotesize
\begin{tabularx}{\textwidth}{@{}l*{2}{>{\centering\arraybackslash}X}@{}}
\toprule
Confidence cutoff & Enhanced review, WSIs (\%) & Rare carcinomas captured, WSIs (\%) \\
\midrule
0.70 & 44/100 (44.0\%) & 22/30 (73.3\%) \\
\textbf{0.75} & \textbf{53/100 (53.0\%)} & \textbf{25/30 (83.3\%)} \\
0.80 & 71/100 (71.0\%) & 28/30 (93.3\%) \\
\bottomrule
\end{tabularx}
\par\vspace{3pt}
\begin{minipage}{\textwidth}\footnotesize\raggedright
For each cutoff, enhanced review included slides with confidence strictly below that value. Of the 100 WSIs, 30 contained rare carcinomas. Raising the cutoff from 0.70 to 0.75 added nine slides to enhanced review and captured three additional rare carcinoma slides. Raising it from 0.75 to 0.80 added 18 slides and captured three additional rare carcinoma slides. Bold indicates the 0.75 cutoff used unchanged in the test cohort. At 0.75, enhanced review included 16 of the 20 rare carcinoma slides that the model labeled HCC.
\end{minipage}
\end{table*}

\end{document}